\pdfoutput=1
\newif\ifpaperanonymous
\paperanonymousfalse
\ifpaperanonymous
  \def\paperclassoptions{acmsmall,review,anonymous}
\else
  \def\paperclassoptions{acmsmall}
\fi
\documentclass[\paperclassoptions]{acmart}
\setcopyright{none}                %
\renewcommand\footnotetextcopyrightpermission[1]{} %
\acmJournal{PACMMOD}
\makeatletter
\AtBeginDocument{%
  \let\bbe@ps@std\ps@standardpagestyle
  \let\bbe@ps@first\ps@firstpagestyle
  \def\ps@standardpagestyle{\bbe@ps@std\fancyfoot[RO,LE]{}}%
  \def\ps@firstpagestyle{\bbe@ps@first\fancyfoot[RO,LE]{}}%
  \pagestyle{standardpagestyle}}
\makeatother

\usepackage{ellipsis} %
\usepackage[abbreviations,british]{foreign} %
\usepackage{csquotes} %

\usepackage{tikz}
\usepackage{todonotes}
\usepackage{xspace}

\usepackage{mathtools}
\usepackage{stmaryrd} %
\usepackage[capitalise, noabbrev]{cleveref}

\usepackage{tcolorbox} %
\usepackage{fontawesome5} %
\tcbuselibrary{skins} %
\usepackage{fontawesome5} %
\usepackage{accsupp} %
\newcommand{\pointinghand}{\BeginAccSupp{method=escape,ActualText={}}%
  \faHandPointRight[regular]\EndAccSupp{}}
\DeclareRobustCommand{\hollowheart}{\BeginAccSupp{method=hex,unicode,%
  ActualText=2661}\ensuremath{\heartsuit}\EndAccSupp{}}
\DeclareRobustCommand{\hollowheartdown}{\BeginAccSupp{method=hex,%
  unicode,ActualText=2661}\rotatebox[origin=c]{180}{\ensuremath{%
  \heartsuit}}\EndAccSupp{}}
\DeclareRobustCommand{\hollowdiamond}{\BeginAccSupp{method=hex,unicode,%
  ActualText=2667}\ensuremath{\varclubsuit}\EndAccSupp{}}
\DeclareRobustCommand{\blackdiamond}{\BeginAccSupp{method=hex,unicode,%
  ActualText=2667}\rotatebox[origin=c]{180}{\ensuremath{%
  \varclubsuit}}\EndAccSupp{}}
\newtheoremstyle{acmmain}{0pt}{0pt}{\csname @acmplainbodyfont\endcsname}%
  {\csname @acmplainindent\endcsname}{\csname @acmplainheadfont\endcsname}%
  {.}{.5em}{}
\AtEndPreamble{%
  \theoremstyle{acmplain}

  \newtheorem{observation}[theorem]{Observation}
  \newtheorem*{theorem*}{Theorem} %
  \newtheorem*{lemma*}{Lemma}
  \newtheorem*{proposition*}{Proposition}
  \theoremstyle{acmmain}
  \newtheorem*{maintheorem*}{Main Theorem}
  \theoremstyle{acmplain}
  \theoremstyle{acmdefinition}
  
  \theoremstyle{acmplain}}
\crefname{lemma}{Lemma}{Lemmata}
\crefname{equation}{Eq.}{Eqs.}
\Crefname{equation}{Eq.}{Eqs.}
\crefname{claim}{Claim}{Claims}
\crefname{fact}{Fact}{Facts}
\crefname{observation}{Observation}{Observations}
\crefname{conjecture}{Conjecture}{Conjectures}
\AddToHook{env/lemma/begin}{\crefalias{theorem}{lemma}}
\AddToHook{env/proposition/begin}{\crefalias{theorem}{proposition}}
\AddToHook{env/corollary/begin}{\crefalias{theorem}{corollary}}
\AddToHook{env/claim/begin}{\crefalias{theorem}{claim}}
\AddToHook{env/fact/begin}{\crefalias{theorem}{fact}}
\AddToHook{env/observation/begin}{\crefalias{theorem}{observation}}
\AddToHook{env/definition/begin}{\crefalias{theorem}{definition}}
\AddToHook{env/example/begin}{\crefalias{theorem}{example}}
\AddToHook{env/remark/begin}{\crefalias{theorem}{remark}}
\AddToHook{env/conjecture/begin}{\crefalias{theorem}{conjecture}}
\setcitestyle{notesep={,~}}

\makeatletter
\def\desclabel#1#2{\begingroup
\def\@currentlabel{#1}%
\protected@edef\cref@currentlabel{[desclabel][][]#1}%
#1\label{#2}\endgroup
}
\makeatother
\crefname{desclabel}{condition}{conditions}
\Crefname{desclabel}{Condition}{Conditions}

\usetikzlibrary{shapes, decorations.markings, hobby}
\usepackage{bbe-tikz}

\tikzset{
  xml box/.style       = {rounded corners=14pt}, %
  xml all/.style       = {xml box, draw=black!45, fill=bbeRed!10,
                          line width=0.6pt},   %
  xml all frame/.style = {xml all, fill=none},
  xml docs/.style      = {fill=bbeBlue!22},    %
  xml regular/.style   = {draw=bbeGreen!80, fill=bbeGreen!16,
                          line width=0.8pt},   %
  xml regular frame/.style = {xml regular, fill=none},
  xml all label/.style     = {bbe label, text=black, fill=white,
                              inner sep=1pt, draw=black!45,
                              line width=0.6pt, rounded corners=2pt},
  xml rest label/.style    = {bbe label, text=black, align=center},
  xml docs label/.style    = {bbe label, text=black, align=center},
  xml regular label/.style = {bbe label, text=black},
  xml path/.style      = {bbe edge, dash pattern=on 1pt off 1.2pt},
  xml gadget/.style    = {bbe world, rectangle},
  xml boundary/.style  = {bbe edge, dash pattern=on 3pt off 2pt},
  xml line/.style      = {bbe link, draw=bbeGhost},
  xml guide/.style     = {bbe link, draw=bbeGhost,
                          dash pattern=on 1pt off 1.2pt},
  xml own gadget/.style = {xml gadget, draw=bbeViolet, fill=bbeViolet!13},
  xml entry/.style      = {xml boundary, draw=bbeViolet},
  xml sibling/.style    = {bbe role edge=bbeTeal},
  xml value label/.style= {bbe edge label, text=bbeTeal!85!black},
  xml port/.style       = {bbe marked},
  xml follow/.style     = {bbe highlight},
  xml follow b/.style   = {bbe highlight=bbeBlue!28},
  xml insertion/.style = {draw=bbeGhost, fill=bbeGhost!12,
                          rounded corners=1.5pt, line width=0.5pt,
                          line join=round, dash pattern=on 1.5pt off 1pt},
  xml insertion dots/.style = {inner sep=0pt, text=bbeGhost,
                               font=\scriptsize},
  xml tag/.style       = {bbe label, minimum width=0.5cm, inner sep=0pt,
                          minimum height=0.42cm, anchor=center},
  xml block/.style     = {rounded corners=2.5pt, line width=0.6pt,
                          draw=#1!75, fill=#1!13},
  xml private/.style   = {xml block=bbeViolet},
  xml shared/.style    = {xml block=bbeTeal},
  xml fixed/.style     = {rounded corners=2.5pt, line width=0.5pt,
                          draw=bbeGhost, fill=bbeGhost!12,
                          dash pattern=on 1.5pt off 1pt},
  xml kind/.style      = {bbe note, text=#1!85!black, anchor=base},
  xml weight/.style    = {bbe label, text=#1!85!black, anchor=base},
  xml product/.style   = {bbe label, draw=bbeInk!45, fill=white,
                          rounded corners=2pt, inner sep=1.6pt,
                          minimum width=0.5cm, line width=0.5pt},
  xml step/.style      = {->, >={Stealth[length=3pt, width=2.6pt]},
                          draw=bbeInk!45, line width=0.5pt},
  xml gadget region/.style = {bbe region=bbeViolet},
  xml chain box/.style  = {bbe panel, rounded corners=3pt, inner xsep=4pt,
                           inner ysep=3pt, font=\small, text=black},
  xml chain link/.style = {bbe edge, <->, >={Stealth[length=4pt, width=3.4pt]},
                           line width=0.6pt, shorten <=2pt, shorten >=2pt},
  xml chain heart/.style= {xml chain link, draw=bbeOrange, line width=0.9pt},
  xml chain sec/.style  = {bbe note, font=\footnotesize, above=1pt},
  xml chain gloss/.style= {bbe note, font=\scriptsize\itshape, below=1pt},
  xml home/.style       = {bbe marked},
  xml completion/.style = {bbe edge, draw=bbeGhost,
                           dash pattern=on 2pt off 1.2pt},
  xml completed/.style  = {bbe role edge=bbeOrange},
  xml completed label/.style = {bbe edge label, text=bbeOrange!85!black},
  xml swap/.style       = {bbe role edge=bbeOrange, <->, line width=1.2pt},
  xml lean part/.style  = {fill=#1, rounded corners=1.5pt, inner xsep=1.5pt,
                           inner ysep=1pt, text height=1.55ex,
                           text depth=0.45ex,
                           font=\ttfamily\footnotesize\frenchspacing,
                           text=black, anchor=base west},
  xml lean mark/.style  = {circle, draw=bbeOrange, text=bbeOrange!85!black,
                           font=\sffamily\bfseries\fontsize{5}{5}\selectfont,
                           inner sep=0.4pt, minimum size=7pt,
                           line width=0.4pt},
}

\newcommand{\xmlleanmark}[1]{\tikz[baseline=(m.base)]
  \node[xml lean mark] (m) {#1};}

\usepackage[shortlabels]{enumitem}
\usepackage{xurl} %

\DeclareMathAlphabet{\mathdutchcal}{U}{dutchcal}{m}{n}
\SetMathAlphabet{\mathdutchcal}{bold}{U}{dutchcal}{b}{n}
\DeclareMathAlphabet{\mathdutchbcal}{U}{dutchcal}{b}{n}

\newtcolorbox{problembox}{colback=gray!12, colframe=gray!12, boxrule=0pt,
  sharp corners, left=6pt, right=6pt, top=4pt, bottom=4pt,
  before skip=8pt, after skip=8pt}
\newtcolorbox{mainbox}{colback=gray!12, colframe=gray!12, boxrule=0pt,
  sharp corners, left=6pt, right=6pt, top=3pt, bottom=3pt,
  before skip=6pt, after skip=6pt,
  before upper={\setlength{\topsep}{0pt}\setlength{\partopsep}{0pt}}}
\newtcolorbox{readerbox}{enhanced, colback=gray!12, colframe=gray!12,
  boxrule=0pt, borderline={0.5pt}{0pt}{black}, sharp corners,
  left=6pt, right=6pt, top=4pt, bottom=4pt,
  before skip=6pt, after skip=8pt, before upper={\setlength{\parskip}{4pt}}}
\newtcolorbox{rulesbox}{enhanced, colback=gray!12, colframe=gray!12,
  boxrule=0pt, borderline={0.5pt}{0pt}{black}, sharp corners,
  left=0pt, right=0pt, top=2.5pt, bottom=0pt,
  grow to left by=6pt, grow to right by=6pt,
  before skip=1.5pt, after skip=4pt,
  before upper={\setlength{\abovedisplayskip}{0pt}%
    \setlength{\abovedisplayshortskip}{0pt}%
    \setlength{\belowdisplayskip}{0pt}%
    \setlength{\belowdisplayshortskip}{0pt}%
    \vspace*{-0.55\baselineskip}}}
\newtcolorbox{ideabox}{enhanced, colback=gray!12, colframe=gray!12,
  boxrule=0pt, borderline={0.5pt}{0pt}{black}, sharp corners,
  boxsep=0pt, left=6pt, right=6pt, top=6pt, bottom=6pt,
  grow to left by=6pt, grow to right by=6pt,
  before skip=6pt, after skip=6pt}
\DeclareRobustCommand{\ideaicon}{\BeginAccSupp{method=escape,ActualText={}}%
  \faLightbulb[regular]\EndAccSupp{}}
\newcommand{\problemrow}[3]{%
  \noindent{\scshape\begin{tabular}[c]{@{}l@{}}#1\end{tabular}}%
  \quad{\color{gray!60}\vrule width 0.6pt}\quad
  \begin{tabular}[c]{@{}l@{\enspace}l@{}}
    \emph{Input:} & #2\\
    \emph{Question:} & #3
  \end{tabular}\par}

\usepackage{colortbl} %
\colorlet{tableheadcolor}{gray!12}
\colorlet{tablestripecolor}{gray!5}
\newcommand{\tablestyle}{%
  \renewcommand{\arraystretch}{1.18}%
  \setlength{\aboverulesep}{0pt}%
  \setlength{\belowrulesep}{0pt}%
  \rowcolors{2}{tablestripecolor}{}}
\newcommand{\tablehead}{\rowcolor{tableheadcolor}}
\newcolumntype{T}[1]{>{\raggedright\arraybackslash}p{#1}}
\usepackage{pdflscape}

\newcommand{\bigquote}[1]{%
  \begin{center}
    \smash{\raisebox{-9pt}{\fontsize{26}{26}\selectfont
      \textquotedblleft}}\,%
    \emph{#1}%
    \,\smash{\raisebox{-9pt}{\fontsize{26}{26}\selectfont
      \textquotedblright}}
  \end{center}}

\newcommand{\proofstep}[2]{\noindent{\setlength{\fboxsep}{1.5pt}%
  \smash{\colorbox{gray!20}{\hspace{2pt}\sffamily Step~#1\hspace{2pt}}}}%
  \enspace\emph{#2.}}

\makeatletter
\newcommand{\makefamily}[2]{\def\bbe@fam{#1}\bbe@mkfam#2\relax} %
\def\bbe@mkfam#1{\ifx#1\relax\else
  \expandafter\edef\csname\bbe@fam#1\endcsname{%
    \expandafter\noexpand\csname\bbe@fam\endcsname{#1}}%
  \expandafter\bbe@mkfam\fi}
\makeatother

\newcommand{\deff}{\coloneq}              %
\newcommand{\N}{\mathbb{N}}               %
\newcommand{\Z}{\mathbb{Z}}               %

\newcommand{\port}[1]{#1}                 %
\makefamily{port}{ABC}                    %
\newcommand{\role}[2]{#1_{#2}}            %
\makefamily{role}{LRO}                    %
\newcommand{\clrole}[2]{\cl{#1}_{#2}}     %
\makefamily{clrole}{LRO}                  %
\newcommand{\val}[2]{g^{#1}_{#2}}         %
\makefamily{val}{LRO}                     %

\newcommand{\cl}[1]{\bar{#1}}             %
\newcommand{\blk}[1]{\mathord{\mkern1.5mu[#1]\mkern1.5mu}} %
\newcommand{\inv}[1]{#1^{-1}}             %

\newcommand{\Sigmabar}{\cl{\Sigma}}       %
\newcommand{\xml}{\operatorname{xml}}     %
\newcommand{\XMLS}{\mathrm{XML}_\Sigma}   %
\newcommand{\langT}{\mathdutchcal{T}}     %
\newcommand{\langL}{\mathdutchcal{L}}     %

\newcommand{\dtd}{\tau}                   %
\newcommand{\rootl}{r}                    %
\newcommand{\cont}[1]{\mathsf{r}_{#1}}    %
\newcommand{\Doc}{\operatorname{Doc}}     %

\newcommand{\aut}{\mathdutchcal{A}}       %
\newcommand{\states}{\mathrm{Q}}          %
\newcommand{\qin}{q_{\mathrm{in}}}        %
\newcommand{\accstates}{\states_{\mathrm{ac}}} %
\newcommand{\trans}{\delta}               %
\newcommand{\grpG}{\mathrm{G}}            %
\newcommand{\gid}{1}                      %
\newcommand{\mone}{-1}                    %
\newcommand{\Sym}{\operatorname{Sym}}     %

\newcommand{\sysI}{\mathcal{I}}           %
\newcommand{\vars}{Y}                     %
\newcommand{\unit}{e}                     %
\newcommand{\eqs}{\mathcal{R}}            %
\newcommand{\marked}{t}                   %
\newcommand{\pres}{\Gamma}                %
\newcommand{\gens}{X}                     %
\newcommand{\presI}{\pres_{\sysI}}        %

\newcommand{\dtdI}{\dtd_{\sysI}}          %
\newcommand{\slots}{V}                    %
\newcommand{\gadgets}{D}                  %
\newcommand{\slotS}{S}                    %
\newcommand{\eqsplus}{\eqs^{\dagger}}     %
\newcommand{\Mul}{\operatorname{Mul}}     %
\newcommand{\dref}{d_0}                   %
\newcommand{\listW}{W}                    %
\newcommand{\listP}{P}                    %
\newcommand{\treeW}{T_{\listW}}           %
\newcommand{\treeP}{T_{\listP}}           %
\newcommand{\sgraph}{E}                   %
\newcommand{\First}{\operatorname{First}} %
\newcommand{\Last}{\operatorname{Last}}   %

\newcommand{\blocks}{\Omega}              %
\newcommand{\spell}{\operatorname{spell}} %
\newcommand{\sibword}[1]{\mathrm{sib}(#1)} %
\newcommand{\gadgetword}[2]{\mathrm{tree}_{#1}(#2)} %
\newcommand{\wt}{\operatorname{wt}}       %
\newcommand{\wentry}[2]{\ell_{#1,#2}}     %
\newcommand{\wsib}[2]{M_{#1,#2}}          %
\newcommand{\wexit}[2]{\rho_{#1,#2}}      %
\newcommand{\nentry}[2]{\lambda_{#1,#2}}  %
\newcommand{\pathwt}{\mathrm{wt}}        %

\newcommand{\codes}{\mathcal{F}}          %
\newcommand{\Exp}{\operatorname{Exp}}     %
\newcommand{\wrap}{\operatorname{wrap}}   %
\newcommand{\sepK}{K}                     %
\newcommand{\sepwt}{\sepK_{\wt}}          %

\newcommand{\homes}{\states_{\mathrm{home}}} %
\newcommand{\compl}[1]{f_{#1}}            %
\newcommand{\cact}{\operatorname{act}}    %
\newcommand{\complword}[2]{\hat{#1}_{#2}} %
\newcommand{\sinit}{s_{\mathrm{in}}}      %

\title[XML-Streamability is Undecidable (Main Body)]{XML-Streamability is Undecidable}

\author{Bartosz Jan Bednarczyk\texorpdfstring{\vphantom{()}}{}}
\orcid{0000-0002-8267-7554}
\email{bartek@cs.uni.wroc.pl}
\affiliation{%
  \department{Institute of Logic and Computation}
  \institution{TU Wien}
  \city{Vienna}
  \country{Austria}}
\affiliation{%
  \department{Computer Science Department}
  \institution{University of Wroc{\l}aw}
  \city{Wroc{\l}aw}
  \country{Poland}}
\authorsaddresses{}


\newcommand{\paperfunding}{%
Bartosz Jan Bednarczyk was supported in full by the Austrian Science Fund (FWF)
  project FINGO 10.55776/ESP2407425.}

\newcommand{\paperaidisclosure}{%
Over the past year, we followed the progress of large language models (LLMs)
  and occasionally gave them XML-streamability as a toy problem, to see how far
  they had come.
We repeatedly suggested that the problem is undecidable and pointed them to
  the group-theoretic route of Segoufin and
  Sirangelo~\cite{SegoufinSirangelo07}.
At some point, GPT-6.1 Sol and GPT-6 Astra Pro (OpenAI), used together, came
  up with a \enquote{solution}.
It had little in common with the present argument: it relied on complexes
  and topological graph theory, and its text was dreadful and impossible to
  follow.
Together with several agents (Claude Fable~5.2 by Anthropic, GPT-6.1 Sol,
  and GPT-6 Astra Pro), we then spent a long time replacing it piece by piece
  with much simpler arguments.
Next, we reread and simplified the work many times on our own, checking
  each version with Claude Fable~5.2 and Opus~5.5.
Finally, we wrote the text together with Claude: it drafted passages from
  our edited proofs, and we revised them over many rounds.
Claude also contributed significantly to editing the text and the
  figures, and it produced the Lean autoformalisation described below.
Making the result accessible took a great deal of work, and simplifying and
  polishing it was great fun.
We obviously take full responsibility for this paper.
Although the key idea of the proof came from LLMs, we consider our own
  contribution to the paper significant.
We strongly believe that the result deserves dissemination.
\ifpaperanonymous\else
We thank Piotrek Ostropolski-Nalewaja and Dan Olteanu for their support and for
  encouraging us to submit this paper.
\fi
\paragraph{Autoformalisation.}
Together with Claude, we formalised this paper's results in Lean~4 with
  Mathlib; the formalisation will be archived on Lax
  (\url{https://laxarchive.org}).
Claude produced it in three stages under our supervision.
First, it translated the definitions, lemmata, theorems, and claims
  into Lean statements, each of which we checked and approved before it
  was frozen.
Second, it turned each proof, sentence by sentence, into a proof skeleton with
  the same case distinctions and intermediate steps, which we checked against
  the paper and approved.
Third, it filled in the remaining steps.
It worked in a separate copy before we approved the skeletons, and moved the
  proofs into them afterwards.
An automatic check ensures that every completed proof follows its approved
  skeleton, and Lean's kernel verifies all proofs.
Thus our reduction from the solvability of equations in finite groups is
  sound and complete.
The only statement assumed without proof is Slobodsko{\u{\i}}'s undecidability
  result~\cite{Slobodskoi81}, in the formulation of Bridson and
  Wilton~\cite[Thm.~2.1]{BridsonWilton15}.
From it, Lean derives \cref{prop:equations-undecidable}, whose novelty we do
  not claim, and the Main Theorem, as \cref{app:lean}
  (p.~\pageref{app:lean}) explains; it also includes a guide to reading the
  formalisation.
\ifpaperanonymous\else
We thank Szymon Toru\'nczyk for a discussion on Lean autoformalisation and
  an introduction to Lax.
\fi
}

\newif\ifnotationappendix
\notationappendixtrue
\begin{document}

\begin{abstract}
We study languages $\langT$ of finite, ordered, unranked trees through their
  \emph{XML encodings}: each tree is written as the word of its opening and
  closing tags in depth-first order, and $\xml(\langT)$ collects the
  encodings of trees in $\langT$.
We call $\langT$ \emph{XML-streamable} if some finite word automaton accepts,
  among the encodings of all trees, exactly those in $\xml(\langT)$.
We show that XML-streamability is undecidable for regular tree languages,
  even for those given by DTDs (Document Type Definitions).
This answers a question of Segoufin and Sirangelo (ICDT 2007).
\end{abstract}
\maketitle
\ifpaperanonymous
  \def\paperpdfauthor{Anonymous Author(s)}
\else
  \def\paperpdfauthor{Bartosz Jan Bednarczyk}
\fi
\def\paperpdfkeywords{XML streaming, streamability, DTDs, regular tree
  languages, regular separability, finite groups, undecidability}
\hypersetup{pdfauthor={\paperpdfauthor}, pdfkeywords={\paperpdfkeywords}}
\pdfinfo{/Author (\paperpdfauthor) /Keywords (\paperpdfkeywords)}

\section{A Brief Introduction}\label{sec:intro}

XML (the dumps of Wikipedia and DBLP), HTML (web pages), and JSON (the
  responses of GraphQL services) are just a few examples of the
  tree-structured data formats ubiquitous in today's computer systems.
To exchange and integrate such data easily, applications agree on a
  \emph{schema}, which specifies the documents they accept.
For XML files, this can be a \emph{Document Type Definition} (DTD); for
  JSON files, a JSON Schema.
Checking that a document conforms to its schema, \ie \emph{validating}
  it, is thus one of the basic tasks of data management.
We are interested in validating documents that arrive as a stream.
Large documents often do not fit into memory, so applications read their
  tags once, from left to right, keeping only a small summary of what they
  have seen.
Parsing then becomes the bottleneck: analytics over semi-structured data
  such as JSON can spend 80--90\% of their running time on
  it~\cite[p.~1576]{PalkarEtAl18}.
To match opening and closing tags, a parser requires a stack, which comes
  at a price: pushdown automata, unlike finite-state ones, are hard to
  vectorise (that is, to run on the SIMD instructions of modern
  processors)~\cite[pp.~109--110]{BarloyMurlakPaperman21}.
This leads to the following question:
\bigquote{Which DTDs can be validated in constant memory, that is, by a
  finite-state automaton?}

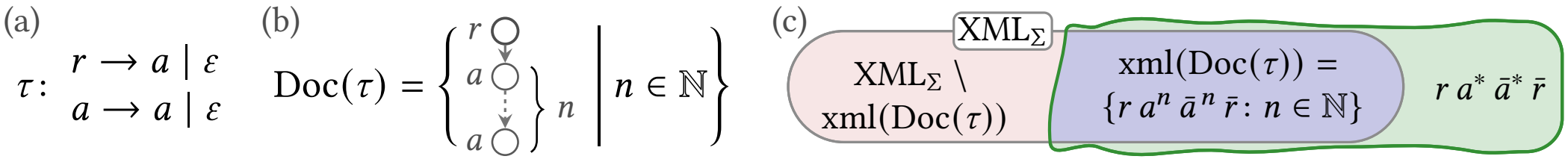
\begin{figure}[h]
\vspace*{-0.8\baselineskip}
\centering
\begin{tikzpicture}[x=1pt, y=1pt,
    baseline={([yshift=-0.5ex]0,0)}]
  \node[bbe big label] at (0, 0) {$\dtd\colon\
    \begin{array}{@{}l@{}}
      \rootl\to a\mid\varepsilon\\
      a\to a\mid\varepsilon
    \end{array}$};
  \node[bbe label, anchor=south west, inner sep=0pt]
    at (current bounding box.west |- 0, 12) {(a)};
\end{tikzpicture}
\hfill
\begin{tikzpicture}[x=1pt, y=1pt,
    baseline={([yshift=-0.5ex]0,0)}]
  \node[bbe root]  (r)  at (0, 14)  {};
  \node[bbe world] (a1) at (0, 2.5) {};
  \node[bbe world] (a2) at (0, -14) {};
  \draw[bbe edge] (r) -- (a1);
  \draw[xml path] (a1) -- (a2);
  \node[bbe label, anchor=east] at ([xshift=1.5pt]r.west)  {$\rootl$};
  \node[bbe label, anchor=east] at ([xshift=1.5pt]a1.west) {$a$};
  \node[bbe label, anchor=east] at ([xshift=1.5pt]a2.west) {$a$};
  \draw[bbe brace=black] (a1.north east) -- (a2.south east)
    node[midway, right=7pt, bbe label] {$n$};
  \node[anchor=east] at (-8, 0) {$\Doc(\dtd)=\Bigg\{$};
  \node[anchor=west] at (19, 0) {$\Bigg|\ n\in\N\Bigg\}$};
  \node[bbe label, anchor=south west, inner sep=0pt]
    at (current bounding box.west |- 0, 12) {(b)};
\end{tikzpicture}
\hfill
\begin{tikzpicture}[x=1pt, y=1pt,
    baseline={([yshift=-0.5ex]0,0)}]
  \def\allbox{(0, -14) rectangle (155, 14)}
  \def\regular{(66, -14) to[out=95, in=-95] (70, 14)
    to[out=80, in=200] (78, 15.2) to[out=20, in=185] (110, 16.2)
    to[out=5, in=180] (140, 15.2) to[out=0, in=190] (172, 16.2)
    to[out=10, in=180] (186, 16.4) to[out=0, in=90] (195, 8)
    to[out=-90, in=90] (195, -8) to[out=-90, in=0] (186, -16.4)
    to[out=180, in=-10] (172, -16.2) to[out=170, in=0] (140, -15.2)
    to[out=180, in=-5] (110, -16.2) to[out=175, in=-20] (78, -15.2)
    to[out=160, in=-85] cycle}
  \path[xml regular] \regular;
  \path[xml all] \allbox;
  \begin{scope}
    \clip[xml box] \allbox;
    \path[xml docs] \regular;
  \end{scope}
  \path[xml all frame] \allbox;
  \path[xml regular frame] \regular;
  \node[xml all label, anchor=east] at (66.75, 14) {$\XMLS$};
  \node[xml rest label] at (32, -2.75)
    {$\XMLS\setminus{}$\\ $\xml(\Doc(\dtd))$};
  \node[xml docs label] at (112, 0)
    {$\xml(\Doc(\dtd))={}$\\
     $\{\rootl\,a^n\,\cl{a}^{\,n}\,\cl{\rootl}\colon n\in\N\}$};
  \node[xml regular label] at (177, 0)
    {$\rootl\,a^*\,\cl{a}^*\,\cl{\rootl}$};
  \node[bbe label, anchor=south west, inner sep=0pt]
    at ([xshift=-4pt]current bounding box.west |- 0, 12) {(c)};
\end{tikzpicture}
\vspace{-1.0em}
\caption{Weak validation for the DTD~$\dtd$ with root label~$\rootl$ over
  $\Sigma=\{\rootl,a\}$: (a)~its rules, (b)~its documents, and (c)~all tree
  encodings~$\XMLS$, where $\rootl\,a^*\,\cl{a}^*\,\cl{\rootl}$
  (green) separates those of documents (blue) from the rest (red).}
\Description{Three panels: the rules of the DTD tau, its documents as chains
  of a-nodes under r, and the set of all tree encodings, in which a regular
  language separates the encodings of the documents from the rest.}
\label{fig:weak-validation}
\vspace{-1\baselineskip}
\end{figure}

\noindent Segoufin and Vianu~\cite{SegoufinVianu02} initiated the study of this
  question as early as 2002.
Slightly rephrased, their
  result~\cite[Thm.~3.1]{SegoufinVianu02} says that a finite-state
  automaton can validate a DTD only if its documents have bounded depth:
  otherwise it cannot match tags.
The interesting case, \emph{weak
  validation}~\cite[p.~109]{BarloyMurlakPaperman21}, therefore comes with a
  promise that the automaton may rely on: the input encodes some tree over
  the DTD's alphabet~$\Sigma$, but this tree need not have the DTD's root
  label.
For instance, the document encodings of~$\dtd$ in
  \cref{fig:weak-validation} form the non-regular language
  $\{\rootl\,a^n\,\cl{a}^{\,n}\,\cl{\rootl}\colon n\in\N\}$, where $\cl{a}$
  denotes the closing tag of~$a$.
Under the promise, however, the regular language
  $\rootl\,a^*\,\cl{a}^*\,\cl{\rootl}$~\cite[Ex.~4.1]{SegoufinVianu02}
  separates them from the encodings of other trees, since a tree encoding
  closes as many $a$-tags as it opens.

\paragraph{Historical Background.}
A reader in a hurry may safely skim what follows: no later section needs
  its notions in detail.
Beyond the example of \cref{fig:weak-validation}, Segoufin and
  Vianu~\cite[Thm.~4.1]{SegoufinVianu02} characterised the weakly
  validatable (later called \emph{streamable}~\cite{SegoufinSirangelo07})
  DTDs among the so-called
  fully recursive ones.
For general DTDs, they established two necessary
  conditions~\cite[Lemmata~4.2 and~4.4]{SegoufinVianu02} and conjectured
  that together they suffice~\cite[Sec.~6]{SegoufinVianu02}.
This conjecture was later confirmed for path
  DTDs~\cite[Thm.~3.2 and~Sec.~4.1]{BarloyMurlakPaperman21}.
In~2007, Segoufin and Sirangelo~\cite{SegoufinSirangelo07} developed an
  algebraic framework for streamable DTDs.
Its central object, a \emph{separating group}, labels the edges of a graph
  of the DTD with group elements (\enquote{voltages}) so that they
  multiply to the identity along certain cycles but not along others,
  separating \enquote{bad} cycles from \enquote{good} ones.
With one of the necessary conditions, such a group guarantees
  streamability~\cite[Thm.~2]{SegoufinSirangelo07}.
Segoufin and Sirangelo asked whether streamability is
  decidable~\cite[Sec.~1]{SegoufinSirangelo07} and conjectured that a
  DTD is streamable if and only if it has a separating
  group~\cite[Sec.~6]{SegoufinSirangelo07}.
They recast the existence of such a group as a special case, which they
  suspected to be decidable, of a classically
  undecidable~\cite[p.~155]{Slobodskoi81} word problem for finite
  groups.\looseness=-1

\paragraph{Our Contribution.}
Decidability of streamability has remained open; in 2021, Barloy, Murlak, and
  Paperman called it \enquote{the most intriguing theoretical challenge
  in the area}~\cite[Sec.~4.3]{BarloyMurlakPaperman21}.
In this paper, we answer this question of Segoufin and
  Sirangelo~\cite[Sec.~1]{SegoufinSirangelo07} negatively.
As streamability makes sense for other tree encodings
  as well~\cite[Sec.~1]{SegoufinSirangelo07}, we employ the more specific term
  \emph{XML-streamable}.
\begin{mainbox}
\phantomsection\label{par:main-theorem}%
\problemrow{XML-Streamability\\of DTDs}{A DTD~$\dtd$.}%
  {Is $\dtd$ XML-streamable?}
\smallskip
\begin{maintheorem*}
XML-streamability of DTDs is undecidable.
\end{maintheorem*}
\end{mainbox}
\noindent Thus no algorithm classifies DTDs by XML-streamability.
Consequently, the conjecture and the suspicion of Segoufin and Sirangelo
  cannot both be right (Q1, p.~\pageref{faq:q1}), although our proof does not
  characterise the
  XML-streamable DTDs.
Inspired by their algebraic approach, we reduce
  from another problem, the solvability of systems of equations in finite
  groups.
Its main benefit, besides its undecidability by Slobodsko{\u{\i}}'s
  theorem~\cite[Thm.~1]{Slobodskoi81}, is that it spares database theorists
  any advanced algebra.\looseness=-1
  
\pointinghand~We outline the reduction in
  \cref{sec:overview}.
The appendix contains omitted proofs, a notation cheat sheet, and
  examples; all our proofs are formalised in Lean~4 with Mathlib
  (\cref{app:lean}, p.~\pageref{app:lean}).
The proof is quite intricate, so we strongly recommend reading
  \cref{sec:overview} and \cref{app:remarks} (p.~\pageref{app:remarks})
  first.

\paragraph{Other Related Work.}
As already hinted in \cref{fig:weak-validation}(c), XML-streamability can be
  seen as a special case of \emph{regular separability}: given two languages,
  is there a regular language (green) containing the first (blue) and
  disjoint from the second (red)?
Regular separability has been studied intensively for over a
  decade~\cite{CzerwinskiLasota17,ClementeEtAl17,BaumannMeyerZetzsche23}
  and is undecidable already for context-free
  languages~\cite[Thm.~4.6]{SzymanskiWilliams76}.
In his seminal paper, Kopczy\'nski~\cite[Sec.~3]{Kopczynski16} showed
  that it stays undecidable for visibly \mbox{pushdown} languages, a strict
  subclass of context-free languages~\cite[Sec.~2]{AlurM04} that
  corresponds to regular tree languages~\cite[Sec.~4]{AlurM04}.
His reduction, however, does not transfer to \mbox{XML-streamability}.
Conversely, one can verify that our Main Theorem implies his result.
B\'ar\'any \etal~\cite[Cor.~1]{BaranyLodingSerre06} proved it
  decidable whether a
  visibly pushdown language is a regular restriction of well-matched
  words, settling streamability for another encoding: trees as terms, with
  unlabelled closing tags~\cite[Sec.~1]{SegoufinSirangelo07}.

\section{Preliminaries}\label{sec:prelims}

We rely on word automata~\cite[Chs.~2--4]{HopcroftMotwaniUllman07}, tree
  automata~\cite[Sec.~8.2]{TataBook}, and
  finite groups~\cite[Chs.~1--3]{DummitFoote04}.

\paragraph{Trees.}
Let $\Sigma$ be a finite alphabet of labels, which also serve as opening tags,
  and let $\Sigmabar\deff\{\cl{a}\colon a\in\Sigma\}$ be a disjoint alphabet
  of closing tags.
All trees in this paper are \emph{$\Sigma$-trees}: finite, ordered, and
  unranked trees with nodes labelled by~$\Sigma$.
The labels of the children of a node, from left to right, form its
  \emph{child list}, a word over~$\Sigma$.
A \emph{forest} is a finite, possibly empty, sequence of trees.
For a forest $F=T_1,\ldots,T_m$, the tree $a(F)=a(T_1,\ldots,T_m)$ has an
  $a$-labelled root with the subtrees $T_1,\ldots,T_m$, from left to right;
  thus $a()$ is a leaf.
The \emph{XML encoding} of a tree is defined as the word of its tags in
  depth-first order:
\[
  \xml\bigl(a(T_1,\ldots,T_m)\bigr)\deff a\,\xml(T_1)\cdots\xml(T_m)\,\cl{a};
\]
so a leaf~$a()$ is encoded as~$a\cl{a}$, and a forest by concatenating the
  encodings of its trees.
For a tree language~$\langT$, we put
  $\xml(\langT)\deff\{\xml(T)\colon T\in\langT\}$, and $\XMLS$ collects
  the encodings of all $\Sigma$-trees.

\paragraph{Automata and Groups.}
A \emph{finite automaton} is a tuple
  $\aut=(\Theta,\states,\qin,\accstates,\trans)$ of a finite alphabet~$\Theta$,
  a~finite set~$\states$ of states, an initial state $\qin\in\states$, a set
  $\accstates\subseteq\states$ of accepting states, and a transition function
  $\trans\colon\states\times\Theta\to\states$; thus our automata are
  deterministic and complete.
Words act on states from the right: we write $q\cdot a$ for $\trans(q,a)$ and
  $q\cdot u$ for the state reached from~$q$ by reading~$u$, so that
  $q\cdot(uu')=(q\cdot u)\cdot u'$; the automaton accepts~$u$ if
  $\qin\cdot u\in\accstates$.
A \emph{monoid} is a set with an associative multiplication and an
  identity~$\gid$; a monoid~$\grpG$ is a \emph{group} if each $g\in\grpG$
  has an inverse~$\inv{g}$, \ie $g\inv{g}=\inv{g}g=\gid$.
A~\emph{homomorphism} of monoids, such as~$\Sigma^*$, preserves products
  and the identity; on~$\Sigma^*$, it is determined by
  the images of the letters, which it multiplies in reading order.

\paragraph{DTDs.}
A \emph{document type definition} (DTD) is a tuple
  $\dtd=(\Sigma,\rootl,(\cont{a})_{a\in\Sigma})$ of the alphabet~$\Sigma$, a
  \emph{root label} $\rootl\in\Sigma$, and, for each $a\in\Sigma$, a regular
  \emph{content model} $\cont{a}\subseteq\Sigma^*$, given in the input by a
  finite automaton or a regular expression.
We write $a\to\cont{a}$ for the \emph{rule} of~$a$; the sans-serif~$\cont{}$,
  for rule, sets content models apart from the root label~$\rootl$.
A tree is \emph{locally valid} if it satisfies the rules at all its nodes,
  \ie the child list of every $a$-labelled node belongs to~$\cont{a}$.
Local validity ignores the label of the root: the \emph{documents} of~$\dtd$
  are the locally valid trees with root label~$\rootl$, and they form the tree
  language~$\Doc(\dtd)$.
We stress that DTDs define a strict subclass of the regular tree
  languages~\cite[Sec.~8.7.1]{TataBook}.

\paragraph{XML-Streamability.}\label{par:streamability}
A tree language~$\langT$ is \emph{XML-streamable} if some regular word
  language~$\langL$ over $\Sigma\cup\Sigmabar$ satisfies
  $\langL\cap\XMLS=\xml(\langT)$.
A finite automaton for~$\langL$ is a \emph{validator} for~$\langT$: it must
  classify every word of~$\XMLS$ correctly but may behave arbitrarily
  outside~$\XMLS$.
A~DTD~$\dtd$ is XML-streamable if $\Doc(\dtd)$ is, and its validators are
  those of~$\Doc(\dtd)$: they must reject encodings of trees whose root label
  is not~$\rootl$, even locally valid ones.
This makes precise the problem of our Main Theorem
  (p.~\pageref{par:main-theorem}).\looseness=-1

\paragraph{Equations.}
Our reduction starts from equations $ab=c$ between variables, to be solved in
  some finite group.
A \emph{system of equations}, or \emph{system}, is a tuple
  $\sysI=(\vars,\unit,\eqs,\marked)$ of a finite set~$\vars$ of
  \emph{variables}, a \emph{unit} variable $\unit\in\vars$, a finite
  set~$\eqs$ of \emph{equations} $ab=c$ with $a,b,c\in\vars$, and a
  \emph{marked} variable $\marked\in\vars$.
A \emph{solution} of~$\sysI$ in a finite group~$\grpG$ assigns an element
  $g_y\in\grpG$ to each variable~$y$ so that $g_\unit=\gid$, $g_a\,g_b=g_c$
  for every equation $ab=c$ in~$\eqs$, and $g_\marked\neq\gid$.
Hence a system with $\marked=\unit$ has no solution, while without the last
  condition, $g_y\deff\gid$ would solve every system.
The group is not part of the input: any finite group may serve.
From Slobodsko{\u{\i}}'s theorem~\cite[Thm.~1]{Slobodskoi81},
  \cref{app:equations} derives:

\begin{proposition}\label{prop:equations-undecidable}
It is undecidable whether a given system has a solution in some finite
  group.
\end{proposition}

\noindent We illustrate our construction on a small system, revisited in
  \cref{ex:document,ex:weights,ex:blocks,ex:states}.

\begin{example}[Running Example]\label{ex:system}
We fix $\sysI=(\vars,\unit,\eqs,\marked)$ with $\vars\deff\{\unit,x\}$,
  $\eqs\deff\{xx=\unit\}$, and $\marked\deff x$.
Solutions send~$x$ to an element $g_x\neq\gid$ with $g_x^2=\gid$, \ie of
  \emph{order two}, such as~$\mone$ in $\Z^{\times}\deff(\{\gid,\mone\},*)$.
\end{example}

\section{Overview of Our Approach}\label{sec:overview}

The main technical result of the paper ties validators to solutions of
  equations in finite groups.

\begin{theorem}[Main Equivalence]\label{thm:main}
From every system $\sysI=(\vars,\unit,\eqs,\marked)$, one can effectively
  construct a DTD~$\dtdI$ such that $\dtdI$ is XML-streamable if and only
  if $\sysI$ has a solution in some finite group.
\end{theorem}

\noindent By \cref{prop:equations-undecidable}, this yields our Main
  Theorem.
We prove \cref{thm:main} by a chain of equivalences:
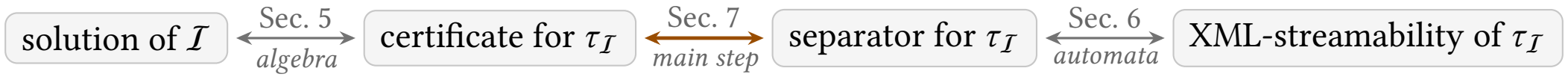
\[
\begin{tikzpicture}[baseline=(s.base)]
  \node[xml chain box, anchor=west] (s) at (0,0) {solution of~$\sysI$};
  \node[xml chain box, anchor=west] (c) at ($(s.east)+(1.2,0)$)
    {certificate for~$\dtdI$};
  \node[xml chain box, anchor=west] (p) at ($(c.east)+(1.2,0)$)
    {separator for~$\dtdI$};
  \node[xml chain box, anchor=west] (x) at ($(p.east)+(1.2,0)$)
    {XML-streamability of~$\dtdI$};
  \draw[xml chain link] (s) -- (c)
      node[midway, xml chain sec] {Sec.~\ref{sec:weights}}
      node[midway, xml chain gloss] {algebra};
  \draw[xml chain heart] (c) -- (p)
      node[midway, xml chain sec] {Sec.~\ref{sec:certsep}}
      node[midway, xml chain gloss] {main step};
  \draw[xml chain link] (p) -- (x)
      node[midway, xml chain sec] {Sec.~\ref{sec:parsing}}
      node[midway, xml chain gloss] {automata};
\end{tikzpicture}
\]
Certificates assign group elements to certain pairs of adjacent tags, and
  separators are regular languages over such pairs; we introduce both below.
For the reader's convenience, \cref{app:notation} is a cheat sheet of our
  notation, and \cref{app:three-links} summarises the three links in a table.
We first describe~$\dtdI$ and explain why finite automata find it hard to
  validate.
We then sketch the three links.
\Cref{sec:construction} constructs~$\dtdI$; we prove the middle link
  at the end, as it needs certificates and separators.

\begin{ideabox}
\paragraph{\texorpdfstring{\ideaicon~}{}Prototype Solution.}
We construct~$\dtdI$ so that every validator for~$\dtdI$ hides a finite group
  within its states, and this group eventually gives a solution of~$\sysI$.
The documents never see the elements of this group: they show up only as
  the validator reads tags.
Think of the validator as storing just one group element, initially~$\gid$,
  which it multiplies by the weight of each pair of adjacent tags.
Inserting certain trees at many places in a document yields a document
  again, so by such insertions we can steer the validator into ignoring
  these trees: their weights multiply to~$\gid$.
We shape the trees so that these products force the equations of~$\eqs$,
  and thus $\dtdI$ tricks every validator into checking them.
This almost gives a solution: it remains to ensure that~$g_\marked\neq\gid$.
The weight products of the wanted root list~$\listW$ and the prohibited
  list~$\listP$ differ by~$g_\marked$, so if $g_\marked$ were~$\gid$, the
  validator could not tell them apart.
\end{ideabox}

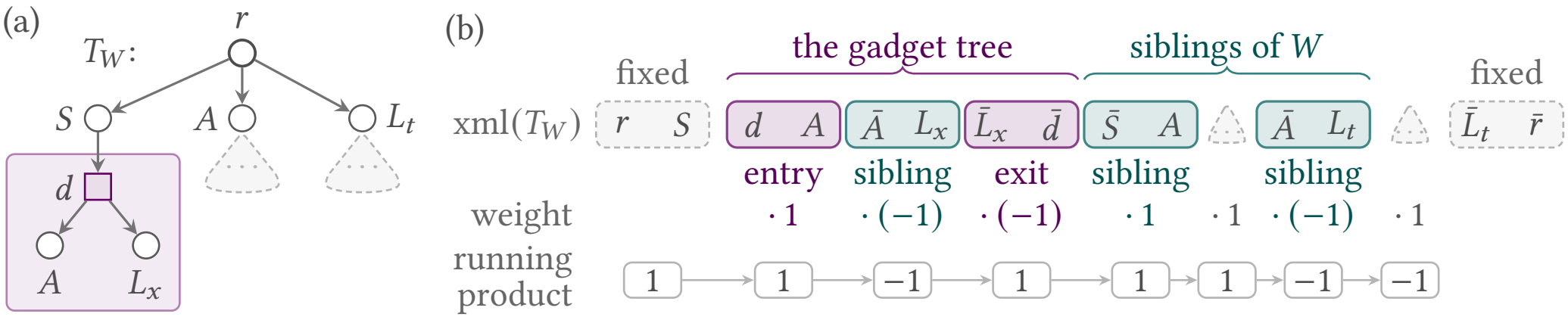
\begin{figure}[h]
\centering
\begin{tikzpicture}[x=0.84cm, y=0.57cm,
    baseline=(current bounding box.north)]
  \path[use as bounding box] (-1.0,-4.0) rectangle (3.4,0.6);
  \path[xml gadget region] (-0.95,-1.55) rectangle (0.85,-3.95);
  \node[bbe root]  (r)  at (1.5,0)        {};
  \node[bbe world] (s)  at (0,-1)         {};
  \node[bbe world] (a)  at (1.5,-1)       {};
  \node[bbe world] (l)  at (2.75,-1)      {};
  \node[xml gadget, draw=bbeViolet, fill=bbeViolet!13] (d) at (0,-2.05) {};
  \node[bbe world] (aa) at (-0.5,-2.95)   {};
  \node[bbe world] (ll) at (0.5,-2.95)    {};
  \draw[bbe edge] (r) -- (s);
  \draw[bbe edge] (r) -- (a);
  \draw[bbe edge] (r) -- (l);
  \draw[bbe edge] (s) -- (d);
  \draw[bbe edge] (d) -- (aa);
  \draw[bbe edge] (d) -- (ll);
  \foreach \n in {a,l} {
    \draw[xml insertion] (\n.south) -- ++(-0.38,-0.7)
      to[out=-90, in=-90, looseness=0.6] ++(0.76,0) -- cycle;
    \node[xml insertion dots] at ([yshift=-0.3cm]\n.south) {$\ldots$};
  }
  \node[bbe label, anchor=south] at ([yshift=-1pt]r.north) {$\rootl$};
  \node[bbe label, anchor=east] at (0.55,0) {$\treeW$:};
  \node[bbe label, anchor=east]  at ([xshift=1pt]s.west)   {$\slotS$};
  \node[bbe label, anchor=east]  at ([xshift=1pt]a.west)   {$\portA$};
  \node[bbe label, anchor=west]  at ([xshift=-1pt]l.east)  {$\roleL{\marked}$};
  \node[bbe label, anchor=east]  at ([xshift=1pt]d.west)   {$d$};
  \node[bbe label, anchor=north] at ([yshift=1pt]aa.south) {$\portA$};
  \node[bbe label, anchor=north] at ([yshift=1pt]ll.south) {$\roleL{x}$};
  \node[bbe label, anchor=south west, inner sep=0pt] at (-1.0,0.2) {(a)};
\end{tikzpicture}
\hfill
\begin{tikzpicture}[x=0.52cm, y=0.84cm,
    baseline=(current bounding box.north)]
  \def\g{0.9}
  \path[use as bounding box] (-2.85,-1.95) rectangle (14.5+2*\g,1.15);
  \path[xml fixed] (-0.3,-0.24) rectangle (1.6,0.24);
  \path[xml fixed] (12.25+2*\g,-0.24) rectangle (14.15+2*\g,0.24);
  \foreach \k/\st in {2/xml private, 4/xml shared, 6/xml private,
      8/xml shared}
    \path[\st] (\k+0.35-0.45,-0.24) rectangle (\k+0.35+1.45,0.24);
  \path[xml shared] (10+0.35-0.45+\g,-0.24) rectangle (10+0.35+1.45+\g,0.24);
  \foreach \t [count=\k from 0] in {\rootl, \slotS}
    \node[xml tag] at (\k+0.15,0) {$\t$};
  \foreach \t [count=\k from 2] in {d, \portA, \cl{\portA}, \roleL{x},
      \clroleL{x}, \cl{d}, \cl{\slotS}, \portA}
    \node[xml tag] at (\k+0.35,0) {$\t$};
  \foreach \t [count=\k from 10] in {\cl{\portA}, \roleL{\marked}}
    \node[xml tag] at (\k+0.35+\g,0) {$\t$};
  \foreach \t [count=\k from 12] in {\clroleL{\marked}, \cl{\rootl}}
    \node[xml tag] at (\k+0.7+2*\g,0) {$\t$};
  \foreach \c in {9.85+0.5*\g, 12.025+1.5*\g} {
    \draw[xml insertion] (\c,0.22) -- ++(-0.3,-0.33)
      to[out=-90, in=-90, looseness=0.6] ++(0.6,0) -- cycle;
    \node[xml insertion dots, font=\tiny] at (\c,-0.08) {$\ldots$};
  }
  \draw[bbe brace=bbeViolet!80] (1.9,0.3) -- (7.8,0.3)
    node[midway, above=6pt, bbe note, text=bbeViolet!85!black]
    {the gadget tree};
  \draw[bbe brace=bbeTeal!80] (7.9,0.3) -- (11.8+\g,0.3)
    node[midway, above=6pt, bbe note, text=bbeTeal!85!black]
    {siblings of~$\listW$};
  \node[bbe note, anchor=base] at (0.65,0.42) {fixed};
  \node[bbe note, anchor=base] at (13.2+2*\g,0.42) {fixed};
  \foreach \k/\kind/\c/\w in {2/entry/bbeViolet/\gid,
      4/sibling/bbeTeal/(\mone), 6/exit/bbeViolet/(\mone),
      8/sibling/bbeTeal/\gid, 10+\g/sibling/bbeTeal/(\mone)} {
    \node[xml kind=\c] at (\k+0.85,-0.62) {\kind};
    \node[xml weight=\c] at (\k+0.85,-1.05) {$\cdot\,\w$};
  }
  \foreach \c in {9.85+0.5*\g, 12.025+1.5*\g}
    \node[xml weight=bbeNote] at (\c,-1.05) {$\cdot\,\gid$};
  \node[xml product] (p0) at (0.65,-1.62) {$\gid$};
  \foreach \x/\c [count=\i] in {2.85/\gid, 4.85/\mone, 6.85/\gid,
      8.85/\gid, 9.85+0.5*\g/\gid, 10.85+\g/\mone, 12.025+1.5*\g/\mone}
    \node[xml product] (p\i) at (\x,-1.62) {$\c$};
  \foreach \i [count=\j] in {0,...,6}
    \draw[xml step] (p\i) -- (p\j);
  \node[bbe note, anchor=base east] at (-0.6,-1.05) {weight};
  \node[bbe note, anchor=east, align=right] (rp) at (-0.6,-1.62)
    {running\\[-2pt]product};
  \node[bbe note, anchor=west] at (rp.west |- 0,0) {$\xml(\treeW)$};
  \node[bbe label, anchor=south west, inner sep=0pt] at (-2.85,0.8) {(b)};
\end{tikzpicture}
\vspace{-0.6em}
\caption{(a) A document~$\treeW$ for \cref{ex:system} ($\marked=x$): the
  square is the gadget node~$d$ of $xx=\unit$, and the violet box a gadget
  tree;
  gadget forests may be inserted, \eg at the grey shapes.
(b) Its encoding: each coloured pair of tags (entries and exits violet,
  siblings teal; $\cl{\portA}\,\roleL{x}$ occurs twice, once
  as~$\cl{\portA}\,\roleL{\marked}$) has a weight in~$\Z^{\times}$, and the
  last row shows the product of the weights read so far.
The gadget tree multiplies to $\gid\cdot(\mone)\cdot(\mone)=\gid$, and the
  siblings of~$\listW$ to $\gid\cdot(\mone)=\mone$.
With~$\listP$, whose siblings $\cl{\slotS}\,\portB$
  and~$\cl{\portB}\,\roleL{\marked}$ have weight~$\gid$, the product ends
  with~$\gid$.}
\Description{A visualisation of an XML document together with its
  encoding divided into blocks, their weights, and the running products.}
\label{fig:overview}
\vspace{-0.5\baselineskip}
\end{figure}

\paragraph{The DTD\@.}\label{par:dtd}
Below their root, the documents of the forthcoming DTD~$\dtdI$ have nodes of
  two kinds, which alternate between the levels of the tree
  (\cref{fig:overview}(a)): \emph{slot nodes} (circles), labelled by
  \emph{slot labels}, and \emph{gadget nodes} (squares), labelled by
  \emph{gadget labels}, or \emph{gadgets} for short.
Every equation of~$\sysI$ has its own gadget, and the rule
  of~$\dtdI$ for this gadget permits finitely many child lists, each made of
  slot labels.
For technical reasons, we also need auxiliary gadgets, whose rules
  permit finitely many such lists (see Wiring and the Calibration
  Gadget below).
A \emph{gadget tree} is a locally valid tree whose root is a gadget node,
  and a \emph{gadget forest} is a (possibly empty) forest of gadget
  trees.
Every slot label permits all sequences of gadgets as child lists, the
  empty one included.
Hence inserting a gadget forest anywhere among the children of a slot
  node of a document of~$\dtdI$ yields a document again.

The \emph{root list} of a tree is the child list of its root.
The rule of~$\rootl$ in~$\dtdI$ permits a single (wanted) root list
  $\listW=\slotS\,\portA\,\roleL{\marked}$ of slot labels, where $\marked$ is
  the marked variable of~$\sysI$.
Our proof compares it with
  another (prohibited) list $\listP=\slotS\,\portB\,\roleL{\marked}$, which
  differs from~$\listW$ only in its middle label (the roles of these slot
  labels are explained below).
A tree with root list~$\listP$ is not a document of~$\dtdI$, even if it
  satisfies the rules at all other nodes.
For the DTD, telling $\listW$ from~$\listP$ is trivial: only the rule
  of~$\rootl$ is involved.
For a validator, which reads encodings with only constant-size memory, it
  is a challenge: by design, gadgets permit child lists in which $\slotS$
  is followed by~$\portB$, and child lists in which $\portB$ is followed
  by~$\roleL{\marked}$, so the pairs of
  consecutive labels of~$\listP$ also occur deep inside documents.

\paragraph{What a Validator Must Do.}\label{par:validator}
A validator for~$\dtdI$ accepts the encodings of the documents of~$\dtdI$
  and rejects those of all other trees.
Every document~$T$ has root label~$\rootl$ and root list~$\listW$, so
  its encoding is
\[
  \xml(T)=\rootl\,\slotS\ \cdots\ \cl{\slotS}\,\portA\ \cdots\ \cl{\portA}\,
  \roleL{\marked}\ \cdots\ \clroleL{\marked}\,\cl{\rootl},
\]
where each~$\cdots$ stands for the encoding of a gadget forest
  (\cref{fig:overview}(b)).
The first two and the last two tags are thus the same in all documents; we
  call them the \emph{fixed tags}.
The tags between them split into disjoint pairs of adjacent tags, the
  \emph{blocks} (coloured in \cref{fig:overview}(b)).
For a gadget~$d$ and slot labels $v$ and~$v'$, a block is
  (i)~an \emph{entry}~$d\,v$, the opening tags of a gadget node and of its
  first (slot) child,
  (ii)~a \emph{sibling}~$\cl{v}\,v'$, the closing tag of a slot node and the
  opening tag of the next child of the same parent, or
  (iii)~an \emph{exit}~$\cl{v}\,\cl{d}$, the closing tags of the last child
  of a gadget node and of the gadget node itself.
Note that a sibling is a pair of tags, not a node: the \emph{siblings} of
  a child list $z_1\cdots z_m$ are the pairs $\cl{z}_k\,z_{k+1}$ for $k<m$.
A finite automaton can easily verify the obvious consistency conditions,
  the \emph{block checks}: that the fixed tags are in place, and that the
  remaining tags split into pairs, each of which occurs as a block
  (i)--(iii) somewhere in some gadget tree.
For~$\dtdI$, the block checks almost suffice for validation
  (\cref{lem:root-bodies}): every tree whose encoding passes
  them has root label~$\rootl$, satisfies the rules at all nodes other than
  the root, and, by design, has root list $\listW$ or~$\listP$.
We derive this from the lists that the gadgets permit (\cref{obs:paths});
  see \emph{Why the Block Checks Work} below.
Thus a validator has to make a single decision between $\listW$
  and~$\listP$, and two features of~$\dtdI$ make this decision hard.
\phantomsection\desclabel{(\hollowheart)}{feat:siblings}~First, a~%
  sibling~$\cl{v}\,v'$ shows the labels of two consecutive children,
  but not the label of their parent; hence a sibling below the root looks
  the same as a sibling below any gadget node.
This is exactly why $\listP$ passes the block checks, as~$\listW$ does: the
  siblings of both lists also occur in gadget trees.
\phantomsection\desclabel{(\hollowheartdown)}{feat:forests}~Second, a
  gadget forest may be inserted below any slot node, and the
  resulting tree has the same root list and still satisfies the rules at all
  nodes other than the root; so the answer of a validator must not depend
  on the inserted forests.
A \emph{separator} (\cref{def:separator}) implements this decision.
It is a regular language containing the word of blocks of every
  document, even with inserted forests~\ref{feat:forests}, but not that of
  any other tree whose encoding passes the block checks, even with root
  list~$\listP$~\ref{feat:siblings}.
\Cref{sec:parsing} (p.~\pageref{sec:parsing}) closes our chain: $\dtdI$ is
  XML-streamable exactly when it has a separator.\looseness=-1

\paragraph{From a Solution to a Validator.}\label{par:grautomaton}
A solution yields a validator through a certificate, so we start with
  certificates: what they are, and why they yield validators.
To tell $\listW$ from~$\listP$, we employ a \emph{group register
  automaton}~\cite[Sec.~4]{SegoufinSirangelo07}, a \emph{grautomaton} for
  short: a finite automaton storing one element of a fixed finite group,
  initially the identity~$\gid$.
Every block has a \emph{weight}, an element of this group.
Between the fixed tags, the grautomaton reads the input block by block
  and multiplies the stored element by the weight of each.
The stored element is thus the \emph{running product} of the weights of
  the blocks read so far, in reading order (\cref{fig:overview}(b)).
The weight of a block depends only on its two tags, not on its location.
An entry~$d\,v$ and an exit~$\cl{v}\,\cl{d}$ reveal their gadget~$d$, so
  their weights are \emph{private} to~$d$; a sibling~$\cl{v}\,v'$ does not
  reveal its parent~\ref{feat:siblings}, so its weight is \emph{shared} by the
  root and all gadgets.
In other words, private weights are local to a gadget, while shared
  weights are global.

\phantomsection\desclabel{(\hollowdiamond)}{ass:gadgets}~Suppose~that, for
  every child list that a gadget permits, the weights of its entry,
  siblings, and exit multiply to~$\gid$.
Then every gadget tree leaves the running product unchanged, even with
  further gadget trees inserted inside it.
This takes care of~\ref{feat:forests}: the forests inserted below slot
  nodes go unnoticed.
Hence, if the input passes the block checks, the grautomaton ends with
  the product of the weights of the two siblings of the root list: of
  $\listW$ for a document, and of~$\listP$ otherwise.
\phantomsection\desclabel{(\blackdiamond)}{ass:products}~If~these~two
  products differ, as in \cref{fig:overview}(b), the grautomaton separates
  $\listW$ from~$\listP$: we let it accept when it ends with the product
  for~$\listW$.
One can check that the words of blocks it accepts form a separator, and
  with the block checks, it becomes a validator.
Weights meeting both assumptions, \ref{ass:gadgets} on the gadgets
  and~\ref{ass:products} on the two products, form a \emph{certificate}
  (\cref{def:certificate}): a map from the blocks (pairs of tags, depending
  only on~$\dtdI$) to a finite group.
Note that the trees do not encode solutions of~$\sysI$: 
the equations constrain the weights, and certificates 
exist~exactly~when~$\sysI$~has~a~solution.

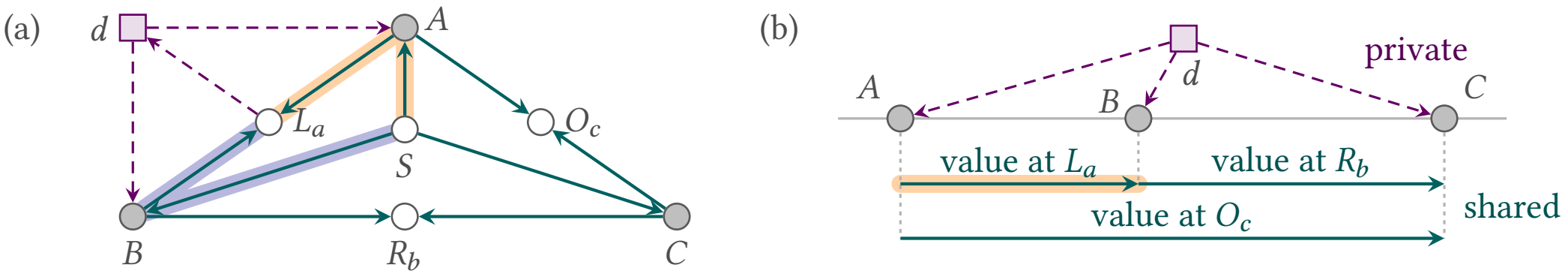
\begin{figure}[h]
\centering
\begin{tikzpicture}[x=1cm, y=0.64cm,
    baseline=(current bounding box.north)]
  \path[use as bounding box] (-3.55,-1.6) rectangle (2.95,1.8);
  \node[bbe world]  (s)  at (0,0.2)     {};
  \node[xml port]   (a)  at (0,1.6)     {};
  \node[xml port]   (b)  at (-2.4,-1)   {};
  \node[xml port]   (c)  at (2.4,-1)    {};
  \node[bbe world]  (la) at (-1.2,0.3)  {};
  \node[bbe world]  (oc) at (1.2,0.3)   {};
  \node[bbe world]  (rb) at (0,-1)      {};
  \node[xml own gadget] (d) at (-2.4,1.6) {};
  \draw[xml sibling] (s) -- (a);
  \draw[xml sibling] (s) -- (b);
  \draw[xml sibling] (s) -- (c);
  \draw[xml sibling] (a) -- (la);
  \draw[xml sibling] (b) -- (la);
  \draw[xml sibling] (b) -- (rb);
  \draw[xml sibling] (c) -- (rb);
  \draw[xml sibling] (a) -- (oc);
  \draw[xml sibling] (c) -- (oc);
  \draw[xml entry] (d) -- (a);
  \draw[xml entry] (d) -- (b);
  \draw[xml entry] (la) -- (d);
  \begin{scope}[on background layer]
    \draw[xml follow b] (s) -- (b) -- (la);
    \draw[xml follow] (s) -- (a) -- (la);
  \end{scope}
  \node[bbe label, anchor=north] at ([yshift=1pt]s.south)  {$\slotS$};
  \node[bbe label, anchor=base west, inner sep=0pt]
    at ([xshift=1.5pt,yshift=-0.5pt]a.east) {$\portA$};
  \node[bbe label, anchor=north] at ([yshift=1pt]b.south)  {$\portB$};
  \node[bbe label, anchor=north] at ([yshift=1pt]c.south)  {$\portC$};
  \node[bbe label, anchor=west]  at ([xshift=-1pt]la.east) {$\roleL{a}$};
  \node[bbe label, anchor=west]  at ([xshift=-1pt]oc.east) {$\roleO{c}$};
  \node[bbe label, anchor=north] at ([yshift=1pt]rb.south) {$\roleR{b}$};
  \node[bbe label, anchor=east]  at ([xshift=1pt]d.west)   {$d$};
  \node[bbe label, anchor=north west, inner sep=0pt] at (-3.55,1.8) {(a)};
\end{tikzpicture}
\hfill
\begin{tikzpicture}[x=1cm, y=0.64cm,
    baseline=(current bounding box.north)]
  \path[use as bounding box] (-0.75,-1.6) rectangle (6.4,1.8);
  \draw[xml line] (-0.05,0.35) -- (5.85,0.35);
  \node[xml port]   (a) at (0.5,0.35) {};
  \node[xml port]   (b) at (2.6,0.35) {};
  \node[xml port]   (c) at (5.3,0.35) {};
  \node[xml own gadget] (d) at (3.0,1.45) {};
  \draw[xml entry] (d) -- (a);
  \draw[xml entry] (d) -- (b);
  \draw[xml entry] (d) -- (c);
  \draw[xml guide] (a.south) -- (0.5,-1.3);
  \draw[xml guide] (b.south) -- (2.6,-0.55);
  \draw[xml guide] (c.south) -- (5.3,-1.3);
  \begin{scope}[on background layer]
    \draw[xml follow] (0.5,-0.55) -- (2.6,-0.55);
  \end{scope}
  \draw[xml sibling] (0.5,-0.55) -- (2.6,-0.55)
    node[xml value label, midway, above] {value at~$\roleL{a}$};
  \draw[xml sibling] (2.6,-0.55) -- (5.3,-0.55)
    node[xml value label, midway, above] {value at~$\roleR{b}$};
  \draw[xml sibling] (0.5,-1.3) -- (5.3,-1.3)
    node[xml value label, midway, above] {value at~$\roleO{c}$};
  \node[bbe label, anchor=south east] at ([xshift=1pt,yshift=-1pt]a.north west)
    {$\portA$};
  \node[bbe label, anchor=base east, inner sep=0pt]
    at ([xshift=-1pt,yshift=1.5pt]b.west) {$\portB$};
  \node[bbe label, anchor=south west] at ([xshift=-1pt,yshift=-1pt]c.north east)
    {$\portC$};
  \node[bbe label, anchor=north, inner sep=0pt]
    at ([xshift=2pt,yshift=-1.5pt]d.south) {$d$};
  \node[xml kind=bbeViolet, anchor=base west] at (4.55,1.15) {private};
  \node[xml kind=bbeTeal, anchor=base west] at (5.42,-1.02) {shared};
  \node[bbe label, anchor=north west, inner sep=0pt] at (-0.75,1.8) {(b)};
\end{tikzpicture}
\vspace{-0.6em}
\caption{(a) Solid: an edge from $v$ to~$v'$ means that $v\,v'$ occurs in
  a list that some gadget permits; shown are the edges out of~$\slotS$,
  which the calibration gadget (below) provides, and into the role copies
  of an equation $ab=c$.
Dashed: the entries $d\,\portA$ and $d\,\portB$ and the common exit
  $\clroleL{a}\,\cl{d}$ of its gadget~$d$, for the two lists
  $\portA\,\roleL{a}$ and~$\portB\,\roleL{a}$ of the comparison of
  $\portA$ with~$\portB$ at~$\roleL{a}$.
Highlighted: the two paths from~$\slotS$ along which the value
  at~$\roleL{a}$ is measured.
(b) The gadget~$d$ gives each port (shaded) a position on a line, set by
  its entries; the value at $\roleL{a}$, $\roleR{b}$, or~$\roleO{c}$ is the
  distance between the positions of its two ports.
For $xx=\unit$, put $a=b=x$ and $c=\unit$.}
\Description{Two panels: the edges of the sibling graph around the gadget
  of an equation ab=c, and the ports A, B, and C on a line with the three
  comparisons of this gadget drawn as arrows between them.}
\label{fig:running}
\vspace{-1\baselineskip}
\end{figure}

\paragraph{Equations as Gadgets.}
We start with the direction that shapes the gadgets: every certificate
  yields a solution of~$\sysI$; the converse will be discussed once all
  gadgets are described.
We design the child lists of a gadget so that~\ref{ass:gadgets}, imposed
  on all of them at once, forces an equation on the shared weights of their
  siblings: the private weights of the gadget cancel.
The variables of an equation $ab=c$ play three \emph{roles}: $a$ is the
  \emph{left factor}, $b$ the \emph{right factor}, and $c$ the
  \emph{output}.
Every variable~$y$ thus gives rise to three slot labels $\roleL{y}$,
  $\roleR{y}$, and~$\roleO{y}$, its \emph{role copies}, one per role.
Three further slot labels, called the \emph{ports}, are the same for all
  equations; we denote them $\portA$, $\portB$, and~$\portC$ (for lack of
  more imaginative names), but they are unrelated to the variables $a$,
  $b$, and~$c$.
The gadget for $ab=c$ permits six child lists: a
  node of this gadget has two children, first a port, then a role copy
  (as in \cref{fig:overview}(a), with the list $\portA\,\roleL{x}$).
The copy~$\roleL{a}$ comes after $\portA$ or~$\portB$, $\roleR{b}$ after
  $\portB$ or~$\portC$, and $\roleO{c}$ after $\portA$ or~$\portC$
  (edges of the graph in \cref{fig:running}(a)).
Two such lists with the same role copy form the \emph{comparison} of
  their ports~at~this~copy.

\phantomsection\label{par:sibweights}%
Let $\wsib{v}{v'}$ denote the weight of the sibling~$\cl{v}\,v'$.
By~\ref{ass:gadgets}, gadget forests leave the running product unchanged,
  so the grautomaton ends with
  $\wsib{\slotS}{\portA}\,\wsib{\portA}{\roleL{\marked}}$ on a tree with
  root list~$\listW$ and with
  $\wsib{\slotS}{\portB}\,\wsib{\portB}{\roleL{\marked}}$ on one with root
  list~$\listP$.
Assumption~\ref{ass:products} says that these differ, that is, that
  $(\wsib{\slotS}{\portA}\,\wsib{\portA}{\roleL{\marked}})\,
  \inv{(\wsib{\slotS}{\portB}\,\wsib{\portB}{\roleL{\marked}})}$ is not the
  identity.
\phantomsection\label{par:values}%
We define this element at every role copy: for a variable~$y$, the
  \emph{value} at~$\roleL{y}$ is
  $(\wsib{\slotS}{\portA}\,\wsib{\portA}{\roleL{y}})\,
  \inv{(\wsib{\slotS}{\portB}\,\wsib{\portB}{\roleL{y}})}$; the value
  at~$\roleR{y}$ is defined likewise with the ports $\portB$ and~$\portC$,
  and the value at~$\roleO{y}$ with $\portA$ and~$\portC$
  (\cref{sec:construction}).
A value consists of shared weights only, taken along the two paths of
  \cref{fig:running}(a) from~$\slotS$ to the copy (highlighted
  for~$\roleL{a}$; the siblings from~$\slotS$ to the ports come from the
  calibration gadget below).
\phantomsection\label{par:marked-value}%
So~\ref{ass:products} says that the value at~$\roleL{\marked}$ is not the
  identity, and values are meant to represent a solution of~$\sysI$: each
  variable is assigned the value at its role copies.

\phantomsection\label{par:multiplies}%
A gadget enforces its equation: for the gadget~$d$ of $ab=c$,
  \ref{ass:gadgets}
  forces the value at~$\roleL{a}$ times the value at~$\roleR{b}$ to be the
  value at~$\roleO{c}$, independently of the private weights of~$d$.
Indeed, the lists $\portA\,\roleL{a}$ and~$\portB\,\roleL{a}$ of~$d$
  share their exit.
For a slot label~$v$, write $\wentry{d}{v}$ for the weight of the entry~$d\,v$
  and~$\wexit{v}{d}$ for that of the exit~$\cl{v}\,\cl{d}$; both are
  private to~$d$.
By~\ref{ass:gadgets}, the weights of each list multiply to~$\gid$:
\[
  \wentry{d}{\portA}\cdot\wsib{\portA}{\roleL{a}}\cdot
    \wexit{\roleL{a}}{d}
  =\gid
  =\wentry{d}{\portB}\cdot\wsib{\portB}{\roleL{a}}\cdot
    \wexit{\roleL{a}}{d},
  \quad\text{hence}\quad
  \wentry{d}{\portA}\cdot\wsib{\portA}{\roleL{a}}
  =\wentry{d}{\portB}\cdot\wsib{\portB}{\roleL{a}}{:}
\]
  the common exit weight cancels.
Thus $\wsib{\portA}{\roleL{a}}\cdot\inv{\wsib{\portB}{\roleL{a}}}
  =\inv{\wentry{d}{\portA}}\cdot\wentry{d}{\portB}$, and the value
  at~$\roleL{a}$ is
\[
  (\wsib{\slotS}{\portA}{\cdot}\wsib{\portA}{\roleL{a}}){\cdot}
    \inv{(\wsib{\slotS}{\portB}{\cdot}\wsib{\portB}{\roleL{a}})}
  =\wsib{\slotS}{\portA}{\cdot}\bigl(\wsib{\portA}{\roleL{a}}{\cdot}
    \inv{\wsib{\portB}{\roleL{a}}}\bigr){\cdot}\inv{\wsib{\slotS}{\portB}}
  =\wsib{\slotS}{\portA}{\cdot}\inv{\wentry{d}{\portA}}{\cdot}
    \wentry{d}{\portB}{\cdot}\inv{\wsib{\slotS}{\portB}}
  =\inv{\nentry{d}{\portA}}{\cdot}\nentry{d}{\portB},
\]
  where $\nentry{d}{p}\deff\wentry{d}{p}\,\inv{\wsib{\slotS}{p}}$.
We call~$\nentry{d}{p}$ the \emph{position} of the port~$p$ in~$d$.
The picture is that of points on a line (\cref{fig:running}(b)): $d$
  places its three ports by choosing its entry weights, and the value
  at~$\roleL{a}$ is the distance between the positions of $\portA$
  and~$\portB$.
Every gadget chooses its own positions, but the distances between them
  are values, which do not depend on the gadget.
Likewise, the values at $\roleR{b}$ and~$\roleO{c}$ are
  $\inv{\nentry{d}{\portB}}\,\nentry{d}{\portC}$
  and~$\inv{\nentry{d}{\portA}}\,\nentry{d}{\portC}$.
As along a line, the distance from $\portA$ to~$\portB$
  followed by that from $\portB$ to~$\portC$ is the one from $\portA$
  to~$\portC$: the first value times the second is the third.

\paragraph{Wiring and the Calibration Gadget.}\label{par:wiring}
Two technicalities still separate these values from a solution
  (\cref{sec:construction}).
First, the role copies $\roleL{y}$, $\roleR{y}$, and~$\roleO{y}$ of a
  variable are different labels, labelling different nodes, and so far
  nothing relates the values at them.
We therefore add gadgets for the \emph{wiring equations} $y\unit=y$ and
  $\unit y=y$ of every variable~$y$, which every solution obviously
  satisfies.
They relate $\roleL{y}$ and~$\roleR{y}$ to~$\roleO{y}$ if the values at
  the copies of the unit variable~$\unit$ are the identity.
Second, nothing makes these values the identity yet.
This is the job of the \emph{calibration gadget}, whose lists are the
  six lists of the equation $\unit\unit=\unit$, each preceded by the start
  label~$\slotS$ of the root lists.
Two of them ending with the same role copy, such as
  $\slotS\,\portA\,\roleL{\unit}$ and~$\slotS\,\portB\,\roleL{\unit}$, are
  the two paths from~$\slotS$ to this copy, with the same entry and exit.
So by~\ref{ass:gadgets}, their siblings have equal products, and the value
  at this copy is the identity.
The calibration gadget has a \emph{second job}: it makes the
  siblings $\cl{\slotS}\,\portA$ and~$\cl{\slotS}\,\portB$ of the root lists
  occur in gadget trees.
Altogether, the values at the three role copies of each variable~$y$
  coincide; we call this value~$g_y$, and $g_\unit$ is the identity.
As gadgets multiply, $g_a\,g_b=g_c$ for every equation $ab=c$, and
  $g_\marked\neq\gid$ by~\ref{ass:products}, as $g_\marked$ is the value
  at~$\roleL{\marked}$: the elements~$g_y$ form a solution of~$\sysI$.

\phantomsection\label{par:conversely}%
Conversely, a solution of~$\sysI$ yields a certificate (\cref{sec:weights}),
  which completes the path from a solution to a validator.
The shared weights come first: for every variable~$y$, the siblings
  $\cl{\portA}\,\roleL{y}$, $\cl{\portB}\,\roleR{y}$,
  and~$\cl{\portA}\,\roleO{y}$ get the weight~$g_y$, and all other siblings
  get~$\gid$; then the value at every role copy of~$y$ is~$g_y$ (in
  \cref{fig:overview}(b), the sibling $\cl{\portA}\,\roleL{x}$ has the
  weight $g_x=\mone$).
The private weights follow: as $g_a\,g_b=g_c$, the gadget for $ab=c$ can
  place its ports at positions with the distances $g_a$, $g_b$,
  and~$g_c$ (\cref{fig:running}(b)).

\paragraph{Why the Block Checks Work.}
The gadgets of~$\dtdI$ are now complete: one for every equation of~$\sysI$
  and every wiring equation, and the calibration gadget.
In all their lists, $\slotS$ is followed only by a port, and a port only
  by a role copy, which ends the list and follows only its two ports
  (\cref{fig:running}(a)).
Take a tree whose encoding passes the block checks.
At a gadget node, the entry and exit reveal the gadget~$d$, so the
  child list starts with the first label of a list of~$d$ and ends with the
  last label of one; its siblings occur in gadget trees.
So $d$~permits it, by the above.
At the root, the fixed tags take over: the list starts with~$\slotS$ and
  ends with~$\roleL{\marked}$, so it is $\listW$ or~$\listP$, the two lists
  from~$\slotS$ to~$\roleL{\marked}$ (\cref{obs:paths}).

\paragraph{From a Validator to a Solution.}\label{par:homes}
It remains to show that every validator yields a certificate, and thereby a
  solution; this is the main step of our proof (\cref{sec:certsep}, stated
  there for separators).
The idea is to steer the validator back to a few distinguished states after
  every block, so that the blocks permute these states; the permutations
  will be the weights.
The maps by which words act on the states of a validator form a monoid,
  halfway to a group.
But a gadget tree may change the state, unlike under~\ref{ass:gadgets},
  and blocks need not act by permutations.
For instance, an automaton for a separator may run the grautomaton of
  \cref{fig:overview}(b) and record the parity of the number of blocks it
  has read (\cref{ex:states}); with the block
  checks, it is a validator whose states are pairs of a stored element and
  a parity.
The gadget tree of \cref{fig:overview}(a) has three blocks, so reading it
  flips the parity.
However, by~\ref{feat:forests}, the answer of a validator does not depend
  on the gadget forests inserted below slot nodes, so we may insert forests
  that lead the validator back to the distinguished states.

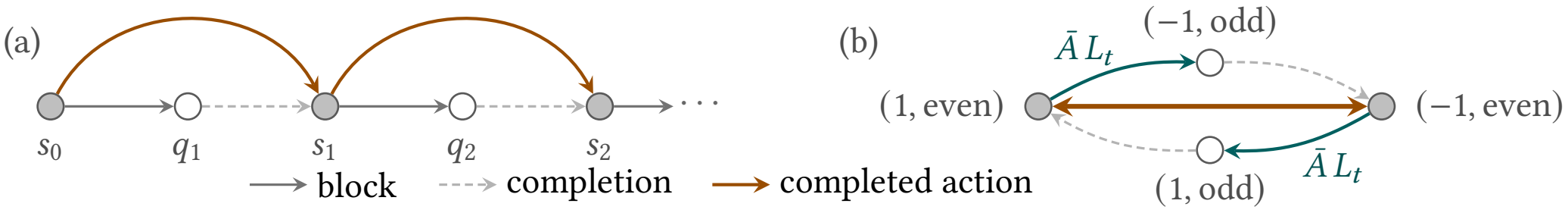
\begin{figure}[h]
\centering
\begin{tikzpicture}[x=1.2cm, y=0.56cm,
    baseline=(current bounding box.north)]
  \path[use as bounding box] (-0.35,-1.4) rectangle (5.42,1.25);
  \node[xml home]  (s0) at (0,0) {};
  \node[bbe world] (q1) at (1,0) {};
  \node[xml home]  (s1) at (2,0) {};
  \node[bbe world] (q2) at (3,0) {};
  \node[xml home]  (s2) at (4,0) {};
  \node[bbe note]  (dd) at (4.75,0) {$\cdots$};
  \draw[bbe edge] (s0) -- (q1);
  \draw[xml completion] (q1) -- (s1);
  \draw[bbe edge] (s1) -- (q2);
  \draw[xml completion] (q2) -- (s2);
  \draw[bbe edge] (s2) -- (dd);
  \draw[xml completed] (s0) to[out=62, in=118, looseness=1.1] (s1);
  \draw[xml completed] (s1) to[out=62, in=118, looseness=1.1] (s2);
  \foreach \n/\t in {s0/s_0, q1/q_1, s1/s_1, q2/q_2, s2/s_2}
    \node[bbe label, anchor=north] at ([yshift=-1pt]\n.south) {$\t$};
  \draw[bbe edge] (1.45,-1.22) -- ++(0.42,0);
  \node[bbe legend] at (1.89,-1.22) {block};
  \draw[xml completion] (2.83,-1.22) -- ++(0.42,0);
  \node[bbe legend] at (3.27,-1.22) {completion};
  \draw[xml completed] (4.82,-1.22) -- ++(0.42,0);
  \node[bbe legend] at (5.26,-1.22) {completed action};
  \node[bbe label, anchor=north west, inner sep=0pt] at (-0.35,1.25) {(a)};
\end{tikzpicture}%
\hfill%
\begin{tikzpicture}[x=1cm, y=0.56cm,
    baseline=(current bounding box.north)]
  \path[use as bounding box] (-1.75,-1.25) rectangle (4.77,1.25);
  \node[xml home]  (l) at (0,0)      {};
  \node[xml home]  (r) at (3,0)      {};
  \node[bbe world] (t) at (1.5,0.68)  {};
  \node[bbe world] (b) at (1.5,-0.68) {};
  \draw[xml sibling] (l) to[bend left=16]
    node[xml value label, pos=0.5, above left=-1pt]
    {$\cl{\portA}\,\roleL{\marked}$} (t);
  \draw[xml completion] (t) to[bend left=16] (r);
  \draw[xml sibling] (r) to[bend left=16]
    node[xml value label, pos=0.5, below right=-1pt]
    {$\cl{\portA}\,\roleL{\marked}$} (b);
  \draw[xml completion] (b) to[bend left=16] (l);
  \draw[xml swap] (l) -- (r);
  \node[bbe label, anchor=east] at ([xshift=-1pt]l.west)
    {$(\gid,\text{even})$};
  \node[bbe label, anchor=west] at ([xshift=1pt]r.east)
    {$(\mone,\text{even})$};
  \node[bbe label, anchor=south, inner sep=1pt] at ([yshift=1.2pt]t.north)
    {$(\mone,\text{odd})$};
  \node[bbe label, anchor=north, inner sep=1pt] at ([yshift=-1.2pt]b.south)
    {$(\gid,\text{odd})$};
  \node[bbe label, anchor=north west, inner sep=0pt] at (-1.75,1.25) {(b)};
\end{tikzpicture}
\vspace{-0.6em}
\caption{(a) After every block, the completion of the state~$q_k$ reached
  leads back to a home state~$s_k$ (shaded).
(b) In the parity example (\cref{ex:states}), the even states are the home
  states, the gadget tree of \cref{fig:overview}(a) is the completion of the
  odd ones, and the teal sibling $\cl{\portA}\,\roleL{\marked}$, followed
  by a completion, swaps the home states.}
\Description{Two panels: a run of an automaton that alternates between
  blocks and completions, and the four states of the counting automaton of
  the running example with the transitions of one sibling and of its
  completions.}
\label{fig:completions}
\end{figure}

In what follows, we choose a set of states of minimum size such that from
  every state, the validator reaches one of them by reading an encoding of
  a gadget forest; we call them the \emph{home states}.
In the parity example (\cref{fig:completions}(b)), the two even states
  will do: the gadget tree of
  \cref{fig:overview}(a) leads from an odd state to the even state with the
  same stored element, and a single state would not, as gadget
  forests keep the stored element~\ref{ass:gadgets}.
For every state, we fix its \emph{completion}: a gadget forest that leads
  from it to a home state (in the example, the gadget tree of
  \cref{fig:overview}(a) or the empty forest).
After every block, the validator also reads the completion of the state
  reached (\cref{fig:completions}(a)).
This is possible, as every block leaves a slot node open: the one that an
  entry or a sibling has just opened, or the parent of the gadget node that
  an exit has just closed.
By~\ref{feat:forests}, the completion may be inserted below this slot node,
  as its first or next children.

A block followed by the completion of the state it reaches maps
  home states to home states; this is the \emph{completed action} of the
  block, and the minimality of the home states has two consequences.
First, if a gadget forest leads from a home state~$s$ to a home
  state~$s'$, then $s=s'$.
Otherwise, we could drop~$s$ from the home states.
Indeed, a state reaching~$s$ by a gadget forest reaches~$s'$ by this forest
  followed by the one from~$s$ to~$s'$, and the two form a gadget forest.
As a forest may follow every block, a gadget forest with completions after
  its blocks, read from a home state~$s$, is again a gadget forest (depending
  on~$s$, like the completions); its last completion leads to a home state,
  hence to~$s$.
So the completed actions of its blocks compose to the identity,
  as~\ref{ass:gadgets} requires of the weights.

Second, by the block checks, every block occurs in some gadget tree.
As just shown, its completed action is a factor in the
  composition of the completed actions of that tree's blocks, which is the
  identity.
As maps from a finite set to itself whose composition is the identity are
  bijections, every completed action permutes the home states.
In \cref{fig:completions}(b), each multiplies the stored element by its
  block's weight, reproducing the weights of \cref{fig:overview}(b).
We take these permutations as the weights, in the group of all
  permutations of the home states; in every gadget tree, they then multiply
  to~$\gid$~\ref{ass:gadgets}.
Finally, let the validator read $\rootl\,\slotS$, a completion leading to
  a home state, the siblings of~$\listW$ or of~$\listP$, each followed by
  a completion, and the closing fixed tags.
This encodes a tree with root list $\listW$ or~$\listP$ and gadget forests
  below slot nodes.
Only the tree for~$\listW$ is a document, so only its encoding is
  accepted.
As the closing tags agree, the siblings of~$\listW$ and of~$\listP$ lead
  to different home states, so the products of their permutations
  differ~\ref{ass:products}, making the permutations a certificate.

\section{The Construction: Gadgets, Ports, and Role Copies}
\label{sec:construction}

We fix a system $\sysI=(\vars,\unit,\eqs,\marked)$ and construct the
  DTD~$\dtdI$.
Its rules are simple; the work lies in choosing the right labels and
  the permitted child lists, which we state first and explain afterwards.

\paragraph{Slot Labels and Gadgets.}
We introduce the three \emph{ports} $\portA$, $\portB$, and~$\portC$, and
  the \emph{start label}~$\slotS$.
Both root lists start with~$\slotS$, and the value at every role copy is
  computed along paths from~$\slotS$ (\cref{sec:overview},
  p.~\pageref{par:values}).
For every variable $y\in\vars$, we introduce three further labels
  $\roleL{y}$, $\roleR{y}$, and~$\roleO{y}$, the \emph{role copies} of~$y$
  for its three roles in an equation: left factor, right factor, and output.
All these labels are distinct, even those with the same subscript, and they
  form the set
  $\slots\deff\{\slotS,\portA,\portB,\portC\}\cup
  {\{\roleL{y},\roleR{y},\roleO{y}\colon y\in\vars\}}$ of \emph{slot labels}.
Different occurrences of a variable in the same role use the same label, so
  that they will share one value, while different roles use different labels.
For example, in the equation $xx=\unit$, the two factors are represented by
  $\roleL{x}$ and~$\roleR{x}$, and the output by~$\roleO{\unit}$.
One label for all occurrences of a variable would fail
  (\cref{app:three-copies}), so each variable needs three role copies.
To tie their values together, we add to~$\eqs$ the two
  \emph{wiring equations} $y\unit=y$ and~$\unit y=y$ of \cref{sec:overview}
  (p.~\pageref{par:wiring}) for every $y\in\vars$.
We call the resulting set~$\eqsplus$.
For $y=\unit$, both read $\unit\unit=\unit$.
Every equation $ab=c$ of~$\eqsplus$ gets its own label~$d_{ab=c}$, its
  \emph{equation gadget}.
One further label, the \emph{calibration gadget}~$\dref$, makes the values
  at the copies of the unit the identity (explained below); all these
  labels form the set~$\gadgets$ of \emph{gadgets}.

\paragraph{The Rules of~\texorpdfstring{$\dtdI$}{tau\_I}.}
The root label~$\rootl$ is a fresh label, and the DTD~$\dtdI$ has the
  alphabet $\Sigma\deff\slots\cup\gadgets\cup\{\rootl\}$.
For variables $a$, $b$, and~$c$, let
  $\Mul(a,b,c)\deff\{\portA\,\roleL{a},\allowbreak\
  \portB\,\roleL{a},\allowbreak\
  \portB\,\roleR{b},\allowbreak\ \portC\,\roleR{b},\allowbreak\
  \portA\,\roleO{c},\allowbreak\ \portC\,\roleO{c}\}$; note that the first two
  lists end with~$\roleL{a}$, the next two with~$\roleR{b}$, and the last two
  with~$\roleO{c}$.
The rules of~$\dtdI$ are as follows:
\begin{rulesbox}
\begin{alignat}{2}
  v&\to\gadgets^* &\qquad&\text{for every slot label $v\in\slots=
    \{\slotS,\portA,\portB,\portC\}\cup
    \{\roleL{y},\roleR{y},\roleO{y}\colon y\in\vars\}$},\notag\\
  d_{ab=c}&\to\Mul(a,b,c) &&\text{for every equation $ab=c$
    of~$\eqsplus=\eqs\cup\{y\unit=y,\ \unit y=y\colon y\in\vars\}$},%
    \label{eq:template}\\
  \dref&\to\slotS\,\Mul(\unit,\unit,\unit) &&\text{for the calibration
    gadget},\label{eq:reference}\\
  \rootl&\to\listW\deff\slotS\,\portA\,\roleL{\marked} &&\text{for the root
    label, and not
    $\listP\deff\slotS\,\portB\,\roleL{\marked}$}.\label{eq:dtd}
\end{alignat}
\end{rulesbox}
\noindent Thus the content model $\cont{d}=\Mul(a,b,c)$ of an equation
  gadget $d=d_{ab=c}$ consists
  of the \emph{six lists} of its equation, and the calibration gadget prefixes
  the six lists of $\unit\unit=\unit$ with~$\slotS$.
In a document, a node labelled by an equation gadget has two children, one
  labelled by the calibration gadget has three, and the label~$\rootl$
  occurs only at the root.
The DTD~$\dtdI$ always has a document, \eg
  $\rootl(\slotS(),\portA(),\roleL{\marked}())$.

\begin{example}[Running Example, continued, fully spelled out in \cref{app:running-dtd}]%
  \label{ex:document}
The DTD~$\dtdI$ has
\begin{itemize}[nosep,labelindent=0pt,leftmargin=*]
\item ten slot labels: $\slotS$, $\portA$, $\portB$, $\portC$,
  $\roleL{x}$, $\roleR{x}$, $\roleO{x}$, $\roleL{\unit}$, $\roleR{\unit}$,
  and~$\roleO{\unit}$;
\item five gadgets: $d$ of $xx=\unit$, those of $x\unit=x$, $\unit x=x$, and
  $\unit\unit=\unit$ (wiring), and~$\dref$ (calibration).
\end{itemize}
With the root label~$\rootl$, there are sixteen labels in~$\Sigma$.
The rule $d\to\Mul(x,x,\unit)$ has the list $\portA\,\roleL{x}$.
Below~$\slotS$ in the root list $\listW$ or~$\listP$, the gadget tree
  $d(\portA(),\roleL{x}())$ gives the document
  $\treeW\deff\rootl(\slotS(d(\portA(),\roleL{x}())),\allowbreak\portA(),
  \roleL{x}())$ of \cref{fig:overview}(a) or the tree
  $\treeP\deff\rootl(\slotS(d(\portA(),\roleL{x}())),\allowbreak\portB(),
  \roleL{x}())$, violating only the rule of~$\rootl$.
\end{example}

\noindent This completes the construction of~$\dtdI$, which is
  XML-streamable if and only if $\sysI$ has a solution in a finite group
  (\cref{thm:main}).
The rest of the section sheds light on its design and states
  \cref{obs:paths}.

\noindentparagraph{Key Idea: Implementing Equality.}\label{par:comparisons}
Take a role copy~$v$ and ports $p\neq p'$.
Two lists $p\,v$ and~$p'\,v$ of one equation gadget, or $\slotS\,p\,v$
  and~$\slotS\,p'\,v$ of the calibration gadget, form the \emph{comparison}
  of $p$ with~$p'$ at~$v$.
Group elements $g$ and~$h$ are equal exactly when
  $g\,\inv{h}=\gid$, so the \emph{value} of the comparison is
  $(\wsib{\slotS}{p}\,\wsib{p}{v})\,\inv{(\wsib{\slotS}{p'}\,\wsib{p'}{v})}$,
  with $\wsib{u}{u'}$ the weight of the sibling~$\cl{u}\,u'$
  (p.~\pageref{par:sibweights}).
The value includes $\wsib{\slotS}{p}$ and~$\wsib{\slotS}{p'}$ also for
  an equation gadget, to match the root lists, which start with~$\slotS$;
  sibling weights are shared, so it depends only on the ports and~$v$.
By~\cref{eq:template}, the gadget of $ab=c$ compares $\portA$
  with~$\portB$ at~$\roleL{a}$, $\portB$ with~$\portC$ at~$\roleR{b}$, and
  $\portA$ with~$\portC$ at~$\roleO{c}$ (\cref{fig:running}(a)).
We write $\valL{y}$, $\valR{y}$, and~$\valO{y}$ for the values of these
  comparisons, the \emph{values at} $\roleL{y}$, $\roleR{y}$,
  and~$\roleO{y}$; by the caption of \cref{fig:overview}(b),
  $\valL{x}=(\gid\cdot(\mone))\,\inv{(\gid\cdot\gid)}=\mone$.

\paragraph{What the Rules Force.}
A gadget node chooses one of the six lists, but the weights must suit all
  six: by~\ref{ass:gadgets}, the entry, the siblings, and the exit of every
  permitted list multiply to~$\gid$.
\Cref{sec:overview} (p.~\pageref{par:multiplies}) computes the first row of
  the table below, \cref{app:picture} repeats it in general,
  and \cref{app:no-sharing} explains why each equation gets its own gadget.
In terms of the values, the gadget rules of~$\dtdI$ thus force three
  facts; \ref{ass:products}, which asks that the siblings of
  $\listW$ and~$\listP$ have different products, adds a fourth:
\begin{center}
\tablestyle
\begin{tabular}{llll}
\toprule
\tablehead Rule & Job & In terms of the values & See\\
\midrule
$d_{ab=c}\to\Mul(a,b,c)$ & multiply
  & $\valL{a}\,\valR{b}=\valO{c}$ & \cref{lem:module}\\
$\dref\to\slotS\Mul(\unit,\unit,\unit)$ & calibrate
  & $\valL{\unit}=\valR{\unit}=\valO{\unit}=\gid$
  & \cref{lem:calibration}\\
\Cref{eq:template} for $y\unit=y$, $\unit y=y$ & wire
  & $\valL{y}\,\valR{\unit}=\valO{y}=\valL{\unit}\,\valR{y}$, so
    (row~2) $\valL{y}=\valR{y}=\valO{y}$ & \cref{lem:calibration}\\
$\rootl\to\listW$, and not~$\listP$ & detect
  & \ref{ass:products} holds exactly when
    $\valL{\marked}\neq\gid$ & \cref{eq:target}\\
\bottomrule
\end{tabular}
\end{center}

\noindentparagraph{Wiring, Calibration, and Detection.}
The wiring equations tie the role copies of a variable together if
  the values at the three copies of the unit are~$\gid$.
The gadget of $\unit\unit=\unit$ does not force this:
  like every equation gadget~$d$, it only relates the three values by
  $\valL{\unit}\,\valR{\unit}=\valO{\unit}$, which also holds for values
  other than~$\gid$ (\cref{app:wiring-needed}).
Indeed, the two lists of a comparison of~$d$ start at different ports $p$
  and~$p'$, and the entries $d\,p$ and~$d\,p'$ have independent weights.
All lists of the calibration gadget~$\dref$ start with~$\slotS$ instead, so
  two with the same last label share the entry~$\dref\,\slotS$ and the
  exit: by~\ref{ass:gadgets}, their siblings have the same product, and
  their comparison has the value~$\gid$ (\cref{lem:calibration}).
This is the \emph{first job} of~$\dref$.
Its \emph{second job} also needs~$\slotS$: it puts the siblings
  $\cl{\slotS}\,\portA$ and~$\cl{\slotS}\,\portB$ of the root lists into
  gadget trees, which~\ref{feat:siblings} relies on.
Without~$\slotS$ in its rule, $\cl{\slotS}\,\portB$ would occur in no
  document, so an automaton checking adjacent tags could reject~$\listP$;
  it would even be a validator for every system
  (\cref{app:calibration-jobs}).
For detection,
the root rule permits only $\listW=\slotS\,\portA\,\roleL{\marked}$, and we
  compare it with the prohibited list
  $\listP=\slotS\,\portB\,\roleL{\marked}$.
They are the two lists of the comparison of $\portA$ with~$\portB$
  at~$\roleL{\marked}$, each preceded by~$\slotS$
  (\cref{app:root-shape} explains this shape).
So the grautomaton can tell $\listW$ from~$\listP$ exactly when
  $\valL{\marked}\neq\gid$, as a solution requires.

\paragraph{The Sibling Graph.}
\looseness=-1 The forthcoming sibling graph is a handy tool for a validator: it
  records the siblings that pass the block checks
  (p.~\pageref{par:validator}), and \cref{sec:weights}
  (p.~\pageref{sec:weights}) assigns them shared weights.
As a sibling does not reveal its parent~\ref{feat:siblings}, a list below
  a gadget may pass the block checks with siblings of other gadgets.
The \emph{sibling graph} is $(\slots,\sgraph)$, whose \emph{edges} are the
  pairs $(v,v')$ such that $v\,v'$ is a factor of a word
  in some~$\cont{d}$ with $d\in\gadgets$; it relates labels, not nodes
  (\cref{fig:running}(a) shows a part of it).
The calibration gadget provides the outgoing edges of~$\slotS$, the
  gadget of the wiring equation $y\unit=y$ the incoming edges of $\roleL{y}$
  and~$\roleO{y}$, and that of $\unit y=y$ those of~$\roleR{y}$.
As no other gadget adds a new edge:
\begin{equation}\label{eq:arrows}
  \sgraph=\{(\slotS,\portA),(\slotS,\portB),(\slotS,\portC)\}\cup
  \{(\portA,\roleL{y}),(\portB,\roleL{y}),\
    (\portB,\roleR{y}),(\portC,\roleR{y}),\
    (\portA,\roleO{y}),(\portC,\roleO{y})\colon y\in\vars\}.
\end{equation}
\emph{Paths} in the sibling graph are defined as usual and written as words
  $z_1\cdots z_m$ of slot labels; such a path leads from~$z_1$ to~$z_m$, and
  from a set~$X$ to a set~$X'$ if $z_1\in X$ and $z_m\in X'$.
For a gadget~$d$, let $\First(d)$ and~$\Last(d)$ be the sets of first and
  last letters of the words in~$\cont{d}$.
They are $\{\portA,\portB,\portC\}$ and $\{\roleL{a},\roleR{b},\roleO{c}\}$
  for the gadget of an equation $ab=c$, and $\{\slotS\}$ and
  $\{\roleL{\unit},\roleR{\unit},\roleO{\unit}\}$ for the calibration gadget.
As a consequence of our design, one can easily verify the following fact
  (\cref{app:short-paths}; \cf~\ref{app:closure}).

\begin{observation}[Path Closure]\label{obs:paths}
For every gadget~$d$, the content model~$\cont{d}$ consists of all paths
  in the sibling graph from $\First(d)$ to~$\Last(d)$, and $\listW$
  and~$\listP$ are the only paths from~$\slotS$ to~$\roleL{\marked}$.
\end{observation}

\noindent With it, \cref{lem:root-bodies} shows that every tree whose
  encoding passes the block checks satisfies the rules at all nodes other
  than the root and has root list $\listW$ or~$\listP$, so a validator only
  has to tell $\listW$ from~$\listP$.

\section{Weights of Blocks: An Algebraic Certificate}\label{sec:weights}

This section proves the first link of our chain: $\dtdI$ has a certificate
  exactly when $\sysI$ has a solution in a finite group
  (\cref{lem:algebra}).
To state it, we make \cref{sec:overview} (p.~\pageref{par:grautomaton})
  precise: the blocks (adjacent tags) become letters of an alphabet~$\blocks$,
  and their weights are
  given by a homomorphism into a group.

\paragraph{Blocks.}
Let~$\blocks$, the \emph{block alphabet} of~$\dtdI$, be the finite alphabet
  whose letters, called \emph{blocks}, are the entries, siblings, and exits
  that a gadget node can have.
Each block is named like its pair of tags:
\begin{center}
\tablestyle
\begin{tabular}{llll}
\toprule
\tablehead Block & One for every & Its weight & Scope\\
\midrule
\emph{entry} $\blk{d\,v}$ & gadget~$d$ and slot label $v\in\First(d)$
  & $\wentry{d}{v}$ & private to~$d$\\
\emph{sibling} $\blk{\cl{v}\,v'}$ & edge $(v,v')\in\sgraph$ of the sibling graph
  & $\wsib{v}{v'}$ & shared\\
\emph{exit} $\blk{\cl{v}\,\cl{d}}$ & gadget~$d$ and slot label
  $v\in\Last(d)$ & $\wexit{v}{d}$ & private to~$d$\\
\bottomrule
\end{tabular}
\end{center}
A \emph{block word} is a word over~$\blocks$.
Each block is a single letter of~$\blocks$, written as its two tags in
  square brackets; the brackets themselves are not tags.
The \emph{spelling} of a block is the word of the two tags inside it, \eg the
  spelling of the entry~$\blk{d\,v}$ is just $d\,v$.
The homomorphism $\spell\colon\blocks^*\to(\Sigma\cup\Sigmabar)^*$ replaces
  every block by its spelling.
Distinct blocks have distinct spellings of length two; hence, a word of tags has
  at most one decomposition into spellings.
For example, the gadget~$d$ of $xx=\unit$ (\cref{ex:system}) gives~$\blocks$
  the blocks on the left.
Some of them occur in the encoding of~$\treeW$ of \cref{fig:overview}(a):
\begin{center}
\begin{minipage}[c]{0.36\linewidth}
\[
  \begin{array}{@{}c@{\quad}c@{\quad}c@{}}
    \text{entries} & \text{siblings} & \text{exits}\\[2pt]
    \blk{d\,\portA} & \blk{\cl{\portA}\,\roleL{x}}\,
      \blk{\cl{\portB}\,\roleL{x}} & \blk{\clroleL{x}\,\cl{d}}\\
    \blk{d\,\portB} & \blk{\cl{\portB}\,\roleR{x}}\,
      \blk{\cl{\portC}\,\roleR{x}} & \blk{\clroleR{x}\,\cl{d}}\\
    \blk{d\,\portC} & \blk{\cl{\portA}\,\roleO{\unit}}\,
      \blk{\cl{\portC}\,\roleO{\unit}} & \blk{\clroleO{\unit}\,\cl{d}}
  \end{array}
\]
\end{minipage}\hfill
\begin{minipage}[c]{0.62\linewidth}
\begin{equation}\label{eq:running-xml}
  \underbrace{\rootl\,\slotS}_{\text{fixed}}\;
  \underbrace{\overbrace{\blk{d\,\portA}}^{\text{entry}\mathstrut}\,
    \overbrace{\blk{\cl{\portA}\,\roleL{x}}}^{\text{sibling}\mathstrut}\,
    \overbrace{\blk{\clroleL{x}\,\cl{d}}}^{\text{exit}\mathstrut}}_{%
    \text{the gadget tree $\gadgetword{d}{\portA\,\roleL{x}}$}}
  \;
  \underbrace{\overbrace{\blk{\cl{\slotS}\,\portA}}^{\text{sibling}\mathstrut}\,
    \overbrace{\blk{\cl{\portA}\,\roleL{\marked}}}^{%
      \text{sibling}\mathstrut}}_{%
    \text{siblings $\sibword{\listW}$ of~$\listW$}}
  \;\underbrace{\clroleL{\marked}\,\cl{\rootl}}_{\text{fixed}}.
\end{equation}
\end{minipage}\par\smallskip
\end{center}

\noindent Like every encoding of a document (\cref{lem:root-bodies}), it
  splits into fixed tags and blocks (\cref{fig:overview}(b)).

Two families of block words describe the child lists of~$\dtdI$.
The \emph{sibling word} of a path $Z=z_1\cdots z_m$ in the sibling graph is
  $\sibword{Z}\deff\blk{\cl{z}_1\,z_2}\cdots\blk{\cl{z}_{m-1}\,z_m}$
  (empty for $m=1$).
For a list $Z=z_1\cdots z_m$ of a gadget~$d$, the \emph{gadget word}
  $\gadgetword{d}{Z}\deff\blk{d\,z_1}\,\sibword{Z}\,\blk{\cl{z}_m\,\cl{d}}$
  spells the gadget tree $d(z_1(),\ldots,z_m())$.
\cref{eq:running-xml} shows one word of each family: the gadget
  word~$\gadgetword{d}{\portA\,\roleL{x}}$ and the sibling
  word~$\sibword{\listW}$.
By definition of $\First$, $\Last$, and~$\sgraph$, every block occurs
  in some~$\gadgetword{d}{Z}$.
We call this fact \emph{coverage}.

\paragraph{Weights.}
Fix a group~$\grpG$.
A homomorphism $\wt\colon\blocks^*\to\grpG$ assigns a \emph{weight}
  to every block, and the weight
  $\wt(\omega_1\cdots\omega_n)=\wt(\omega_1)\cdots\wt(\omega_n)$ of a block
  word is the product of the weights of its blocks in reading order.
Thus the weight $\wt(u)$ of a block word~$u$ is the running product of the
  grautomaton
  (p.~\pageref{par:grautomaton}) after reading~$u$.
The \emph{weight} of a path $Z=z_1\cdots z_m$ is
  $\pathwt(Z)\deff\wt(\sibword{Z})=\wsib{z_1}{z_2}\cdots\wsib{z_{m-1}}{z_m}$,
  which equals~$\gid$ for $m=1$.
It uses only shared weights and is defined even if no gadget permits~$Z$.

We now turn the assumptions~\ref{ass:gadgets} and~\ref{ass:products} of
  \cref{sec:overview} (p.~\pageref{ass:gadgets}) into two requirements on
  the weights.
First~\ref{ass:gadgets}, every gadget tree must leave the running
  product unchanged, so that inserted forests go unnoticed.
For every gadget~$d$ and every list $Z=z_1\cdots z_m$ of~$d$, the
  \emph{neutrality equation} is
\begin{equation}\label{eq:content}
  \wt(\gadgetword{d}{Z})
  =\wt(\blk{d\,z_1}\,\sibword{Z}\,\blk{\cl{z}_m\,\cl{d}})
  =\wentry{d}{z_1}\,\pathwt(Z)\,\wexit{z_m}{d}=\gid.
\end{equation}
We require \cref{eq:content} to hold only for the words~$\gadgetword{d}{Z}$;
  \cref{lem:neutral} later lifts it to all gadget trees.
Second~\ref{ass:products}, the weights of $\listW$ and~$\listP$ must differ,
  as the grautomaton ends with that of the root list.

\begin{definition}[Certificate]\label{def:certificate}
A \emph{certificate} for~$\dtdI$ is a homomorphism~$\wt$ from~$\blocks^*$
  to a finite group that satisfies all neutrality
  equations and distinguishes the root lists:
  $\pathwt(\listW)\neq\pathwt(\listP)$.
\end{definition}

\noindent This section never uses finiteness; the automaton of
  \cref{sec:validator} (p.~\pageref{sec:validator}) needs it to store a
  running product.
We prove the equivalence of solutions and certificates from two lemmata
  on the values of \cref{sec:construction} (p.~\pageref{par:comparisons}),
  which are meant to represent a solution of~$\sysI$
  (p.~\pageref{par:marked-value}).
For $y\in\vars$, they are given by
\begin{equation}\label{eq:values}
  \thickmuskip=2mu plus 1mu\relax
  \begin{gathered}
    \valL{y}\deff\pathwt(\slotS\,\portA\,\roleL{y})\,
      \inv{\pathwt(\slotS\,\portB\,\roleL{y})},\;\,
    \valR{y}\deff\pathwt(\slotS\,\portB\,\roleR{y})\,
      \inv{\pathwt(\slotS\,\portC\,\roleR{y})},\;\,
    \valO{y}\deff\pathwt(\slotS\,\portA\,\roleO{y})\,
      \inv{\pathwt(\slotS\,\portC\,\roleO{y})}.
  \end{gathered}
\end{equation}
Each compares the two paths from~$\slotS$ to the corresponding
  role copy.
It is~$\gid$ exactly when the paths have equal weights.
The root lists $\listW=\slotS\,\portA\,\roleL{\marked}$ and
  $\listP=\slotS\,\portB\,\roleL{\marked}$ are the two paths from~$\slotS$
  to~$\roleL{\marked}$, so
\begin{equation}\label{eq:target}
  \pathwt(\listW)\,\inv{\pathwt(\listP)}=\valL{\marked},
  \quad\text{and $\wt$ distinguishes the root lists exactly
  when $\valL{\marked}\neq\gid$.}
\end{equation}

\noindent The two lemmata are proved in \cref{app:algebra}, mostly by
  simple calculations as in \cref{sec:overview}
  (p.~\pageref{par:multiplies}).

\begin{lemma}[Multiplication]\label{lem:module}
Fix a group and the weights of the siblings.
For $ab=c$ in~$\eqsplus$, the gadget~$d_{ab=c}$ admits entry and exit
  weights satisfying its six neutrality equations iff
  $\valL{a}\,\valR{b}=\valO{c}$.
\end{lemma}

\begin{lemma}[Calibration and Wiring]\label{lem:calibration}
If a homomorphism $\wt\colon\blocks^*\to\grpG$ to a group~$\grpG$
  satisfies all neutrality equations, then
  $\valL{\unit}=\valR{\unit}=\valO{\unit}=\gid$, and
  $\valL{y}=\valR{y}=\valO{y}$ for every variable~$y$.
\end{lemma}

\noindent Siblings have shared weights, but each gadget has its own
  entry and exit weights.
In \cref{lem:module}, the values are differences of
  positions on a line, which ``telescope'' (\cref{fig:running}(b)).
In \cref{lem:calibration}, two lists of the calibration gadget ending
  with the same role copy share their entry and exit, so the copies
  of~$\unit$ have value~$\gid$; the wiring equations then tie together
  the copies of each variable.
Both ingredients are needed (\cref{app:wiring-needed}).
We next state the algebraic equivalence and sketch its proof.

\begin{lemma}[Algebraic Equivalence]\label{lem:algebra}
The DTD~$\dtdI$ has a certificate if and only if the system~$\sysI$ has a
  solution in some finite group.
\end{lemma}

\begin{proof}[Proof sketch]
$(\Rightarrow)$
Let $\wt\colon\blocks^*\to\grpG$ be a certificate for~$\dtdI$.
By \cref{lem:calibration}, every variable~$y$ has one value~$g_y$ at its
  three role copies, and $g_\unit=\gid$.
\Cref{lem:module} for the gadget of an equation $ab=c$ of~$\eqs$ gives
  $g_a\,g_b=g_c$.
As $\wt$ distinguishes the root lists, \cref{eq:target} gives
  $g_\marked=\valL{\marked}
  =\pathwt(\listW)\,\inv{\pathwt(\listP)}\neq\gid$.
Thus $(g_y)_{y\in\vars}$ is a solution of~$\sysI$ in~$\grpG$.
$(\Leftarrow)$
Conversely, let $(g_y)_{y\in\vars}$ be a solution of~$\sysI$ in a finite
  group~$\grpG$.
As in \cref{sec:overview} (p.~\pageref{par:conversely}), we first choose
  the shared weights: for every
  variable~$y$, the siblings $\blk{\cl{\portA}\,\roleL{y}}$,
  $\blk{\cl{\portB}\,\roleR{y}}$, and~$\blk{\cl{\portA}\,\roleO{y}}$ get the
  weight~$g_y$, and all others get~$\gid$.
Then $\valL{y}=\valR{y}=\valO{y}=g_y$ holds by \cref{eq:values}.
Every equation $ab=c$ of~$\eqsplus$ satisfies $g_a\,g_b=g_c$ (the wiring
  equations because $g_\unit=\gid$), so \cref{lem:module} provides entry and
  exit weights for its gadget.
The entry and the exits of the calibration gadget get the weight~$\gid$.
All neutrality equations hold (\cref{app:algebraic-equivalence}), and
  $\pathwt(\listW)=g_\marked\neq\gid=\pathwt(\listP)$, as desired.
\looseness=-1
\end{proof}

\begin{example}[Running Example, continued]\label{ex:weights}
The certificate built from the solution of \cref{ex:system} gives the
  siblings $\blk{\cl{\portA}\,\roleL{x}}$, $\blk{\cl{\portB}\,\roleR{x}}$,
  and~$\blk{\cl{\portA}\,\roleO{x}}$ the weight $g_x=\mone$, and all other
  siblings the weight~$\gid$.
Thus $\pathwt(\listW)=\mone\neq\gid=\pathwt(\listP)$.
The gadget~$d$ of $xx=\unit$ gets the entry weights $\gid$,
  $\mone$, and~$\gid$ at $\portA$, $\portB$, and~$\portC$: they place its
  ports at the positions $\gid$, $g_x=\mone$, and~$g_x\,g_x=\gid$
  (\cref{fig:running}(b)).
Its exit weights are $\mone$, $\gid$, and~$\gid$
  at $\roleL{x}$, $\roleR{x}$, and~$\roleO{\unit}$.
The word $\gadgetword{d}{\portA\,\roleL{x}}$ of \cref{eq:running-xml} has
  the weight $\gid\cdot(\mone)\cdot(\mone)=\gid$, as its exit weight cancels
  that of~$\blk{\cl{\portA}\,\roleL{x}}$.
In~$\listW$, this sibling contributes~$\mone$, and no exit
  cancels it (\cref{fig:overview}(b)).
\Cref{app:algebra-example} gives the weights for all six lists of~$d$ and
  shows where $xx=\unit$ is used.
\end{example}

\section{XML-Streamability as Separation of Block Words}\label{sec:parsing}

This section proves the last link of our chain, which involves no groups:
  $\dtdI$ is XML-streamable exactly when it has a separator
  (\cref{lem:separation}).
We derive it from \cref{lem:root-bodies} about the block checks.

\paragraph{Forest Codes.}\label{par:forest-codes}
We first describe gadget forests by block words, inductively.
The encoding of a gadget tree contains the entry, the siblings, and the exit
  of its root (a gadget node), and between two consecutive such blocks lies
  the encoding of the forest inside a slot node.
If $h_k$ is the code of the forest~$F_k$ for every~$k$, the
  \emph{code} of the gadget tree $d\bigl(z_1(F_1),\ldots,z_m(F_m)\bigr)$ is
  the block word\\[6pt]
  \hspace*{\fill}$\blk{d\,z_1}\,h_1\,\blk{\cl{z}_1\,z_2}\,h_2\cdots
  \blk{\cl{z}_{m-1}\,z_m}\,h_m\,\blk{\cl{z}_m\,\cl{d}}$,\hfill
  \refstepcounter{equation}\label{eq:forest-code}(\theequation)\\[6pt]
  and the code of a forest is the concatenation of the codes of its trees.
The code~$h$ of a gadget forest~$F$ spells its encoding:
  $\spell(h)=\xml(F)$.
The set $\codes\subseteq\blocks^*$ of codes of gadget forests contains the
  empty word (the code of the empty forest) and every
  word~$\gadgetword{d}{Z}$, and is closed under concatenation.

\paragraph{Expansions and Separators.}
A gadget forest may be inserted below any slot node; in a block word, we
  insert its code.
The \emph{gaps} of a block word $\omega_1\cdots\omega_n$ are the $n+1$
  places before, between, and after its letters, and its
  \emph{expansions} fill every gap with the code of a (possibly empty)
  gadget forest:
\[
  \Exp(\omega_1\cdots\omega_n)\deff
    \{\,h_0\,\omega_1\,h_1\cdots\omega_n\,h_n\colon
    h_0,\ldots,h_n\in\codes\,\}.
\]
The word $\omega_1\cdots\omega_n$ itself need not belong to~$\codes$.
We are interested in the expansions of the two words
  $\sibword{\listW}=\blk{\cl{\slotS}\,\portA}\blk{\cl{\portA}\,\roleL{\marked}}$
  and
  $\sibword{\listP}=\blk{\cl{\slotS}\,\portB}\blk{\cl{\portB}\,\roleL{\marked}}$
  of the root lists: their three gaps lie inside the three children of
  the root (the grey shapes of \cref{fig:overview}(b) mark two of them).
We separate these two sets of expansions as in regular separability,
  discussed already in the introduction (\cref{fig:weak-validation}(c)).

\begin{definition}\label{def:separator}
A \emph{separator} for~$\dtdI$ is a regular language
  $\sepK\subseteq\blocks^*$ that contains every expansion
  of~$\sibword{\listW}$ and none of~$\sibword{\listP}$, in symbols:
  $\Exp(\sibword{\listW})\subseteq\sepK$ and
  $\Exp(\sibword{\listP})\cap\sepK=\emptyset$.%
  \nobreak\quad\hfill
  \refstepcounter{equation}\label{eq:forced}(\theequation)
\end{definition}

\noindent Note that a separator may treat all block words outside
  $\Exp(\sibword{\listW})\cup\Exp(\sibword{\listP})$ arbitrarily.

\paragraph{The Fixed Tags.}\label{par:fixed-tags}
Recall the fixed tags of \cref{sec:overview} (p.~\pageref{par:validator}):
  the opening tags~$\rootl\,\slotS$ of the root and its first child, and
  the closing tags~$\clroleL{\marked}\,\cl{\rootl}$ of its last child and
  the root.
The map
  ${\wrap(u)\deff\rootl\,\slotS\spell(u)\,\clroleL{\marked}\,\cl{\rootl}}$
  adds them to the spelling of a block word~$u$, and we call~$u$ the
  \emph{body} of~$\wrap(u)$.
By coverage (\cref{sec:weights}) and the definition of~$\blocks$,
  the letters of~$\blocks$ are the pairs of tags that occur as blocks in
  gadget trees (\cref{app:codes}).
So a word of tags passes the block checks exactly when it is $\wrap(u)$ for
  some block word~$u$.
For instance, the encoding of~$\treeW$ in \cref{eq:running-xml} is
  $\wrap(h_\portA\,\sibword{\listW})$, where
  $h_\portA\deff\gadgetword{d}{\portA\,\roleL{x}}$ is the code of
  the gadget tree below the first child of the root; likewise,
    $\wrap(h_\portA\,\sibword{\listP})$ encodes~$\treeP$.

\begin{lemma}[Root Bodies]\label{lem:root-bodies}
There is the following correspondence between bodies and trees.
\begin{enumerate}
\item For $Z\in\{\listW,\listP\}$, the words $\wrap(u)$ with
  $u\in\Exp(\sibword{Z})$ are exactly the encodings of the trees with root
  label~$\rootl$ and root list~$Z$ that satisfy the rules of~$\dtdI$ at all
  nodes other than the root.
\item If $\wrap(u)\in\XMLS$ for a block word~$u$, then
  $u\in\Exp(\sibword{\listW})\cup\Exp(\sibword{\listP})$.
\end{enumerate}
\end{lemma}

\begin{proof}[Proof sketch]
Forest codes fill the gaps of~$\sibword{Z}$; for the second claim, see
  \cref{app:blocks-cut}.
\end{proof}

\begin{lemma}[Regular Separation]\label{lem:separation}
The DTD~$\dtdI$ is XML-streamable if and only if it has a separator:
\begin{enumerate}
\item if $\langL$ is the language of a validator for~$\dtdI$, then
  $\{u\in\blocks^*\colon\wrap(u)\in\langL\}$ is a separator;
\item if $\sepK$ is a separator, then $\{\wrap(u)\colon u\in\sepK\}$ is the
  language of a validator for~$\dtdI$.
\end{enumerate}
\end{lemma}

\begin{proof}[Proof sketch]
In the first claim, an automaton over~$\blocks$ runs the validator block
  by block; the first claim of \cref{lem:root-bodies} gives \cref{eq:forced}.
In the second claim, $\wrap$ preserves regularity; by
  \cref{lem:root-bodies} and \cref{eq:forced}, the trees encoded in the
  language are exactly the documents (consult \cref{app:regular-separation}).
\end{proof}

\section{Certificates and Separators}\label{sec:certsep}

This section proves the middle link of our chain: it joins the algebraic
  certificates of \cref{def:certificate}
  with the separators of \cref{def:separator}, which are regular languages.
We show that the two notions are equivalent.
At the end of the section, we combine this with \cref{lem:separation} into
  the Main Criterion.

\begin{lemma}\label{lem:certsep}
The DTD~$\dtdI$ has a certificate if and only if it has a separator.
\end{lemma}

\noindent Intuitively, a certificate gives a separator because an automaton
  can multiply the weights along its run (\cref{sec:validator}).
The converse is the main step of our proof: a separator is an arbitrary
  regular language, and we have to extract a group from an automaton
  for it (\cref{sec:extraction}).

\subsection{From Weights to a Separator}\label{sec:validator}

A neutrality equation (\cref{eq:content}) states
  that the gadget word~$\gadgetword{d}{Z}$ has the weight~$\gid$.
This word is the code of the gadget tree $d(z_1(),\ldots,z_m())$, whose
  slot nodes are leaves.
If we put inside these slot nodes forests whose codes have the
  weight~$\gid$, the weight of the code does not change.
A~straightforward induction thus extends the neutrality equations to all gadget
  forests (consult \cref{app:neutral-forests}).\looseness=-1

\begin{lemma}[Neutral Forests]\label{lem:neutral}
If a homomorphism $\wt\colon\blocks^*\to\grpG$ to a group~$\grpG$
  satisfies all neutrality equations, then $\wt(h)=\gid$ for every code
  $h\in\codes$ of a gadget forest.
\end{lemma}

\noindent With \cref{lem:neutral} at hand, we can now establish the first
  direction of \cref{lem:certsep}.

\begin{proof}[Proof of \cref{lem:certsep} (from a certificate to a
  separator)]
Let $\wt\colon\blocks^*\to\grpG$ be a certificate.
The language
  $\sepwt\deff\{u\in\blocks^*\colon\wt(u)=\pathwt(\listW)\}$ is regular.
Indeed, a finite automaton can read~$u$ block by block and remember in its
  state the product of the weights read so far, an element of the finite
  group~$\grpG$.
Let $Z\in\{\listW,\listP\}$ and $\sibword{Z}=\omega_1\omega_2$.
Take any expansion $u=h_0\,\omega_1\,h_1\,\omega_2\,h_2$
  of~$\sibword{Z}$, with $h_0,h_1,h_2\in\codes$.
By \cref{lem:neutral}, $\wt(h_0)=\wt(h_1)=\wt(h_2)=\gid$, hence by simple
  calculations:
\[
  \wt(u)=\wt(h_0)\,\wt(\omega_1)\,\wt(h_1)\,\wt(\omega_2)\,\wt(h_2)
  =\gid\cdot\wt(\omega_1)\cdot\gid\cdot\wt(\omega_2)\cdot\gid
  =\wt(\sibword{Z})=\pathwt(Z).
\]
Thus $\sepwt$ contains every expansion of~$\sibword{\listW}$ and none
  of~$\sibword{\listP}$, as $\pathwt(\listW)\neq\pathwt(\listP)$.
\end{proof}

\noindent It is now easy to obtain a validator for~$\dtdI$.
Indeed, by the second claim of \cref{lem:separation}, the words $\wrap(u)$
  with $u\in\sepwt$ form its language.
As in Segoufin and Sirangelo~\cite[Sec.~4]{SegoufinSirangelo07}, this
  validator is a grautomaton: it combines block checks with a running product
  in a finite group (\cref{app:validator-at-work}).

\begin{example}[Running Example, continued]\label{ex:blocks}
With the certificate of \cref{ex:weights}, this validator reads the
  encoding of~$\treeW$ as in \cref{fig:overview}(b) and accepts with the
  running product $\mone=\pathwt(\listW)$; on the encoding of~$\treeP$, it
  ends with $\gid=\pathwt(\listP)$ and rejects this encoding (see
  \cref{app:validator-at-work}).
\end{example}

\subsection{From a Separator to Weights}\label{sec:extraction}

Let $\sepK$ be a separator, accepted by a finite automaton; we look for a
  certificate, and call this search the \emph{extraction}.
The automaton offers an obvious candidate: send every block to the map that
  it induces on the states.
This candidate fails twice.
First, these maps need not be permutations, so they need not generate a
  group.
Second, the code of a gadget tree need not induce the identity: unlike the
  grautomaton of \cref{sec:validator}, an automaton may keep track of the
  forests it reads.

\begin{example}[Running Example, continued, with a Separator That Counts]%
  \label{ex:states}
For the certificate of \cref{ex:weights}, the separator~$\sepwt$ is
  accepted by the automaton whose states are the two running products,
  starting at~$\gid$ and accepting at~$\mone$.
Let this automaton also record the parity of the number of blocks it has
  read, while still accepting by the running product alone; it now starts
  in $(\gid,\text{even})$.
Every block permutes the four states, so only the second failure arises
  here.
By \cref{ex:weights}, the code~$h_\portA$ of the gadget tree
  in~$\treeW$ keeps the running product, but it has three blocks and flips
  the parity, so it does not induce the identity on the states.
A separator contains every expansion of~$\sibword{\listW}$ and none
  of~$\sibword{\listP}$, so we may put forests of our choice in their gaps.
Let us read, after every block, a forest that leads back to an even state
  (\cref{fig:completions}(b)): a block leads from an even state to an odd
  one, and the gadget tree coded by~$h_\portA$ then restores even parity.
Completed in this way, every block maps the two even states to even states,
  and multiplies their running product by its weight.
The completed actions of the blocks thus permute the two even states.
By \cref{lem:neutral}, the completed codes of gadget forests act as the
  identity.
The completed word~$\sibword{\listW}$ swaps the two states, while the
  completed~$\sibword{\listP}$ fixes them (\cref{app:completed-inputs}).
We have recovered the certificate of \cref{ex:weights}, with the swap
  as~$\mone$.
The two even states can serve as home states in the sense of
  \cref{sec:overview} (p.~\pageref{par:homes}),
  with the completions $h_\portA$ for the odd states and the empty word for
  the even ones.
We need as few home states as possible: with all four states as home
  states, $h_\portA$ would lead from one home state to another.
Yet a single home state would not do, since the words of~$\codes$ keep the
  running product.
Completions must depend on the state: words of~$\codes$ flip the parity of
  all states or of none.
\end{example}

\paragraph{Forest Completions.}
The following lemma is the core of the extraction, and its proof mirrors
  \cref{ex:states}.
It does not mention trees: we state it for an arbitrary
  alphabet~$\blocks$ and a language~$\codes$.

\begin{lemma}[Forest Completions]\label{lem:completion}
Let $\blocks$ be a finite alphabet, and let $\codes\subseteq\blocks^*$ be a
  language such that
  \textup{(F1)}~the empty word belongs to~$\codes$;
  \textup{(F2)}~\emph{insertion}: if $u_1u_2\in\codes$ and $h\in\codes$, then
  $u_1\,h\,u_2\in\codes$; and
  \textup{(F3)}~\emph{coverage}: every letter of~$\blocks$ occurs in some word
  of~$\codes$.
If a regular language~$\sepK$ contains all expansions of a word~$u_+$ and no
  expansion of a word~$u_-$ (gaps filled with words of~$\codes$), then some
  homomorphism~$\cact$ from~$\blocks^*$ to a finite group satisfies
  $\cact(h)=\gid$ for all $h\in\codes$ and $\cact(u_+)\neq\cact(u_-)$.
\end{lemma}

\begin{proof}
Fix a finite automaton $\aut=(\blocks,\states,\qin,\accstates,\trans)$
  for~$\sepK$.
As in \cref{ex:states}, we follow each letter by a word of~$\codes$ leading
  back to a few chosen states.
The completed letters permute them.

\proofstep{1}{Home States}
We look for a set of states between which the words of~$\codes$ cannot
  move the automaton.
Let $\homes\subseteq\states$ be a set of minimum size such that every state
  of~$\states$ reaches some state of~$\homes$ by reading a word of~$\codes$.
The set~$\states$ itself has this property, via the empty word and~(F1), so
  $\homes$ exists, and it is non-empty.
We call the states of~$\homes$ the \emph{home states}.
By minimality, a word of~$\codes$ that leads from a home state to a home
  state leads back to where it started (\cref{app:return}):%
  \abovedisplayskip=2pt\belowdisplayskip=2pt
\begin{equation}\label{eq:return}
  s\in\homes,\quad h\in\codes,\quad s\cdot h\in\homes
  \quad\Longrightarrow\quad s\cdot h=s.
\end{equation}

\proofstep{2}{Completed Actions}
From a home state, a letter may lead out of~$\homes$.
For every state~$q$, we fix its \emph{completion}: a word $\compl{q}\in\codes$
  that leads from~$q$ to a home state.
It exists by the choice of~$\homes$.
(In \cref{ex:states}, the completions are $h_\portA$ and the empty word.)
The \emph{completed action}~$\cact(\omega)$ of a letter~$\omega$ is the map
  from~$\homes$ to~$\homes$ that reads~$\omega$ and then the completion of
  the state reached.
We write maps on the right, like words:
  $s\cdot\cact(\omega)\deff(s\cdot\omega)\cdot\compl{s\cdot\omega}$ for a
  home state~$s$.
We extend~$\cact$ to words:
  $\cact(\omega_1\cdots\omega_n)\deff\cact(\omega_1)\cdots\cact(\omega_n)$,
  where a product of maps applies its left factor first.
Thus $\cact$ is a homomorphism from~$\blocks^*$ to the monoid of all maps
  from~$\homes$ to~$\homes$.

To see what $\cact(u)$ does to a home state~$s$, for a word
  $u=\omega_1\cdots\omega_n$, we follow a run of the automaton
  (\cref{fig:completions}(a)).
Let $s_0\deff s$, and for $1\leqslant k\leqslant n$, let
  $q_k\deff s_{k-1}\cdot\omega_k$ and $s_k\deff q_k\cdot\compl{q_k}$, a
  home state.
Thus $s_k=s_{k-1}\cdot\cact(\omega_k)$.
In the \emph{completed word}
  $\complword{u}{s}\deff\omega_1\,\compl{q_1}\,\omega_2\,\compl{q_2}\cdots
  \omega_n\,\compl{q_n}$ of~$u$ from~$s$, every letter is followed by the
  completion of the state~$q_k$ it reaches.
Its run from~$s$ visits $q_k$ and~$s_k$:
\begin{equation}
  s=s_0\xrightarrow{\;\omega_1\;}q_1\xrightarrow{\;\compl{q_1}\;}s_1
    \xrightarrow{\;\omega_2\;}\cdots\xrightarrow{\;\omega_n\;}q_n
    \xrightarrow{\;\compl{q_n}\;}s_n
  \quad\text{and}\quad
  s\cdot\cact(u)=s_n=s\cdot\complword{u}{s}.\label{eq:completed-state}
\end{equation}

\proofstep{3}{Words of~$\codes$ Act as the Identity}
Let $h=\omega_1\cdots\omega_n$ be a word of~$\codes$, and let $s$ be a home
  state.
We obtain the completed word~$\complword{h}{s}$ from~$h$ by inserting
  $\compl{q_1}$ after~$\omega_1$, then $\compl{q_2}$ after~$\omega_2$, and
  so on.
By~(F2) and induction on the number of insertions, we infer that
  $\complword{h}{s}\in\codes$.
By \cref{eq:completed-state}, this word of~$\codes$ leads from~$s$ to the
  home state $s\cdot\cact(h)$.
Hence $s\cdot\cact(h)=s$ by \cref{eq:return}, and $\cact(h)$ is the
  identity.

\proofstep{4}{Letters Act as Permutations}
By~(F3), every letter~$\omega$ occurs in some word
  $u_1\,\omega\,u_2\in\codes$.
Then the composite
  $\cact(u_1)\,\cact(\omega)\,\cact(u_2)=\cact(u_1\,\omega\,u_2)$ is the
  identity by Step~3, and so its image is all of~$\homes$.
A~composite of maps takes no more values than any of its factors.
Hence $\cact(\omega)$ maps $\homes$ onto~$\homes$, and it permutes this
  finite set.
Thus $\cact$ is a homomorphism into the finite group $\Sym(\homes)$ of the
  permutations of~$\homes$, and by Step~3 it sends every word of~$\codes$
  to the identity.

\proofstep{5}{The Two Words Are Distinguished}
Only here do we use the assumption on the expansions of $u_+$ and~$u_-$.
Since $\qin$ need not be a home state, we first read its completion.
Let $\sinit\deff\qin\cdot\compl{\qin}$, the same home state for $u_+$
  and~$u_-$.
For $u\in\{u_+,u_-\}$, the word $\compl{\qin}\,\complword{u}{\sinit}$ is an
  expansion of~$u$: completions fill all gaps of~$u$.
By \cref{eq:completed-state}, the automaton reaches the state
  $\sinit\cdot\cact(u)$ on this word from~$\qin$.
The language~$\sepK$ contains every expansion of~$u_+$, so the state
  $\sinit\cdot\cact(u_+)$ is accepting.
It contains no expansion of~$u_-$, so the state
  $\sinit\cdot\cact(u_-)$ is rejecting.
Hence $\cact(u_+)$ and~$\cact(u_-)$ differ at~$\sinit$.
\end{proof}

\noindent The codes of gadget forests have property~(F2), as proved
  in \cref{app:insertion}.
With this, we can show:

\begin{proof}[Proof of \cref{lem:certsep} (from a separator to a
  certificate)]
Let $\sepK$ be a separator.
We apply \cref{lem:completion} to the alphabet~$\blocks$, the
  language~$\codes$ of codes of gadget forests, the language~$\sepK$, and
  the words $u_+\deff\sibword{\listW}$ and $u_-\deff\sibword{\listP}$.
The three properties hold: $\codes$ contains the code of the empty forest,
  it is closed under insertion (\cref{lem:insertion}), and by coverage
  (\cref{sec:weights}) every block occurs in some
  word~$\gadgetword{d}{Z}$.
The assumption on~$\sepK$ is \cref{eq:forced}.
We obtain a homomorphism~$\cact$ from~$\blocks^*$ to a finite group.
Every word~$\gadgetword{d}{Z}$ belongs to~$\codes$, so $\cact$ satisfies
  all neutrality equations, and
  $\cact(\sibword{\listW})\neq\cact(\sibword{\listP})$, so $\cact$
  distinguishes the root lists.
Hence $\cact$ is the desired certificate.
\end{proof}

\noindent Combining \cref{lem:separation,lem:certsep}, we arrive at a
  criterion that no longer mentions separators.

\begin{theorem}[Main Criterion]\label{thm:criterion}
The DTD~$\dtdI$ has a certificate if and only if it is XML-streamable.
\end{theorem}

\section{Conclusions}\label{sec:conclusions}

We are finally ready to assemble the proof of \cref{thm:main} from the three
  established equivalences.

\begingroup
\theoremstyle{acmplain}%
\newtheorem*{mainrestated}{Theorem~\ref*{thm:main}}
\begin{mainrestated}[Main Equivalence]
From every system $\sysI=(\vars,\unit,\eqs,\marked)$, one can effectively
  construct a DTD~$\dtdI$ such that $\dtdI$ is XML-streamable if and only
  if $\sysI$ has a solution in some finite group.
\end{mainrestated}
\endgroup

\begin{proof}[Proof of \cref{thm:main}]
The construction of \cref{sec:construction} is effective: from
  $\sysI=(\vars,\unit,\eqs,\marked)$, it writes down finitely many regular
  content models.
By \cref{lem:algebra} and \cref{thm:criterion}, $\sysI$ has a solution in
  some finite group if and only if $\dtdI$ has a certificate, that is, if
  and only if $\dtdI$ is XML-streamable.
\end{proof}

\noindent By \cref{prop:equations-undecidable}, \cref{thm:main} shows that
  XML-streamability of DTDs is undecidable, answering the decidability
  question of Segoufin and Sirangelo~\cite[Sec.~1]{SegoufinSirangelo07}
  negatively.
The reduction is robust under changes of the promise: it also works when the
  input is promised to encode a single tree with root label~$\rootl$, and
  when every forest other than a single document must be rejected
  (\cref{app:promise}).

\Cref{thm:criterion} characterises XML-streamability by certificates for the
  DTDs constructed here.
Its proof uses insertion and coverage, hypotheses of
  \cref{lem:completion} that content models of general DTDs can violate.
Segoufin and Sirangelo conjecture that streamability coincides with
  having a separating group~\cite[Sec.~6]{SegoufinSirangelo07}; we leave
  it for future work how our certificates relate to separating groups.
We invite the reader to \cref{app:faq} (p.~\pageref{app:faq}), which discusses
  this and other questions in the form of a Q\&A.\looseness=-1

\clearpage
\bibliographystyle{ACM-Reference-Format}
\bibliography{references}

\clearpage
\renewcommand\shorttitle{XML-Streamability is Undecidable (Optional Appendix)}
\ifpaperanonymous\else
\begin{acks}
\paperfunding
\end{acks}
\fi

\section*{AI Statement}
\paperaidisclosure

\clearpage
\tableofcontents

\appendix
\crefalias{section}{appendix}
\crefalias{subsection}{appendix}
\ifnotationappendix
\newif\ifnotationsheet
\notationsheettrue
\newcommand{\notationtable}[3][]{\ifnotationsheet\expandafter\ntcard
  \else\expandafter\nttable\fi[#1]{#2}{#3}}
\newcommand{\nttable}[3][]{\par\noindent{\tablestyle
  \if\relax\detokenize{#1}\relax\else\rowcolors{3}{}{tablestripecolor}\fi
  \let\nttoprule\toprule\def\toprule{\nttoprule\tablehead}%
  \begin{tabular}{T{0.30\linewidth}T{0.63\linewidth}}
  #1\tablehead\multicolumn{2}{l}{\emph{#2}}\\\midrule
    #3\end{tabular}}\par\addvspace{\medskipamount}}

\makeatletter
\definecolor{ntink}{RGB}{3,63,99}
\definecolor{ntg1}{RGB}{69,90,120}\definecolor{ntg2}{RGB}{0,121,140}
\definecolor{ntg3}{RGB}{46,125,50}\definecolor{ntg4}{RGB}{106,76,147}
\definecolor{ntg5}{RGB}{200,100,0}\definecolor{ntg6}{RGB}{183,40,40}
\definecolor{ntg7}{RGB}{21,101,192}\definecolor{ntg8}{RGB}{173,20,87}
\definecolor{ntg9}{RGB}{96,118,40}
\colorlet{ntg10}{ntg1}\colorlet{ntg11}{ntg2}\colorlet{ntg12}{ntg3}
\colorlet{ntg13}{ntg4}\colorlet{ntg14}{ntg5}\colorlet{ntg15}{ntg6}
\newcommand{\nt@hue}[1]{ntg\the\numexpr#1\relax}
\newcommand{\nt@font}{\fontsize{7}{9}\selectfont}%
\newlength{\nt@colsep}\setlength{\nt@colsep}{16pt}%
\newlength{\nt@gap}\setlength{\nt@gap}{9pt}%
\newlength{\nt@pen}\setlength{\nt@pen}{15pt}%
\newlength{\nt@symmax}\setlength{\nt@symmax}{61pt}%
\newlength{\nt@titlemax}\setlength{\nt@titlemax}{12pt}%
\newlength{\nt@colwd}%
\newlength{\nt@symwd}%
\newlength{\nt@glswd}%
\newcount\nt@cards %
\newcount\nt@n %
\newcount\nt@r \newcount\nt@k \newcount\nt@i \newcount\nt@j %
\newcount\nt@nb %
\newcount\nt@bi \newcount\nt@bj %
\newdimen\nt@ha \newdimen\nt@hb \newdimen\nt@hc %
\newdimen\nt@cost \newdimen\nt@spread %
\newdimen\nt@best \newdimen\nt@bestspread %
\newdimen\nt@tht %
\newdimen\nt@maxht %
\newdimen\nt@extra %
\newsavebox{\nt@box}
\def\nt@cs#1{\csname nt@#1\endcsname}%
\let\nt@stop\relax %

\newcommand{\ntcard}[3][]{\global\advance\nt@cards\@ne
  \if\relax\detokenize{#1}\relax\else\gdef\nt@legend{#1}\fi
  \expandafter\gdef\csname nt@name\the\nt@cards\endcsname{#2}%
  \global\nt@r\z@\nt@rows#3\\\nt@stop
  \expandafter\xdef\csname nt@nr\the\nt@cards\endcsname{\the\nt@r}}
\let\nt@legend\@empty
\def\nt@rows#1\\#2\nt@stop{\nt@ifrow{#1}{\nt@row#1\nt@stop}{}%
  \if\relax\detokenize{#2}\relax\expandafter\@gobble
  \else\expandafter\@firstofone\fi{\nt@rows#2\nt@stop}}
\def\nt@ifrow#1{\nt@ifamp#1&\nt@stop}
\def\nt@ifamp#1&#2\nt@stop{\if\relax\detokenize{#2}\relax
  \expandafter\@secondoftwo\else\expandafter\@firstoftwo\fi}
\def\nt@row#1&#2\nt@stop{\global\advance\nt@r\@ne
  \global\advance\nt@n\@ne
  \expandafter\gdef\csname nt@sym\the\nt@cards @\the\nt@r\endcsname{#1}%
  \expandafter\gdef\csname nt@gls\the\nt@cards @\the\nt@r\endcsname{#2}}

\newcommand{\nt@tab}[2]{\hbox{#1\begin{tabular}{>{\raggedright
  \arraybackslash\nt@hooka}p{\nt@symwd}%
  >{\raggedright\arraybackslash\nt@balance\nt@hookb}p{\nt@glswd}}#2%
  \end{tabular}}}
\let\nt@hooka\relax \let\nt@hookb\relax
\newcommand{\nt@bar}[2]{\hbox{\color{#1}\vrule width\nt@colwd height#2
  depth\z@}}
\newcommand{\nt@balance}{\rightskip\z@\@plus4em\parfillskip\z@\@plus.6\hsize
  \spaceskip\fontdimen2\font\@plus\fontdimen3\font
  \hyphenpenalty\@M\exhyphenpenalty\@M\relpenalty\@M\binoppenalty\@M}
\newcommand{\nt@span}[1]{\multicolumn{2}{T{\dimexpr\nt@colwd-2\tabcolsep}}%
  {#1}}
\newcommand{\nt@strip}[1]{\nt@tab{}{\rowcolor{\nt@hue{#1}}%
  \nt@span{\rule[-2.4pt]{0pt}{9.6pt}\color{white}\sffamily\bfseries
    \nt@cs{name#1}\hfill{\color{white!70!\nt@hue{#1}}\the\numexpr#1\relax}}%
  \\}}
\newcommand{\nt@line}[2]{\vbox{\offinterlineskip
  \nt@tab{\def\nt@hooka{\leavevmode\color{\nt@hue{#1}!72!black}}}%
  {\ifodd#2 \else\rowcolor{\nt@hue{#1}!9}\fi
  \nt@cs{sym#1@#2}&\nt@cs{gls#1@#2}\\}%
  \ifnum#2=\nt@cs{nr#1} \nt@bar{\nt@hue{#1}}{\heavyrulewidth}\fi}}
\newcommand{\nt@cstrip}[1]{\nt@tab{}{\rowcolor{\nt@hue{#1}!22}%
  \nt@span{\rule[-2.4pt]{0pt}{9.6pt}\color{\nt@hue{#1}!80!black}\sffamily
    \bfseries\nt@cs{name#1} (continued)}\\}}
\newcommand{\nt@contrule}{\nt@bar{\nt@hue{\nt@cs{c\the\nt@k}}!45}%
  {\lightrulewidth}}
\newcommand{\nt@title}[1]{\vbox{\offinterlineskip
  \nt@tab{\def\toprule{\rowcolor{ntink!10}}%
    \def\midrule{}\def\nt@hooka{\leavevmode\sffamily\bfseries\color{ntink}}%
    \let\nt@hookb\nt@hooka}{\rowcolor{ntink}%
  \nt@span{\rule[-\dimexpr4pt+#1/2\relax]{0pt}{\dimexpr19pt+#1}%
    \color{white}\sffamily\bfseries\LARGE Notation at a Glance}\\
  \rowcolor{ntink}\nt@span{\rule[-6pt]{0pt}{8pt}\color{white!78!ntink}%
    \sffamily The symbols of the paper, one card per topic}\\
  \nt@legend}%
  \nt@bar{ntink}{\heavyrulewidth}}}

\newcommand{\nt@forrows}[1]{\nt@k\z@\nt@i\z@
  \@whilenum\nt@i<\nt@cards\do{\advance\nt@i\@ne\nt@r\z@
    \@whilenum\nt@r<\nt@cs{nr\the\nt@i}\do{\advance\nt@r\@ne
      \advance\nt@k\@ne#1}}}
\newcommand{\nt@colht}[2]{\dimen@\nt@cs{P#2}\relax
  \ifnum#1>\@ne\advance\dimen@-\nt@cs{P\the\numexpr#1-1\relax}\relax\fi
  \ifnum\nt@cs{f#1}=\@ne\ifnum#1>\@ne\advance\dimen@-\nt@gap\fi
  \else\advance\dimen@\nt@cs{s#1}\relax\fi
  \ifnum\nt@cs{l#2}=\z@\advance\dimen@\lightrulewidth\fi}
\newcommand{\nt@try}{%
  \nt@colht{1}{\nt@cs{bk\the\nt@i}}\nt@ha\dimexpr\dimen@+\nt@tht+\nt@gap
  \relax
  \nt@colht{\the\numexpr\nt@cs{bk\the\nt@i}+1\relax}{\nt@cs{bk\the\nt@j}}%
  \nt@hb\dimen@
  \nt@colht{\the\numexpr\nt@cs{bk\the\nt@j}+1\relax}{\the\nt@n}\nt@hc\dimen@
  \nt@cost\nt@ha\ifdim\nt@hb>\nt@cost\nt@cost\nt@hb\fi
  \ifdim\nt@hc>\nt@cost\nt@cost\nt@hc\fi
  \dimen@\nt@ha\ifdim\nt@hb<\dimen@\dimen@\nt@hb\fi
  \ifdim\nt@hc<\dimen@\dimen@\nt@hc\fi
  \nt@spread\dimexpr\nt@cost-\dimen@\relax
  \advance\nt@cost\dimexpr\nt@cs{bp\the\nt@i}+\nt@cs{bp\the\nt@j}\relax
  \ifdim\nt@cost<\nt@best\nt@record\else\ifdim\nt@cost=\nt@best
    \ifdim\nt@spread<\nt@bestspread\nt@record\fi\fi\fi}
\newcommand{\nt@record}{\nt@best\nt@cost\nt@bestspread\nt@spread
  \nt@bi\nt@i\nt@bj\nt@j}
\newcommand{\nt@column}[4]{\vbox to\nt@maxht{\offinterlineskip
  \dimen@\dimexpr\nt@maxht-#3\relax\nt@j#4\relax
  \ifnum#4=\@ne\nt@extra\ifdim\dimen@>\nt@titlemax\nt@titlemax
    \else\dimen@\fi
    \advance\dimen@-\nt@extra\nt@title\nt@extra\fi
  \nt@k\numexpr#1+1\relax
  \@whilenum\nt@k<\numexpr#2+1\relax\do{%
    \ifnum\nt@cs{f\the\nt@k}=\@ne\advance\nt@j\@ne\fi\advance\nt@k\@ne}%
  \nt@extra\ifnum\nt@j>\z@\dimexpr\dimen@/\nt@j\relax\else\z@\fi
  \ifnum#4=\@ne\vskip\dimexpr\nt@gap+\nt@extra\relax\fi
  \nt@k\numexpr#1-1\relax
  \@whilenum\nt@k<#2\do{\advance\nt@k\@ne
    \edef\nt@at{{\nt@cs{c\the\nt@k}}{\nt@cs{r\the\nt@k}}}%
    \ifnum\nt@cs{f\the\nt@k}=\@ne
      \ifnum\nt@k>#1\relax\vskip\dimexpr\nt@gap+\nt@extra\relax\fi
      \expandafter\nt@strip\expandafter{\nt@cs{c\the\nt@k}}%
    \else\ifnum\nt@k=#1\relax
      \expandafter\nt@cstrip\expandafter{\nt@cs{c\the\nt@k}}\fi\fi
    \expandafter\nt@line\nt@at
    \ifnum\nt@k=#2\relax\ifnum\nt@cs{l\the\nt@k}=\z@\nt@contrule\fi\fi}%
  \vfil}}

\newcommand{\nt@sheet}{\begin{landscape}\nt@font\tablestyle
  \setlength{\nt@colwd}{\dimexpr(\linewidth-2\nt@colsep)/3\relax}%
  \nt@symwd\z@
  \nt@forrows{\settowidth{\dimen@}{\ignorespaces
      \nt@cs{sym\the\nt@i @\the\nt@r}\unskip}%
    \ifdim\dimen@>\nt@symwd\nt@symwd\dimen@\fi}%
  \ifdim\nt@symwd>\nt@symmax\nt@symwd\nt@symmax\fi
  \setlength{\nt@glswd}{\dimexpr\nt@colwd-\nt@symwd-4\tabcolsep\relax}%
  \setbox\nt@box\nt@title\z@\nt@tht\dimexpr\ht\nt@box+\dp\nt@box\relax
  \dimen@\z@
  \nt@forrows{\ifnum\nt@r=\@ne
      \ifnum\nt@k>\@ne\advance\dimen@\nt@gap\fi
      \setbox\nt@box\nt@strip{\the\nt@i}%
      \advance\dimen@\dimexpr\ht\nt@box+\dp\nt@box\relax\fi
    \setbox\nt@box\nt@line{\the\nt@i}{\the\nt@r}%
    \advance\dimen@\dimexpr\ht\nt@box+\dp\nt@box\relax
    \nt@set{P}{\the\dimen@}\nt@set{c}{\the\nt@i}\nt@set{r}{\the\nt@r}%
    \nt@set{f}{\ifnum\nt@r=1 1\else0\fi}%
    \setbox\nt@box\nt@cstrip{\the\nt@i}%
    \nt@set{s}{\the\dimexpr\ht\nt@box+\dp\nt@box\relax}%
    \nt@set{l}{\ifnum\nt@r=\nt@cs{nr\the\nt@i} 1\else0\fi}}%
  \nt@nb\z@
  \nt@forrows{\ifnum\nt@k<\nt@n
    \ifnum\nt@r=\nt@cs{nr\the\nt@i}\relax\nt@break{0pt}%
    \else\ifnum\nt@r>\@ne\ifnum\numexpr\nt@cs{nr\the\nt@i}-\nt@r>\@ne
      \nt@break{\the\nt@pen}\fi\fi\fi\fi}%
  \nt@best\maxdimen\nt@bestspread\maxdimen\nt@bi\z@\nt@bj\z@
  \nt@i\z@
  \@whilenum\nt@i<\nt@nb\do{\advance\nt@i\@ne\nt@j\nt@i
    \@whilenum\nt@j<\nt@nb\do{\advance\nt@j\@ne\nt@try}}%
  \nt@i\nt@bi\nt@j\nt@bj\nt@try
  \nt@maxht\nt@ha\ifdim\nt@hb>\nt@maxht\nt@maxht\nt@hb\fi
  \ifdim\nt@hc>\nt@maxht\nt@maxht\nt@hc\fi
  \typeout{Notation sheet: columns of \the\nt@ha, \the\nt@hb, and
    \the\nt@hc, on a page of \the\textheight}%
  \ifdim\nt@maxht>\textheight
    \@latex@warning@no@line{Notation sheet: \the\dimexpr\nt@maxht
      -\textheight\relax\space too tall for the page}\fi
  \hbox to\linewidth{%
    \nt@column{1}{\nt@cs{bk\the\nt@bi}}\nt@ha1\hfil
    \nt@column{\the\numexpr\nt@cs{bk\the\nt@bi}+1\relax}%
      {\nt@cs{bk\the\nt@bj}}\nt@hb0\hfil
    \nt@column{\the\numexpr\nt@cs{bk\the\nt@bj}+1\relax}{\the\nt@n}\nt@hc0}%
  \end{landscape}}
\newcommand{\nt@set}[2]{\expandafter\edef\csname nt@#1\the\nt@k\endcsname
  {#2}}
\newcommand{\nt@break}[1]{\advance\nt@nb\@ne
  \expandafter\edef\csname nt@bk\the\nt@nb\endcsname{\the\nt@k}%
  \expandafter\edef\csname nt@bp\the\nt@nb\endcsname{#1}}
\newenvironment{notationsheet}{\ifnotationsheet\global\nt@cards\z@
  \global\nt@n\z@\fi}{\ifnotationsheet\nt@sheet\fi}
\makeatother

\raggedbottom
\section{Notation}\label{app:notation}

\paragraph{Conventions.}%
\begin{itemize}[leftmargin=*]
  \item \emph{Trees and tags.} All trees are $\Sigma$-trees. The labels
    in~$\Sigma$ also serve as opening tags, and $\cl{a}\in\Sigmabar$ is the
    closing tag of~$a$; the bar covers only the letter, so the closing tag
    of~$\roleL{x}$ is~$\clroleL{x}$. We write $a(T_1,\ldots,T_m)$, or $a(F)$ for
    the forest $F=T_1,\ldots,T_m$, for the tree with an $a$-labelled root and
    the subtrees $T_1,\ldots,T_m$ below it, from left to right; thus $a()$ is a
    leaf. A forest is a finite, possibly empty, sequence of trees, and its
    encoding is the concatenation of the encodings of its trees.
  \item \emph{DTDs.} Content models are regular languages over~$\Sigma$, given
    by finite automata or regular expressions in decision problems. We write
    $a\to\cont{a}$ for the rule of~$a$; the sans-serif~$\cont{}$, for rule,
    keeps content models apart from the root label~$\rootl$.
  \item \emph{Automata and groups.} Finite automata are deterministic and
    complete. Words act on states from the right: $q\cdot u$ is the state
    reached from~$q$ by reading~$u$, so that $q\cdot(uu')=(q\cdot u)\cdot u'$;
    maps on states are written on the right as well, and a product of maps
    applies its left factor first. Groups are written multiplicatively, with
    identity~$\gid$ and inverses~$\inv{g}$, as in the group
    $\Z^{\times}$ of \cref{ex:system}. A homomorphism on a free
    monoid such as $\Sigma^*$ or~$\blocks^*$ is determined by the images of
    the letters, which it multiplies in reading order.
  \item \emph{Labels, nodes, and paths.} Nodes and labels are kept apart: a
    gadget is always a label, and a gadget node is a node with a gadget label,
    and likewise for slots. The sibling graph~$(\slots,\sgraph)$ relates
    labels, not nodes; a path in the sibling graph is a non-empty word
    $z_1\cdots z_m$ of slot labels with an edge $(z_k,z_{k+1})\in\sgraph$ for
    every $k<m$, and it leads from~$z_1$ to~$z_m$.
  \item \emph{Blocks and weights.} A block is written as its pair of tags in
    brackets: the entry~$\blk{d\,v}$, the sibling~$\blk{\cl{v}\,v'}$, and the
    exit~$\blk{\cl{v}\,\cl{d}}$; it keeps the name of its pair, and this pair is
    its spelling. The subscripts of weights show who owns them: the entry and
    exit weights $\wentry{d}{v}$ and~$\wexit{v}{d}$ name their gadget and are
    private to it, while the sibling weights~$\wsib{v}{v'}$ name none and are
    shared by all gadgets and by the root.
  \item \emph{Letters.} Letters keep their roles: $d$ is a gadget, $v,v'$ are
    slot labels, $p,p'$ are ports, $y$ is a variable and $ab=c$ an equation,
    $Z=z_1\cdots z_m$ is a path, $u$ is a block word, $\omega$ is a block,
    $h\in\codes$ is a code, $g$ is a group element, $q$ is a state, and $s$ a
    home state.
  \item \emph{Names.} Names are mnemonic: $\sysI$ for instance, $\eqs$ for
    relations, as in group presentations, the unit~$\unit$ after the usual
    name of a neutral element, $\slotS$ for
    start, $\listW$ for wanted, and $\listP$ for prohibited; $\lambda$ is a
    Greek~$\ell$, and~$\codes$ is for forests. A
    \emph{grautomaton} is a
    group register automaton (\cref{sec:overview},
    p.~\pageref{par:grautomaton}); Segoufin and
    Sirangelo~\cite[Sec.~4]{SegoufinSirangelo07} call such automata
    $H$-local-automata, for a finite group~$H$.
\end{itemize}

\begin{notationsheet}
\notationtable[\toprule Notation & Meaning\\\midrule]{General}{
    $\deff$ & definitional equality.\\
    $\N$, $\Z$ & the natural numbers (with $0$) and the integers.\\
}
\notationtable{Trees, encodings, and streamability}{
    $\Sigma$, $\Sigmabar$ & an alphabet of labels (the opening tags) and its
      closing tags.\\
    $\cl{a}$ & the closing tag of $a$.\\
    $\xml(T)$; $\XMLS$ & the XML encoding of a tree $T$; the encodings of all
      $\Sigma$-trees.\\
    $\langT$; $\langL$ & a tree language; a word language over tags.\\
}
\notationtable{DTDs}{
    $\dtd$ & a DTD.\\
    $\rootl$; $\cont{a}$ & the root label; the content model of $a$.\\
    $\Doc(\dtd)$ & the documents of $\dtd$.\\
}
\notationtable{Automata and groups}{
    $\aut=(\Theta,\states,\qin,\accstates,\trans)$ & a finite automaton:
      alphabet, states, initial state, accepting states, transition
      function.\\
    $\grpG$; $\gid$; $\inv{g}$ & a group; its identity; the inverse of $g$.\\
    $\mone$ & the element $-1$ of $\Z^{\times}=(\{\gid,\mone\},*)$.\\
    $\Sym(\states)$ & the group of the permutations of $\states$.\\
}
\notationtable{Systems of equations and finite presentations}{
    $\sysI=(\vars,\unit,\eqs,\marked)$ & a system: variables, unit variable,
      equations, marked variable.\\
    $\pres$; $\gens$ & a finite presentation; its generators.\\
    $\presI$ & the presentation of $\sysI$.\\
    $g_y$ & the element of~$y$ in a solution; the value at the role copies
      of~$y$.\\
    $\sysI_{\pres,w}$ & the system of $\pres$ and a word $w$
      (\cref{app:equations}).\\
}
\notationtable{The construction}{
    $\dtdI$ & the DTD constructed from $\sysI$.\\
    $\slots$; $\gadgets$ & the slot labels; the gadgets.\\
    $\slotS$ & the start label.\\
    $\port{p}$: $\portA$, $\portB$, $\portC$ & the ports.\\
    $\role{L}{y}$, $\role{R}{y}$, $\role{O}{y}$ & the role copies of $y$: left
      factor, right factor, output.\\
    $\clrole{L}{y}$, $\clrole{R}{y}$, $\clrole{O}{y}$ & their closing tags.\\
    $\Mul(a,b,c)$ & the six lists of $ab=c$.\\
    $\eqsplus$ & the equations with the wiring equations.\\
    $\dref$ & the calibration gadget.\\
    $\listW$, $\listP$ & the wanted and the prohibited root list.\\
    $\treeW$, $\treeP$ & the trees of the running example, with root lists
      $\listW$ and $\listP$.\\
    $(\slots,\sgraph)$ & the sibling graph, with edges~$\sgraph$.\\
    $\First(d)$, $\Last(d)$ & the first and last letters of the words in
      $\cont{d}$.\\
}
\notationtable{Blocks and weights}{
    $\blk{d\,v}$, $\blk{\cl{v}\,v'}$, $\blk{\cl{v}\,\cl{d}}$ & an entry, a
      sibling, and an exit block.\\
    $\blocks$ & the block alphabet.\\
    $\spell(u)$ & the spelling of a block word $u$.\\
    $\sibword{Z}$ & the sibling word of a path $Z$.\\
    $\gadgetword{d}{Z}$ & the gadget word; it spells the gadget tree
      $d(z_1(),\ldots,z_m())$.\\
    $\wt$ & a weight homomorphism.\\
    $\wentry{d}{v}$, $\wsib{v}{v'}$, $\wexit{v}{d}$ & the entry, sibling, and
      exit weights.\\
    $\nentry{d}{p}$ & the position of the port $p$ in the gadget $d$.\\
    $\pathwt(Z)$ & the weight of a path $Z$.\\
    \ref{feat:siblings}; \ref{feat:forests} & the two features of $\dtdI$
      (\cref{sec:overview}, p.~\pageref{feat:siblings}): a sibling does not
      reveal its parent; a gadget
      forest may be inserted below any slot node.\\
    \ref{ass:gadgets}; \ref{ass:products} & the two assumptions on the
      weights (\cref{sec:overview}, p.~\pageref{ass:gadgets}): every child list
      of a gadget, with its
      entry and exit, has the weight~$\gid$; the root lists $\listW$ and
      $\listP$ have different weights.\\
    $\val{L}{y}$, $\val{R}{y}$, $\val{O}{y}$ & the values of the comparisons at
      the role copies of $y$.\\
}
\notationtable{Codes, expansions, and separators}{
    $\codes$ & the codes of gadget forests.\\
    $\Exp(u)$ & the expansions of $u$: $u$ with words of $\codes$ in all gaps.\\
    $\wrap(u)$ & the spelling of the block word $u$ between the fixed tags.\\
    $h_\portA$ & the code of the gadget tree in $\treeW$ (\cref{sec:parsing}).\\
    $\sepK$; $\sepwt$ & a separator; the separator of a certificate $\wt$.\\
}
\notationtable{From separators to certificates}{
    (F1)--(F3) & the properties of $\codes$ in \cref{lem:completion}.\\
    $u_+$, $u_-$ & the two words of \cref{lem:completion}.\\
    $\homes$ & the home states.\\
    $\compl{q}$ & the completion of $q$.\\
    $\cact$ & the completed action.\\
    $\complword{u}{s}$ & the completed word of $u$ from $s$.\\
    $\sinit$ & the home state reached from $\qin$.\\\bottomrule
}
\end{notationsheet}

\fi

\section{Undecidability of Systems of Equations}\label{app:equations}

We derive \cref{prop:equations-undecidable} from a theorem of Bridson and
  Wilton~\cite[Thm.~2.1]{BridsonWilton15} that is contained in
  Slobodsko{\u{\i}}'s proof that the universal theory of finite groups is
  undecidable~\cite[Sec.~2]{BridsonWilton15},~\cite[Thm.~1]{Slobodskoi81};
  so we credit it to Slobodsko{\u{\i}}.
We recall finitely presented groups with minimal use of algebra.

\subsection{Finite Quotients}\label{app:finite-quotients}
A \emph{finite presentation}~$\pres$ consists of a finite set~$\gens$ of
  \emph{generators} and a finite set of \emph{relators}.
Relators are words over $\gens\cup\inv{\gens}$, where the letters of the
  disjoint copy $\inv{\gens}\deff\{\inv{x}\colon x\in\gens\}$ of~$\gens$
  stand for inverses, and each relator is required to equal~$\gid$.
A~\emph{homomorphism}~$\varphi$ from~$\pres$ to a group~$\grpG$ assigns an
  element $\varphi(x)\in\grpG$ to each generator~$x$ so that every relator
  evaluates to~$\gid$; here the value $\varphi(w)$ of a word~$w$ is the
  product of the values of its letters, and
  $\varphi(\inv{x})\deff\inv{\varphi(x)}$.
These are exactly the homomorphisms from the group that $\pres$ presents.
For instance, $\langle x\mid xx\rangle$ has one generator~$x$ and one
  relator~$xx$, so its homomorphisms to~$\grpG$ are the choices of
  $\varphi(x)$ with $\varphi(x)^2=\gid$; the construction below turns it,
  with the word $w=x$, into \cref{ex:system}.

A word~$w$ \emph{survives in a finite quotient} of~$\pres$ if
  $\varphi(w)\neq\gid$ for some homomorphism~$\varphi$ from~$\pres$ to a
  finite group, that is, if some finite group violates the
  \emph{quasi-identity} stating that $w=\gid$ whenever all relators
  equal~$\gid$.
In general, a quasi-identity is an implication from finitely many equations
  to one, required for all values of its variables (here, the generators).
Slobodsko{\u{\i}}'s Corollary on the restricted word
  problem~\cite[Cor.~on p.~155]{Slobodskoi81} says that no algorithm decides
  which quasi-identities hold in all finite groups.
We use instead the sharper theorem of Bridson and
  Wilton~\cite[Thm.~2.1]{BridsonWilton15}, which comes with a precise
  statement and a full proof: already for one fixed finite presentation, no
  algorithm decides which words survive in a finite quotient.

\subsection{From Words to Equations}\label{app:words-to-equations}
We encode a finite presentation~$\pres$ with generators~$\gens$ and a
  word~$w$ over $\gens\cup\inv{\gens}$ as a system~$\sysI_{\pres,w}$ whose
  solutions in a finite group~$\grpG$ correspond to the homomorphisms
  $\varphi\colon\pres\to\grpG$ with $\varphi(w)\neq\gid$.
Its variables are the letters of $\gens\cup\inv{\gens}$, a fresh unit
  variable~$\unit$, and \emph{prefix variables}: as an equation multiplies
  only two variables, these hold the values of the prefixes of the relators
  and of~$w$.
Its equations are the \emph{inverse equations} $x\inv{x}=\unit$ for
  $x\in\gens$, and the prefix and closing equations below.
Every relator, and the word~$w$, is a word $\pi=y_1\cdots y_m$
  with letters $y_1,\ldots,y_m\in\gens\cup\inv{\gens}$.
For each such word~$\pi$, we let $p^{\pi}_0\deff\unit$, introduce new
  variables $p^{\pi}_1,\ldots,p^{\pi}_m$, and add the \emph{prefix equations}
\begin{equation}\label{eq:prefix}
  p^{\pi}_{k-1}\,y_k=p^{\pi}_k\qquad(1\leqslant k\leqslant m).
\end{equation}
For a relator~$\pi$, we add the \emph{closing equation}
  $p^{\pi}_m\,\unit=\unit$, which forces the value of~$p^{\pi}_m$ to be the
  identity; for~$w$, we call~$p^{w}_m$ the marked variable and denote it
  by~$\marked$.
If $w$ is empty, then $m=0$ and $\marked=p^{w}_0=\unit$.
For example, $\langle x\mid xx\rangle$ and $w=x$ provide the following
  equations:
\[
  \underbrace{\unit x=p^{xx}_1,\quad p^{xx}_1\,x=p^{xx}_2,\quad
    p^{xx}_2\,\unit=\unit}_{\text{the relator $xx$}}\qquad
  \underbrace{\unit x=\marked}_{w}\qquad
  {\underbrace{x\inv{x}=\unit}_{\text{inverse}}}.
\]
Eliminating $\marked$, $\inv{x}$, $p^{xx}_1$, and~$p^{xx}_2$ leaves the
  conditions of \cref{ex:system}, with~$x$ marked.

\begin{lemma}[From Words to Equations]\label{lem:adapter}
The system $\sysI_{\pres,w}$ has a solution in some finite group if and only
  if $w$ survives in a finite quotient of~$\pres$.
\end{lemma}

\begin{proof}
We show that, for every finite group~$\grpG$, restriction to the generators
  is a bijection between the solutions of~$\sysI_{\pres,w}$ in~$\grpG$ and
  the homomorphisms $\varphi\colon\pres\to\grpG$ with $\varphi(w)\neq\gid$.
Fix images of the generators in~$\grpG$, and set $g_\unit\deff\gid$, as in
  every solution.
The inverse equations force the values of the inverse letters, and the prefix
  equations of \cref{eq:prefix} then force, by induction on~$k$, the values
  $g_{p^{\pi}_k}=g_{y_1}\cdots g_{y_k}$ of the prefix variables of each
  word~$\pi$, starting with $g_{p^{\pi}_0}=\gid$.
Hence the images of the generators extend uniquely to an assignment that
  satisfies the inverse and prefix equations.
This assignment satisfies the closing equation of a relator exactly when the
  relator evaluates to~$\gid$, and thus all closing equations exactly when
  the images define a homomorphism $\varphi\colon\pres\to\grpG$.
In that case $g_\marked=\varphi(w)$, so the last condition
  $g_\marked\neq\gid$ says precisely that $\varphi(w)\neq\gid$.
\end{proof}

\noindent Combined with the theorem of Bridson and Wilton, \cref{lem:adapter}
  yields \cref{prop:equations-undecidable}.

\begin{proof}[Proof of \cref{prop:equations-undecidable}]
Let $\pres$ be Slobodsko{\u{\i}}'s finite presentation from the theorem
  above, for which no algorithm decides whether a given word survives in a
  finite quotient.
By \cref{lem:adapter}, the computable map $w\mapsto\sysI_{\pres,w}$ reduces
  this problem to that of \cref{prop:equations-undecidable}.
\end{proof}

\subsection{From Equations to Words}\label{app:equations-to-words}
Conversely, a system~$\sysI$ can be read as the finite presentation
\[
  \presI\deff\langle\vars\mid\unit,\ ab\inv{c}\ (ab=c\text{ in }\eqs)\rangle
\]
with the word~$\marked$.
This reading yields the counterpart of \cref{lem:adapter}.
Its proof is straightforward.

\begin{lemma}[From Equations to Words]\label{lem:equations-to-words}
The word~$\marked$ survives in a finite quotient of~$\presI$ if and only if
  $\sysI$ has a solution in some finite group.
\end{lemma}

\begin{proof}
A homomorphism~$\varphi$ from~$\presI$ to a finite group~$\grpG$ assigns an
  element $g_y\deff\varphi(y)$ to each variable~$y$ so that every relator
  evaluates to~$\gid$.
The one-letter relator~$\unit$ evaluates to~$g_\unit$, so it makes the unit
  variable trivial, and each other relator $ab\inv{c}$ evaluates to
  $g_a\,g_b\,\inv{g_c}$, so it imposes the equation $g_a\,g_b=g_c$.
Hence the homomorphisms $\varphi\colon\presI\to\grpG$ are exactly the
  assignments that satisfy all but the last condition of a solution
  of~$\sysI$ in~$\grpG$.
As $\varphi(\marked)=g_\marked$, the last condition $g_\marked\neq\gid$ says
  that $\varphi(\marked)\neq\gid$, so $\marked$ survives in a finite quotient
  of~$\presI$ exactly when $\sysI$ has a solution in some finite group.
\end{proof}

\noindent Together with \cref{lem:adapter}, \cref{lem:equations-to-words}
  shows that the computable maps
  $(\pres,w)\mapsto\sysI_{\pres,w}$ and $\sysI\mapsto(\presI,\marked)$ reduce
  survival of a given word in a finite quotient of a given presentation to
  the problem of \cref{prop:equations-undecidable} and back.
Hence, these two problems are computably many-one equivalent.

\section{The Construction: Omitted Details}\label{app:construction}

This appendix completes \cref{sec:construction}: it spells out the
  computation behind the lists of the gadgets (\ref{app:picture}), collects
  the remarks on the design that the main body omits
  (\ref{app:no-sharing}--\ref{app:root-shape} and~\ref{app:closure}),
  proves \cref{obs:paths} (\ref{app:short-paths}), and writes out the DTD
  of the running example in full (\ref{app:running-dtd}).

\subsection{The Computation Behind the Gadgets}\label{app:picture}
The lists of the gadgets are designed for the grautomaton
  of \cref{sec:overview} (p.~\pageref{par:grautomaton}), so we recall it
  first.
The picture is informal, and \cref{sec:weights} (p.~\pageref{sec:weights})
  makes it precise, with the same notation.
For a gadget~$d$ and slot labels $v$ and~$v'$, the entry~$d\,v$ gets the
  weight~$\wentry{d}{v}$, the sibling~$\cl{v}\,v'$ the
  weight~$\wsib{v}{v'}$, and the exit~$\cl{v}\,\cl{d}$ the
  weight~$\wexit{v}{d}$.
In \cref{fig:overview}(b), the gadget tree has the entry
  weight $\wentry{d}{\portA}=\gid$, the sibling weight
  $\wsib{\portA}{\roleL{x}}=\mone$, and the exit weight
  $\wexit{\roleL{x}}{d}=\mone$.
Entry and exit weights are private to their gadget, and sibling weights
  are shared by all gadgets and the root (p.~\pageref{par:grautomaton}).
The weight of the siblings along a list $z_1\cdots z_m$ is the
  product $\wsib{z_1}{z_2}\cdots\wsib{z_{m-1}}{z_m}$.
The grautomaton is to ignore gadget trees: for every list that a gadget
  permits, the weights of the entry, the siblings, and the exit must multiply
  to~$\gid$~\ref{ass:gadgets}, so that a gadget tree with leaf children
  leaves the running product unchanged.

Suppose that a gadget~$d$ permits two lists $p\,v$ and~$p'\,v$ of slot labels
  with the same last label~$v$; in~$\dtdI$, the labels $p$ and~$p'$ are ports.
Then, by~\ref{ass:gadgets},
\begin{equation}\label{eq:picture}
  \wentry{d}{p}\,\wsib{p}{v}\,\wexit{v}{d}=\gid
    =\wentry{d}{p'}\,\wsib{p'}{v}\,\wexit{v}{d},
  \qquad\text{hence}\qquad
  \wsib{p}{v}\,\inv{\wsib{p'}{v}}=\inv{\wentry{d}{p}}\,\wentry{d}{p'}.
\end{equation}
The weight of the common exit cancels, and what remains ties the weights of
  the two siblings $\cl{p}\,v$ and~$\cl{p}'\,v$ to those of the two
  entries $d\,p$ and~$d\,p'$.
Recall that the two lists form the comparison of $p$ with~$p'$ at~$v$
  (\cref{fig:running}(a) shows one, with its entries and exit dashed), in
  which the order of $p$ and~$p'$ matters; two lists $\slotS\,p\,v$
  and~$\slotS\,p'\,v$, which only the calibration gadget has, form a
  comparison too.

Comparisons represent the variables of~$\sysI$ in their roles in the
  equations, and the group element that a variable denotes is read off a
  comparison.
It must be built from weights that are the same below all gadget nodes and
  below the root, since the private weights of one gadget mean nothing
  elsewhere.
We let the start label~$\slotS$ precede both $p$ and~$p'$ and measure
  from it: the value of comparing $p$ with~$p'$ at~$v$ is the weight of the
  siblings along $\slotS\,p\,v$ times the inverse of that along
  $\slotS\,p'\,v$.
We measure from~$\slotS$ because the root lists $\listW$ and~$\listP$
  start with~$\slotS$, as do the lists of the calibration gadget, and the
  grautomaton tells the root lists apart by such a value:
  \ref{ass:products} says that the value of comparing $\portA$ with~$\portB$
  at~$\roleL{\marked}$ is not~$\gid$
  (\cref{sec:overview}, p.~\pageref{par:marked-value}).
The siblings $\cl{\slotS}\,p$ and~$\cl{\slotS}\,p'$ need not occur in the
  lists of~$d$ (the calibration gadget provides them); their weights are shared
  all the same, so the value depends only on $p$, $p'$, and~$v$, and not on the
  gadget.
By \cref{eq:picture},
\begin{equation}\label{eq:picture-value}
  \bigl(\wsib{\slotS}{p}\,\wsib{p}{v}\bigr)\,
    \inv{\bigl(\wsib{\slotS}{p'}\,\wsib{p'}{v}\bigr)}
    =\inv{\nentry{d}{p}}\,\nentry{d}{p'},
  \qquad\text{where}\qquad
  \nentry{d}{p}\deff\wentry{d}{p}\,\inv{\wsib{\slotS}{p}}.
\end{equation}
Indeed, the left-hand side is
  $\wsib{\slotS}{p}\,\bigl(\wsib{p}{v}\,\inv{\wsib{p'}{v}}\bigr)\,
  \inv{\wsib{\slotS}{p'}}$, and \cref{eq:picture} replaces its middle factor
  by $\inv{\wentry{d}{p}}\,\wentry{d}{p'}$, which leaves
  $\inv{\bigl(\wentry{d}{p}\,\inv{\wsib{\slotS}{p}}\bigr)}\,
  \bigl(\wentry{d}{p'}\,\inv{\wsib{\slotS}{p'}}\bigr)$, the right-hand side.
As in \cref{sec:overview} (p.~\pageref{par:multiplies}),
  we call~$\nentry{d}{p}$ the \emph{position} of
  the port~$p$ in~$d$; the letter~$\lambda$, a Greek~$\ell$, recalls that it
  is the entry weight~$\wentry{d}{p}$, measured from~$\slotS$.
The left-hand side of \cref{eq:picture-value} consists of shared weights, and
  the right-hand side does not mention~$v$: for one gadget, the value of a
  comparison depends only on the first labels $p$ and~$p'$ of its two lists.
For instance, with the weights of \cref{fig:overview}(b), whose caption
  gives $\wsib{\slotS}{\portB}=\wsib{\portB}{\roleL{x}}=\gid$, the value
  of comparing $\portA$ with~$\portB$ at~$\roleL{x}$
  is $(\gid\cdot(\mone))\,\inv{(\gid\cdot\gid)}=\mone$.

This is how a gadget multiplies.
Suppose that, for three first labels, say $\portA$, $\portB$, and~$\portC$,
  it compares $\portA$ with~$\portB$ at one last label, $\portB$
  with~$\portC$ at a second, and $\portA$ with~$\portC$ at a third.
Then, by \cref{eq:picture-value}, the three values are
  $\inv{\nentry{d}{\portA}}\nentry{d}{\portB}$,
  $\inv{\nentry{d}{\portB}}\nentry{d}{\portC}$, and
  $\inv{\nentry{d}{\portA}}\nentry{d}{\portC}$, and the first times the
  second is the third.
Such a gadget thus forces a product relation between shared weights, and
  each equation of~$\eqsplus$ has one.

\subsection{Equations Must Not Share Gadgets}\label{app:no-sharing}
By \cref{eq:picture-value}, all comparisons of $\portA$ with~$\portB$ in the
  lists of a gadget~$d$ have the same value
  $\inv{\nentry{d}{\portA}}\nentry{d}{\portB}$, so two equations sharing a
  gadget would force equal values at the copies of their left factors.
With one gadget per equation, each equation is a self-contained condition
  on the shared sibling weights.

\subsection{A Single Label Forces the Identity}\label{app:three-copies}
Suppose that a variable~$y$ occurs as a left factor, as a right factor, and
  as an output, but has a single label~$v$ for all three roles.
By the definition of~$\Mul$, its roles still compare different pairs of ports:
  $\portA$ with~$\portB$ as a left factor, $\portB$ with~$\portC$ as a right
  factor, and $\portA$ with~$\portC$ as an output.
Now, however, all three comparisons take place at the same label~$v$, so
  the values $\valL{y}$, $\valR{y}$, and~$\valO{y}$ of
  \cref{sec:overview} (p.~\pageref{par:values}) and
  \cref{sec:construction} (p.~\pageref{par:comparisons}) are all taken
  at~$v$, and each of them is the element~$g$ that $y$ denotes.
The value of comparing $p$ with~$p'$ at~$v$ is the weight of the siblings
  along $\slotS\,p\,v$ times the inverse of that along $\slotS\,p'\,v$,
  that is, $(\wsib{\slotS}{p}\,\wsib{p}{v})\,
  \inv{(\wsib{\slotS}{p'}\,\wsib{p'}{v})}$.
In the product of the first two values, the weight of the siblings along
  $\slotS\,\portB\,v$ cancels, whatever the weights are:
\[
  (\wsib{\slotS}{\portA}\,\wsib{\portA}{v})\,
  \inv{(\wsib{\slotS}{\portB}\,\wsib{\portB}{v})}\cdot
  (\wsib{\slotS}{\portB}\,\wsib{\portB}{v})\,
  \inv{(\wsib{\slotS}{\portC}\,\wsib{\portC}{v})}
  =(\wsib{\slotS}{\portA}\,\wsib{\portA}{v})\,
  \inv{(\wsib{\slotS}{\portC}\,\wsib{\portC}{v})}.
\]
So the first value times the second is always the third.
As all three are~$g$, this reads $g\,g=g$, and multiplying by~$\inv{g}$
  gives $g=\gid$: with a single label, $y$ could denote only the identity.

\subsection{Wiring and Calibration Are Needed}\label{app:wiring-needed}
Without the gadgets of the wiring equations, the three values
  $\valL{y}$, $\valR{y}$, and~$\valO{y}$ of a variable~$y$ would be
  unrelated.
Take the system with $\vars=\{\unit,x\}$, the single equation $xx=x$, and
  $\marked=x$; it has no solution, since $xx=x$ forces the identity.
Yet the gadget of $xx=x$ and the root demand only
  $\valL{x}\,\valR{x}=\valO{x}$ and $\valL{\marked}\neq\gid$, and the values
  $\valL{x}=\valO{x}=\mone$ and $\valR{x}=\gid$ in~$\Z^{\times}$ meet both
  demands.
The calibration gadget also demands
  $\valL{\unit}=\valR{\unit}=\valO{\unit}=\gid$, but the siblings that end
  with the copies of~$\unit$ occur only in the values at these copies, so
  their weights are free to meet this demand.

Without~\ref{ass:gadgets} for the lists of the calibration gadget, the
  values at the copies of the unit would not be calibrated.
Take the system with $\vars=\{\unit\}$, no equations, and $\marked=\unit$;
  it has no solution either.
Yet its only equation gadget, that of the wiring equation
  $\unit\unit=\unit$, demands only
  $\valL{\unit}\,\valR{\unit}=\valO{\unit}$, and the values
  $\valL{\unit}=\valO{\unit}=\mone$ and $\valR{\unit}=\gid$ meet this demand,
  while $\valL{\marked}=\valL{\unit}\neq\gid$ distinguishes the root lists.

\subsection{The Two Jobs of the Calibration Gadget}\label{app:calibration-jobs}
The wiring equations involve the role copies $\roleL{\unit}$, $\roleR{\unit}$,
  and~$\roleO{\unit}$ of the unit, and no equation gadget forces the
  comparisons at them to have the value~$\gid$.
First, the calibration gadget calibrates the unit.
In an equation gadget, the two lists of a comparison start at different
  ports, with different entries.
In the calibration gadget, all six lists start at~$\slotS$, with the same entry.
Take two of its lists $\slotS\,p\,v$ and~$\slotS\,p'\,v$ with the same last
  label.
By~\ref{ass:gadgets},
  $\wentry{\dref}{\slotS}\,\wsib{\slotS}{p}\,\wsib{p}{v}\,\wexit{v}{\dref} =\gid
  =\wentry{\dref}{\slotS}\,\wsib{\slotS}{p'}\,\wsib{p'}{v}\,\wexit{v}{\dref}$.
In these equations, the weights of the common entry and of the common exit
  cancel.
So the siblings along $\slotS\,p\,v$ and along $\slotS\,p'\,v$ have the same
  weight, and the comparison has the value~$\gid$.
Second, only its lists have the siblings $\cl{\slotS}\,\portA$,
  $\cl{\slotS}\,\portB$, and~$\cl{\slotS}\,\portC$, and the root lists
  $\listW$ and~$\listP$ have $\cl{\slotS}\,\portA$ and~$\cl{\slotS}\,\portB$,
  respectively.
The block checks of \cref{sec:overview} (p.~\pageref{par:validator}) admit
  a pair of tags only if it occurs as a block in some gadget tree, and the
  root lists pass them because their siblings do~\ref{feat:siblings}; for
  $\cl{\slotS}\,\portA$ and~$\cl{\slotS}\,\portB$, the calibration gadget
  provides such a tree.
Later, the extraction of a solution from a validator also needs every block
  to occur in a gadget tree (\cref{sec:extraction},
  p.~\pageref{sec:extraction}).

Without~$\slotS$ in the rule of~$\dref$, the sibling graph would lose the
  outgoing edges of~$\slotS$, and $\listW$ would be the only list from~$\slotS$
  to~$\roleL{\marked}$ whose siblings occur in documents.
Every rule of~$\dtdI$, the root rule included, would then be closed under
  paths along the siblings that occur in documents (compare
  \cref{obs:paths}), so an automaton checking the first two tags,
  the last two, and every two adjacent tags would be a validator for every
  system.

\subsection{The Shape of the Root Lists}\label{app:root-shape}
Both root lists start with~$\slotS$ and end with~$\roleL{\marked}$, for a
  reason.
The first and the last child of the root are announced by the second tag and
  by the last tag but one of an encoding, where every automaton can inspect
  them.
So a prohibited list that differed from~$\listW$ there would be easy to
  reject.
The two lists differ in the middle, which is why they have three letters, and
  the label~$\slotS$ in front of the ports provides the third.
The block checks do not tell $\listW$ from~$\listP$: every sibling of
  $\listW$ or~$\listP$ is also a sibling of a list that a gadget permits,
  namely $\cl{\slotS}\,\portA$ and~$\cl{\slotS}\,\portB$ of the calibration
  gadget, and $\cl{\portA}\,\roleL{\marked}$
  and~$\cl{\portB}\,\roleL{\marked}$ of the gadget of
  $\marked\unit=\marked$.
For fixed $\vars$ and~$\eqs$, changing~$\marked$ changes only the root rule:
  the gadgets carry the equations, and~$\marked$ selects what a validator
  must detect.

\subsection{Paths Are Short: The Proof of Path Closure}\label{app:short-paths}
\begin{proof}[Proof of \cref{eq:arrows}]
By definition, the edges are the pairs of consecutive letters in the lists of
  the gadgets.
By \cref{eq:template}, every list of the gadget of an equation $ab=c$ is a
  port followed by a role copy.
So this gadget provides exactly the six edges $(\portA,\roleL{a})$,
  $(\portB,\roleL{a})$, $(\portB,\roleR{b})$, $(\portC,\roleR{b})$,
  $(\portA,\roleO{c})$, and~$(\portC,\roleO{c})$.
By \cref{eq:reference}, every list of the calibration gadget is~$\slotS$
  followed by a list of~$\Mul(\unit,\unit,\unit)$.
So the calibration gadget provides exactly the edges $(\slotS,\portA)$,
  $(\slotS,\portB)$, and~$(\slotS,\portC)$, and the six edges above for
  $a=b=c=\unit$.
All these edges occur on the right-hand side of \cref{eq:arrows}.
Conversely, the calibration gadget provides the pairs on the right-hand side
  that start at~$\slotS$.
For a variable~$y$, the gadget of $y\unit=y$ provides the edges
  $(\portA,\roleL{y})$, $(\portB,\roleL{y})$, $(\portA,\roleO{y})$,
  and~$(\portC,\roleO{y})$.
The gadget of $\unit y=y$ provides $(\portB,\roleR{y})$
  and~$(\portC,\roleR{y})$.
\end{proof}

By \cref{eq:arrows}, every role copy is a sink, no edge leads from a port to
  a port, and $\slotS$ has no incoming edge, so a path in the sibling graph
  has at most three letters.

\begin{proof}[Proof of \cref{obs:paths}]
By the definitions of $\sgraph$, $\First$, and~$\Last$, every list of a
  gadget~$d$ is a path in the sibling graph from $\First(d)$ to~$\Last(d)$;
  we show the converse.
For an equation gadget~$d$, such a path starts at a port and ends at a role
  copy.
By \cref{eq:arrows}, every outgoing edge of a port leads to a role copy,
  and no role copy has an outgoing edge; so the path has two letters, a
  port and a role copy of $\Last(d)$.
By \cref{eq:arrows}, the two incoming edges of each role copy come from the
  two ports of its comparison in the six lists of~$\Mul(a,b,c)$, and the role
  copies $\roleL{a}$, $\roleR{b}$, and~$\roleO{c}$ are distinct even if $a$,
  $b$, and~$c$ are not.
Hence the path is one of the six lists of~$\Mul(a,b,c)$.
For the calibration gadget, such a path leads from~$\slotS$ to a port,
  and then enters a role copy of~$\unit$ along one of the six edges of
  \cref{eq:arrows}; these are exactly the lists of \cref{eq:reference}.
Finally, a path from~$\slotS$ to~$\roleL{\marked}$ enters~$\roleL{\marked}$
  from $\portA$ or~$\portB$, and the only incoming edges of $\portA$
  and~$\portB$ come from~$\slotS$, which has none; this leaves $\listW$
  and~$\listP$.
\end{proof}

\subsection{Path Closure Is Not Automatic}\label{app:closure}
An automaton that reads the tags in pairs, like the grautomaton
  of \cref{sec:overview} (p.~\pageref{par:grautomaton}), sees the entry,
  the siblings, and the exit of every gadget node.
So at a node labelled~$d$, the block checks alone accept every path
  in the sibling graph from $\First(d)$ to~$\Last(d)$ as its child list.
Our gadgets permit all such lists, a property that other choices of lists
  lack.
If the gadget~$d$ of \cref{ex:document} did not permit $\portA\,\roleL{x}$, its
  list $\portA\,\roleO{\unit}$ would still start with~$\portA$, its list
  $\portB\,\roleL{x}$ would still end with~$\roleL{x}$, and the gadget of
  $x\unit=x$ would still provide the edge from~$\portA$ to~$\roleL{x}$.
So the block checks would admit the missing list.

\subsection{The DTD of the Running Example in Full}\label{app:running-dtd}
We write out the DTD~$\dtdI$ of \cref{ex:document} for the system
  of \cref{ex:system}:
\[
  \sysI=(\vars,\unit,\eqs,\marked)
    =\bigl(\{\unit,x\},\ \unit,\ \{xx=\unit\},\ x\bigr).
\]
The wiring equations give
  $\eqsplus=\{xx=\unit,\ x\unit=x,\ \unit x=x,\ \unit\unit=\unit\}$, and
  their gadgets are $d_{xx=\unit}$, written~$d$ as in \cref{ex:document},
  $d_{x\unit=x}$, $d_{\unit x=x}$, and~$d_{\unit\unit=\unit}$.
The alphabet $\Sigma=\slots\cup\gadgets\cup\{\rootl\}$ has sixteen labels:
\[
  \slots=\{\slotS,\portA,\portB,\portC,\roleL{x},\roleR{x},\roleO{x},
    \roleL{\unit},\roleR{\unit},\roleO{\unit}\},\qquad
  \gadgets=\{d,d_{x\unit=x},d_{\unit x=x},d_{\unit\unit=\unit},\dref\},
\]
and the root label~$\rootl$.
The rules of~$\dtdI$ are
\begin{alignat*}{3}
  v&\to\gadgets^* &&&&\text{for every $v\in\slots$},\\
  d&\to\Mul(x,x,\unit)&&=\{\portA\,\roleL{x},\ \portB\,\roleL{x},\
    \portB\,\roleR{x},\ \portC\,\roleR{x},\ \portA\,\roleO{\unit},\
    \portC\,\roleO{\unit}\} &\qquad&\text{for $xx=\unit$},\\
  d_{x\unit=x}&\to\Mul(x,\unit,x)&&=\{\portA\,\roleL{x},\ \portB\,\roleL{x},\
    \portB\,\roleR{\unit},\ \portC\,\roleR{\unit},\ \portA\,\roleO{x},\
    \portC\,\roleO{x}\} &&\text{for $x\unit=x$},\\
  d_{\unit x=x}&\to\Mul(\unit,x,x)&&=\{\portA\,\roleL{\unit},\
    \portB\,\roleL{\unit},\ \portB\,\roleR{x},\ \portC\,\roleR{x},\
    \portA\,\roleO{x},\ \portC\,\roleO{x}\} &&\text{for $\unit x=x$},\\
  d_{\unit\unit=\unit}&\to\Mul(\unit,\unit,\unit)&&=\{\portA\,\roleL{\unit},\
    \portB\,\roleL{\unit},\ \portB\,\roleR{\unit},\ \portC\,\roleR{\unit},\
    \portA\,\roleO{\unit},\ \portC\,\roleO{\unit}\} &&\text{for
    $\unit\unit=\unit$},\\
  \dref&\to\slotS\,\Mul(\unit,\unit,\unit)&&=\{\slotS\,\portA\,\roleL{\unit},\
    \slotS\,\portB\,\roleL{\unit},\ \slotS\,\portB\,\roleR{\unit},\
    \slotS\,\portC\,\roleR{\unit},\ \slotS\,\portA\,\roleO{\unit},\
    \slotS\,\portC\,\roleO{\unit}\} &&\text{(calibration)},\\
  \rootl&\to\listW=\slotS\,\portA\,\roleL{x} &&&&\text{(root)}.
\end{alignat*}
The tree $\treeW$ of \cref{ex:document} is a document: its root has the
  child list $\slotS\,\portA\,\roleL{x}=\listW$, the node~$\slotS$ has the
  single child~$d$, the node~$d$ has the child list
  $\portA\,\roleL{x}\in\Mul(x,x,\unit)$, and the four leaves, labelled by
  slot labels, have the empty child list, which $\gadgets^*$ contains.
The tree~$\treeP$ differs only in the child list
  $\slotS\,\portB\,\roleL{x}$ of the root, which is not~$\listW$, so it
  violates only the rule of~$\rootl$.

\section{Remarks on the Construction and the Proof}\label{app:remarks}

This appendix collects remarks that the proof does not need.

\subsection{The Three Links}\label{app:three-links}
We recall why each link of our chain holds, and which statements prove it:
\begin{center}\vspace{-1pt}
\tablestyle
\begin{tabular}{T{.23\textwidth}T{.40\textwidth}T{.27\textwidth}}
\toprule
\tablehead Link & Why it holds & Statement and lemmata\\
\midrule
solution $\Leftrightarrow$ certificate\newline (algebra)
  & We choose the child lists of a gadget so that its neutrality equations
  hold iff the values satisfy its equation.
  & \Cref{lem:algebra}\newline
  Lemmata~\ref{lem:module}, \ref{lem:calibration}, and~\ref{lem:comparison}\\
certificate $\Leftrightarrow$ separator\newline (main step)
  & A grautomaton that multiplies the weights of a certificate does not
  notice inserted forests.
  Conversely, in an automaton that accepts all expansions of one word and no
  expansion of another, the completed actions of the blocks permute the home
  states.
  & \Cref{lem:certsep}\newline
  \cref{lem:neutral,lem:insertion,lem:completion}\\
separator $\Leftrightarrow$\newline \mbox{XML-streamable}\newline
  (automata)
  & Between their fixed tags, the encodings of the documents are exactly the
  spellings of the block words a separator must contain.
  & \Cref{lem:separation}\newline
  \Cref{lem:root-bodies} and\newline \Cref{obs:paths}\\
\bottomrule
\end{tabular}
\vspace{-4pt}
\end{center}

\subsection{What the Proof Uses}\label{app:proof-uses}
We list five features of the construction and where the proof uses them:
\begin{center}\vspace{-1pt}
\tablestyle
\begin{tabular}{T{.38\textwidth}T{.55\textwidth}}
\toprule
\tablehead Feature & Use in the proof\\
\midrule
Entry and exit weights are private to a gadget; sibling weights are shared.
  & Every equation gadget is one equation between values built from shared
  weights
  (\cref{lem:comparison,lem:module}).\\
Every slot label permits~$\gadgets^*$.
  & Forests fill all gaps of $\sibword{\listW}$ and~$\sibword{\listP}$
  (\cref{lem:root-bodies}), and
  inserting a forest code at a gap of a forest code gives a forest code
  (\cref{lem:insertion}).\\
Every gadget permits all paths in the sibling graph between its first and last
  labels (\cref{obs:paths}).
  & A body of blocks cannot hide a violated rule below the root
  (\cref{lem:root-bodies}).\\
Every block occurs in a gadget tree with leaf children (coverage,
  \cref{sec:weights}).
  & The completed action of every block is one of the maps in a composite
  that is the identity on the home states, hence a permutation
  (\cref{lem:completion}).\\
Block words between the fixed tags give only the root lists $\listW$
  and~$\listP$ (\cref{lem:root-bodies}), and the root rule
  permits~$\listW$.
  & A separator has a single decision to take.
  The grautomaton takes it by the weights of $\listW$ and~$\listP$, and the
  extraction of \cref{sec:extraction} starts from the opposite answers on
  all expansions of~$\sibword{\listW}$ and~$\sibword{\listP}$.\\
\bottomrule
\end{tabular}
\vspace{-4pt}
\end{center}

\subsection{The Chain in the Running Example}\label{app:chain-example}
In the running example, we can follow the chain of \cref{sec:overview}
  (p.~\pageref{sec:overview}) by hand.
Every validator yields a separator by \cref{lem:separation}, and hence a
  certificate by \cref{lem:certsep}.
For the gadget~$d$, \cref{lem:module} gives
  $\valL{x}\,\valR{x}=\valO{\unit}$, which calibration and wiring
  (\cref{lem:calibration}) turn into $g_x^2=\gid$.
Moreover, $g_x\neq\gid$ by \cref{eq:target}, as the certificate
  distinguishes the root lists.
So every validator, whatever its states, hides an element of order two.

\subsection{Changes of the Promise}\label{app:promise}
The reduction is robust under changes of the promise.
We look at two of them.

First, the reduction works under the promise that the input encodes a
  single tree with root label~$\rootl$.
A validator for~$\dtdI$ answers correctly on these trees in particular.
Conversely, the passage from a validator to a separator in
  \cref{lem:separation} uses only such trees.

Second, the same holds under the forest promise, where every forest other
  than a single document must be rejected.
A validator under this promise answers correctly on all trees, so it is a
  validator for~$\dtdI$.
Conversely, if $\dtdI$ is XML-streamable, then it has a certificate
  (\cref{thm:criterion}).
The validator of \cref{sec:validator} (p.~\pageref{sec:validator}) built
  from this certificate accepts only words $\wrap(u)$ with no tag of the
  root in~$u$.
Hence it rejects every forest with zero or several trees.
Indeed, the empty forest is encoded by the empty word, which is not of this
  form.
In a word~$\wrap(u)$, the first tag~$\rootl$ can be closed only by the last
  tag~$\cl{\rootl}$, so a forest with this encoding has a single tree.
If the input may contain tags outside $\Sigma\cup\Sigmabar$, the validator
  of \cref{sec:validator} also rejects every word with such a tag.

\section{The Algebra of a Gadget}\label{app:algebra}

This appendix proves \cref{lem:module,lem:calibration} and
  \cref{eq:target}, and it completes the proof of \cref{lem:algebra}.
It then shows the certificate built from a solution at work.

\subsection{A Gadget Seen from~\texorpdfstring{$\slotS$}{S}}%
\label{app:from-start}
The values are measured from~$\slotS$, while the lists of an equation gadget
  start at the ports.
As in \cref{eq:picture-value}, we bridge
  this difference by splitting the entry weight of a gadget at a port~$p$
  into a remaining factor and the weight
  $\wsib{\slotS}{p}=\pathwt(\slotS\,p)$ of the sibling from~$\slotS$ to~$p$.
For an equation gadget, the remaining factor is the
  position~$\nentry{d}{p}$ of \cref{eq:picture-value}.
The calibration gadget has no entry at a port.
There, the weight of its entry at~$\slotS$ takes this role.
So we extend \cref{eq:picture-value} to the calibration gadget: the
  position of a port $p\in\{\portA,\portB,\portC\}$ in a gadget~$d$
  is
\begin{equation}\label{eq:normalised}
\begin{aligned}
  \nentry{d}{p}&\deff\wentry{d}{p}\,\inv{\pathwt(\slotS\,p)}
    &&\text{if $d$ is an equation gadget, and}\\
  \nentry{\dref}{p}&\deff\wentry{\dref}{\slotS}
    &&\text{for the calibration gadget.}
\end{aligned}
\end{equation}
Thus $\wentry{d}{p}=\nentry{d}{p}\,\pathwt(\slotS\,p)$ in an equation
  gadget.
In the calibration gadget, whose lists start at~$\slotS$, the position is the
  entry weight itself, and it is the same for all three ports.
Every list of a gadget~$d$ passes through exactly one port~$p$ and ends with
  a role copy~$v$: it is $p\,v$ in an equation gadget and $\slotS\,p\,v$
  in~$\dref$.
Since $\pathwt(\slotS\,p)\,\wsib{p}{v}=\pathwt(\slotS\,p\,v)$, its neutrality
  equation reads, for all gadgets,
\begin{equation}\label{eq:normal-content}
  \nentry{d}{p}\,\pathwt(\slotS\,p\,v)\,\wexit{v}{d}=\gid.
\end{equation}
By \cref{eq:template} and the definition of~$\Mul$, every list of an
  equation gadget is a port followed by a role copy.
By \cref{eq:reference}, every list of~$\dref$ is~$\slotS$ followed by such a
  list.
Neither~$\slotS$ nor a role copy is a port, so the list passes through
  exactly one port.
The siblings of the path~$\slotS\,p\,v$ are those of~$\slotS\,p$ followed
  by~$\blk{\cl{p}\,v}$, whose weight is~$\wsib{p}{v}$.
So $\pathwt(\slotS\,p\,v)=\pathwt(\slotS\,p)\,\wsib{p}{v}$ by the
  definition of path weights.
For an equation gadget, \cref{eq:normal-content} is the neutrality equation
  $\wentry{d}{p}\,\wsib{p}{v}\,\wexit{v}{d}=\gid$ of the list~$p\,v$, with
  $\wentry{d}{p}=\nentry{d}{p}\,\pathwt(\slotS\,p)$.
For~$\dref$, it is the neutrality equation
  $\wentry{\dref}{\slotS}\,\pathwt(\slotS\,p\,v)\,\wexit{v}{\dref}=\gid$ of
  the list~$\slotS\,p\,v$, as $\wentry{\dref}{\slotS}=\nentry{\dref}{p}$.
Seen from~$\slotS$, an equation gadget thus looks like the calibration gadget,
  except that it has a separate entry for each port.
The computation of \cref{app:picture} (p.~\pageref{app:picture}) now
  becomes a lemma.

\begin{lemma}[Comparison]\label{lem:comparison}
Let $\wt\colon\blocks^*\to\grpG$ be a homomorphism, and let two lists of a
  gadget~$d$ pass through the ports $p$ and~$p'$ and end with the same role
  copy~$v$.
\begin{enumerate}
\item If $\wt$ satisfies the neutrality equations of both lists, then
  $\pathwt(\slotS\,p\,v)\,\inv{\pathwt(\slotS\,p'\,v)}
  =\inv{\nentry{d}{p}}\,\nentry{d}{p'}$.
\item Conversely, if $\pathwt(\slotS\,p\,v)\,\inv{\pathwt(\slotS\,p'\,v)}
  =\inv{\nentry{d}{p}}\,\nentry{d}{p'}$, then both neutrality equations hold
  once $\wt$ gives the exit~$\blk{\cl{v}\,\cl{d}}$ the weight
  $\inv{\bigl(\nentry{d}{p}\,\pathwt(\slotS\,p\,v)\bigr)}$ instead.
\end{enumerate}
\end{lemma}

\noindent In words: if both lists satisfy their neutrality equations, the
  value of the comparison of $p$ with~$p'$ is
  $\inv{\nentry{d}{p}}\,\nentry{d}{p'}$, built from the two positions.
It depends neither on the role copy nor on the exit weight.

\begin{proof}
By \cref{eq:normal-content}, the two neutrality equations say that
  $\pathwt(\slotS\,p\,v)=\inv{\nentry{d}{p}}\,\inv{\wexit{v}{d}}$ and
  $\pathwt(\slotS\,p'\,v)=\inv{\nentry{d}{p'}}\,\inv{\wexit{v}{d}}$.
If both hold, the common exit weight cancels:
\[
  \pathwt(\slotS\,p\,v)\,\inv{\pathwt(\slotS\,p'\,v)}
  =\inv{\nentry{d}{p}}\,\inv{\wexit{v}{d}}\,\wexit{v}{d}\,\nentry{d}{p'}
  =\inv{\nentry{d}{p}}\,\nentry{d}{p'}.
\]
For the second claim, we put
  $\wexit{v}{d}\deff\inv{\bigl(\nentry{d}{p}\,\pathwt(\slotS\,p\,v)\bigr)}$.
Neither path weights nor positions depend on exit weights.
The equation of the list through~$p$ holds by this choice.
The assumption gives
  $\pathwt(\slotS\,p'\,v)=\inv{\nentry{d}{p'}}\,\nentry{d}{p}\,
  \pathwt(\slotS\,p\,v)$, and hence the equation of the list through~$p'$:
\[
  \nentry{d}{p'}\,\pathwt(\slotS\,p'\,v)\,\wexit{v}{d}
  =\nentry{d}{p'}\,\inv{\nentry{d}{p'}}\,\nentry{d}{p}\,\pathwt(\slotS\,p\,v)\,
    \inv{\pathwt(\slotS\,p\,v)}\,\inv{\nentry{d}{p}}=\gid.\qedhere
\]
\end{proof}

\noindent Applied to an equation gadget, the lemma shows that the gadget
  multiplies.
Applied to the calibration gadget, it shows that the unit is calibrated.

\subsection{Multiplication}\label{app:multiplication}
\begin{proof}[Proof of \cref{lem:module}]
Let $d\deff d_{ab=c}$.
By the definition of~$\Mul$, the six lists of~$d$ form three comparisons: of
  $\portA$ with~$\portB$ at~$\roleL{a}$, of $\portB$ with~$\portC$
  at~$\roleR{b}$, and of $\portA$ with~$\portC$ at~$\roleO{c}$.
Their values are $\valL{a}$, $\valR{b}$, and~$\valO{c}$
  by \cref{eq:values}, so \cref{lem:comparison} relates the six neutrality
  equations to the three conditions
\begin{equation}\label{eq:routes}
  \valL{a}=\inv{\nentry{d}{\portA}}\,\nentry{d}{\portB},\qquad
  \valR{b}=\inv{\nentry{d}{\portB}}\,\nentry{d}{\portC},\qquad
  \valO{c}=\inv{\nentry{d}{\portA}}\,\nentry{d}{\portC}.
\end{equation}

\noindent\emph{Only if.}
Suppose that the six neutrality equations hold.
By the first claim of \cref{lem:comparison}, so do the three conditions
  in \cref{eq:routes}.
The product of the first two telescopes:
\[
  \valL{a}\,\valR{b}
  =\inv{\nentry{d}{\portA}}\,\nentry{d}{\portB}\,
    \inv{\nentry{d}{\portB}}\,\nentry{d}{\portC}
  =\inv{\nentry{d}{\portA}}\,\nentry{d}{\portC}=\valO{c}.
\]

\noindent\emph{If.}
Suppose that $\valL{a}\,\valR{b}=\valO{c}$.
We choose the positions $\nentry{d}{\portA}\deff\gid$,
  $\nentry{d}{\portB}\deff\valL{a}$, and $\nentry{d}{\portC}\deff\valO{c}$,
  that is, the entry weights
  $\wentry{d}{p}\deff\nentry{d}{p}\,\pathwt(\slotS\,p)$.
The first and the third condition of \cref{eq:routes} hold by this choice,
  and the second holds since
  $\inv{\nentry{d}{\portB}}\,\nentry{d}{\portC}
  =\inv{(\valL{a})}\,\valO{c}=\valR{b}$ by the assumption.
The role copies $\roleL{a}$, $\roleR{b}$, and~$\roleO{c}$ are distinct, even
  if $a$, $b$, and~$c$ are not.
So each of them has its own exit weight.
For each, the second claim of \cref{lem:comparison} provides an exit weight
  that satisfies its two neutrality equations.
\looseness=-1
\end{proof}

\subsection{Calibration and Wiring}\label{app:calibration}
\begin{proof}[Proof of \cref{lem:calibration}]
The lists $\slotS\,\portA\,\roleL{\unit}$ and~$\slotS\,\portB\,\roleL{\unit}$
  of the calibration gadget form the comparison of $\portA$ with~$\portB$
  at~$\roleL{\unit}$.
By \cref{eq:normalised}, the positions of $\portA$ and~$\portB$ in this
  gadget are the same element~$\wentry{\dref}{\slotS}$.
So the first claim of \cref{lem:comparison} gives
  $\valL{\unit}=\inv{\wentry{\dref}{\slotS}}\,\wentry{\dref}{\slotS}=\gid$.
The same argument for the lists that end with $\roleR{\unit}$ and
  with~$\roleO{\unit}$ gives $\valR{\unit}=\valO{\unit}=\gid$.
The gadget of every equation of~$\eqsplus$ admits entry and exit weights
  that satisfy its six neutrality equations, namely those given by~$\wt$.
So the \emph{only if} direction of \cref{lem:module} applies to it.
\Cref{lem:module} for the wiring equation $y\unit=y$ now gives
  $\valL{y}\,\valR{\unit}=\valO{y}$, hence $\valL{y}=\valO{y}$.
For the wiring equation $\unit y=y$, it gives
  $\valL{\unit}\,\valR{y}=\valO{y}$, hence $\valR{y}=\valO{y}$.
Together, $\valL{y}=\valR{y}=\valO{y}$.
\looseness=-1
\end{proof}

\subsection{Distinguishing the Root Lists}\label{app:target}
\begin{proof}[Proof of \cref{eq:target}]
By \cref{eq:values} for $y=\marked$ and the definition of the root lists,
  $\valL{\marked}=\pathwt(\listW)\,\inv{\pathwt(\listP)}$.
By \cref{def:certificate}, $\wt$ distinguishes the root lists $\listW$
  and~$\listP$ when $\pathwt(\listW)\neq\pathwt(\listP)$.
Group elements $g$ and~$h$ differ exactly when $g\,\inv{h}\neq\gid$.
So $\wt$ distinguishes $\listW$ from~$\listP$ exactly when
  $\valL{\marked}\neq\gid$.
\end{proof}

\subsection{Algebraic Equivalence}\label{app:algebraic-equivalence}
\begin{proof}[Proof of \cref{lem:algebra}, from a solution to a
  certificate, in full]
Let $(g_y)_{y\in\vars}$ be a solution of~$\sysI$ in a finite
  group~$\grpG$.
We choose the shared weights first, one for each edge in \cref{eq:arrows}.
The three siblings $\blk{\cl{\slotS}\,\portA}$, $\blk{\cl{\slotS}\,\portB}$,
  and~$\blk{\cl{\slotS}\,\portC}$ get the weight~$\gid$.
Two siblings end with each role copy of~$y$: they come from the ports
  $\portA$ and~$\portB$ for~$\roleL{y}$, from $\portB$ and~$\portC$
  for~$\roleR{y}$, and from $\portA$ and~$\portC$ for~$\roleO{y}$.
The sibling from the first of the two ports gets the weight~$g_y$, and the
  one from the second gets~$\gid$.
For instance, $\wsib{\portA}{\roleL{y}}=g_y$ and
  $\wsib{\portB}{\roleL{y}}=\gid$.
Then $\valL{y}=\valR{y}=\valO{y}=g_y$ for every variable~$y$, by the
  definition of the values in \cref{eq:values}.
Indeed,
  $\valL{y}=\pathwt(\slotS\,\portA\,\roleL{y})\,
  \inv{\pathwt(\slotS\,\portB\,\roleL{y})}
  =(\gid\cdot g_y)\,\inv{(\gid\cdot\gid)}=g_y$, and likewise for $\valR{y}$
  and~$\valO{y}$.
Next come the private weights.
Every equation $ab=c$ of~$\eqsplus$ satisfies $g_a\,g_b=g_c$ (the wiring
  equations because $g_\unit=\gid$).
Its values thus satisfy $\valL{a}\,\valR{b}=\valO{c}$, and
  \cref{lem:module} provides entry and exit weights for its gadget.
No two equations share a gadget, so these choices do not interfere.
In the calibration gadget, every list $\slotS\,p\,v$ of \cref{eq:reference}
  has the weight $\pathwt(\slotS\,p\,v)=\gid$, since $g_\unit=\gid$, so we may
  give the entry and the three exits of~$\dref$ the weight~$\gid$.
All neutrality equations hold, and the root lists are distinguished, since
  $\pathwt(\listW)=g_\marked\neq\gid=\pathwt(\listP)$.
\end{proof}

\noindent If $\marked=\unit$, the system demands $\gid\neq\gid$ and has no
  solution.
In~$\dtdI$, both root lists then belong to the calibration gadget.
Its neutrality equations force $\pathwt(\listW)=\pathwt(\listP)$, so this
  case needs no exception.

\subsection{The Certificate of a Solution}\label{app:solution-certificate}
In the certificate built from a solution, $\pathwt(\slotS\,p)=\gid$ at every
  port~$p$, so the entry weights of the gadget~$d$ of an equation $ab=c$ are
  the
  positions $\gid$, $g_a$, and~$g_c$ of $\portA$, $\portB$, and~$\portC$,
  as chosen in the proof of \cref{lem:module}.
Its exit weights are $\inv{g_a}$, $\inv{g_c}$, and~$\inv{g_c}$ at
  $\roleL{a}$, $\roleR{b}$, and~$\roleO{c}$.
We get them from the second claim of \cref{lem:comparison}, with
  $\portA\,\roleL{a}$, $\portC\,\roleR{b}$, and~$\portA\,\roleO{c}$ as the
  lists through~$p$.
Each is the inverse of the product of the entry weight and the sibling
  weight of its list.
The following table lists the weights of the three blocks of each
  word~$\gadgetword{d}{Z}$ for these entry and exit weights, and shows where
  the equation enters.
Five of the six words have the weight~$\gid$ for arbitrary elements $g_a$,
  $g_b$, and~$g_c$, and the remaining one, boxed, has it exactly when
  $g_a\,g_b=g_c$.
\begin{center}
\tablestyle
\begin{tabular}{lcccccc}
\toprule
\tablehead List~$Z$ & $\portA\,\roleL{a}$ & $\portB\,\roleL{a}$
  & $\portB\,\roleR{b}$ & $\portC\,\roleR{b}$ & $\portA\,\roleO{c}$
  & $\portC\,\roleO{c}$\\
\midrule
Entry & $\gid$ & $g_a$ & $g_a$ & $g_c$ & $\gid$ & $g_c$\\
Sibling & $g_a$ & $\gid$ & $g_b$ & $\gid$ & $g_c$ & $\gid$\\
Exit & $\inv{g_a}$ & $\inv{g_a}$ & $\inv{g_c}$ & $\inv{g_c}$ & $\inv{g_c}$
  & $\inv{g_c}$\\
\midrule
$\wt(\gadgetword{d}{Z})$ & $\gid$ & $\gid$ & $\boxed{g_a\,g_b\,\inv{g_c}}$
  & $\gid$ & $\gid$ & $\gid$\\
\bottomrule
\end{tabular}
\end{center}
In this certificate, the root list~$\listP$ has the weight~$\gid$.
An arbitrary certificate need not give either root list the
  weight~$\gid$: it only has to distinguish them.

\subsection{The Running Example}\label{app:algebra-example}
In \cref{ex:weights}, the gadget~$d$ of the equation $xx=\unit$ has the
  weights of the table with $g_a=g_b=\mone$ and $g_c=\gid$.
The equation $xx=\unit$ itself enters through the list
  $\portB\,\roleR{x}$: the neutrality equations of the other five
  lists hold for arbitrary $g_x$ and~$g_\unit$, and that of
  $\portB\,\roleR{x}$ reads $(\mone)\cdot(\mone)\cdot\gid=\gid$, which holds
  because $(\mone)^2=\gid$.
The siblings $\blk{\cl{\portB}\,\roleL{x}}$
  and~$\blk{\cl{\portB}\,\roleR{x}}$ have the
  weights $\gid$ and~$\mone$: separate role copies let both comparisons have
  the value~$\mone$, although $\portB$ is second in one and first in the
  other.

\section{Parsing Bodies of Blocks}\label{app:parsing}

This appendix proves \cref{lem:root-bodies,lem:separation}, after some
  remarks on codes and expansions.

\subsection{Codes and Expansions}\label{app:codes}
The code of a gadget tree in \cref{eq:forest-code} arises from
  $\gadgetword{d}{z_1\cdots z_m}$ by inserting~$h_k$
  right after the block that opens the $k$-th child: the entry for the first
  child, and the sibling $\blk{\cl{z}_{k-1}\,z_k}$ for the other children.
Every forest~$F_k$ is smaller than the gadget tree, so the recursive
  definition in \cref{eq:forest-code} terminates.
The code $h_\portA=\blk{d\,\portA}\blk{\cl{\portA}\,\roleL{x}}
  \blk{\clroleL{x}\,\cl{d}}$ of \cref{sec:parsing}
  (p.~\pageref{par:fixed-tags}) is named after the label~$\portA$ of its
  root's first child.

We first support a claim of \cref{sec:parsing}
  (p.~\pageref{par:fixed-tags}): the letters of~$\blocks$ are the pairs of
  tags that occur as blocks in gadget trees.
By the definition of~$\blocks$, neither $\rootl$ nor~$\cl{\rootl}$ occurs in
  the spelling of a block.
The root of a gadget tree is a gadget node, and the rules of gadgets and of
  slot labels do not mention~$\rootl$.
So no node of a gadget tree has the label~$\rootl$.
Thus, if two slot nodes of a gadget tree are consecutive children of the
  same parent, then this parent is a gadget node.
Hence every block of a gadget tree is a letter of~$\blocks$: an
  entry~$\blk{d\,v}$ or exit~$\blk{\cl{v}\,\cl{d}}$ joins a gadget node to
  its first or last child, so $v\in\First(d)$ or $v\in\Last(d)$, and a
  sibling~$\blk{\cl{v}\,v'}$ joins consecutive children of a gadget node,
  so $(v,v')\in\sgraph$.
Conversely, by coverage, every letter of~$\blocks$ occurs in some
  code~$\gadgetword{d}{Z}$ of a gadget tree.

We close with two remarks on expansions.
The expansions of the empty word are the words of~$\codes$, and an
  expansion of a word $\omega_1\cdots\omega_n$ may contain further
  occurrences of the letters~$\omega_k$.
Intuitively, an expansion of~$\sibword{\listW}$ is what a validator reads
  between the fixed tags of a document: the two siblings of the root list,
  with arbitrary gadget forests hidden before, between, and after them.
A validator makes a single decision, between $\listW$
  and~$\listP$ (p.~\pageref{feat:siblings}), but must make it regardless of
  these forests.
By \cref{lem:separation}, separators are what validators become without the
  fixed tags.

\subsection{Blocks Cut Across the Tree}\label{app:blocks-cut}
In the encoding of \cref{eq:running-xml}, not every two adjacent tags form a
  block.
The leaf with label~$\portA$ below the gadget node opens at the end
  of $\blk{d\,\portA}$ and closes at the start of
  $\blk{\cl{\portA}\,\roleL{x}}$.
The last child of the root, with label~$\roleL{\marked}=\roleL{x}$, closes
  among the fixed tags.
In every document, the two tags of a leaf never form a block.
Indeed, a gadget node has at least two children, and so has the root
  (\cref{sec:construction}, p.~\pageref{eq:dtd}).
So a leaf is a slot node, opened by the second tag of a block or by the
  second fixed tag.
Blocks thus cut across the tree, and the proof of \cref{lem:root-bodies}
  below tracks the open nodes.

\begin{proof}[Proof of \cref{lem:root-bodies}]
\emph{First Claim.}
Fix $Z=\slotS\,z\,\roleL{\marked}$ with $z\in\{\portA,\portB\}$, so that
  $\sibword{Z}=\omega_1\omega_2$ with $\omega_1=\blk{\cl{\slotS}\,z}$ and
  $\omega_2=\blk{\cl{z}\,\roleL{\marked}}$.
Let $h_0$, $h_1$, and~$h_2$ be the codes of gadget forests $F_0$, $F_1$,
  and~$F_2$.
The tree $\rootl\bigl(\slotS(F_0),z(F_1),\roleL{\marked}(F_2)\bigr)$ has
  the root list~$Z$.
It satisfies the rules at all other nodes: at the children of its root,
  since every slot label permits~$\gadgets^*$, and at the nodes of $F_0$,
  $F_1$, and~$F_2$, as gadget trees are locally valid.
Spelling the code of a gadget forest gives its encoding
  (\cref{sec:parsing}, p.~\pageref{par:forest-codes}), so $\spell(h_k)$ is
  the encoding of~$F_k$, and the tree has the encoding
\[
  \rootl\,\slotS\spell(h_0)\,\cl{\slotS}\,z\spell(h_1)\,\cl{z}\,
  \roleL{\marked}\spell(h_2)\,\clroleL{\marked}\,\cl{\rootl}
  =\wrap(h_0\,\omega_1\,h_1\,\omega_2\,h_2).
\]
Conversely, every tree with root label~$\rootl$ and root list~$Z$ that
  satisfies the rules at all other nodes has this form: by the rules of the
  slot labels, the forests inside the children of its root are gadget
  forests.

\emph{Second Claim.}
Let $u=\omega_1\cdots\omega_n$ be a block word such that $\wrap(u)$ encodes
  a tree, \ie $\wrap(u)\in\XMLS$.
We show below that this tree has the root label~$\rootl$ and the root list
  $\listW$ or~$\listP$, and satisfies the rules at all other nodes.
This suffices.
By the first claim, the encoding $\wrap(u)$ of this tree is then $\wrap(u')$
  for some $u'\in\Exp(\sibword{\listW})\cup\Exp(\sibword{\listP})$.
A word of tags has at most one decomposition into spellings
  (\cref{sec:weights}, p.~\pageref{eq:running-xml}), so $u'=u$.

We read $\wrap(u)$ from left to right and follow the \emph{open nodes},
  those whose opening tag has been read and whose closing tag has not.
Only the proof follows them; no validator has to store them.
Since the word encodes a tree, an opening tag opens a child of the last open
  node, and a closing tag closes the last open node and carries its label.
The tag~$\rootl$ occurs in $\wrap(u)$ only as the first tag, as no block
  contains it.
So only the root has the label~$\rootl$.
Every other node is a slot node or a gadget node.
We claim that after the first two tags $\rootl\,\slotS$, and after every
  block of~$u$, the labels of the open nodes, listed from the root down,
  form the \emph{stack}
\begin{equation}\label{eq:chain}
  \rootl,\ v_0,\ d_1,\ v_1,\ \ldots,\ d_m,\ v_m\qquad
  (v_k\in\slots,\ d_k\in\gadgets,\ m\geqslant 0)
\end{equation}
  in which slot labels and gadgets alternate below the root, ending with a
  slot label.
By the definition of~$\blocks$, an entry~$\blk{d\,v}$ has $v\in\First(d)$,
  a sibling~$\blk{\cl{v}\,v'}$ has $(v,v')\in\sgraph$, and an
  exit~$\blk{\cl{v}\,\cl{d}}$ has $v\in\Last(d)$.
After $\rootl\,\slotS$, the stack is $\rootl,\slotS$, and a block changes
  such a stack in one of three ways, keeping its form:
\begin{itemize}[leftmargin=*]
\item an entry $\blk{d\,v}$ opens a child with label~$d$ of the last open
  node, a slot node, and then a child with label~$v$ of this gadget node,
  and appends $d$
  and~$v$ to the stack; the gadget node thus gets a first child with a label
  in~$\First(d)$;
\item a sibling $\blk{\cl{v}\,v'}$ closes the last open node, a slot node
  whose label is therefore~$v$, and opens the next child of the same parent,
  labelled~$v'$, so $v'$ replaces~$v$ in the stack; $(v,v')$ is an edge
  in~$\sgraph$;
\item an exit $\blk{\cl{v}\,\cl{d}}$ closes the last open node, a slot node
  whose label is therefore~$v$, and then its parent, whose label is
  therefore~$d$; this requires
  $m>0$, since the root does not carry the label~$d$, and it removes $d_m$
  and~$v_m$ from the stack; the gadget node thus gets a last child with a
  label in~$\Last(d)$.
\end{itemize}
This proves the claim.
It also shows how every node other than the root and its first child is
  opened: a child of a slot node by the first tag of an entry,
  the first child of a gadget node by the second tag of an entry, and every
  later child of a gadget node or of the root by the second tag of a sibling,
  whose first tag closes the preceding child.
Three consequences follow.
Every child of a slot node is a gadget node, so all rules of slot labels
  hold.
A gadget node with label~$d$ is opened only by an entry and closed only by
  an exit (the tag~$\cl{d}$ occurs only in exits), and its consecutive
  children are joined by siblings, so its child list starts with a label
  of~$\First(d)$, proceeds along edges in~$\sgraph$, and ends with a label
  of~$\Last(d)$.
By \cref{obs:paths}, this child list belongs to~$\cont{d}$.
Finally, the last two tags $\clroleL{\marked}\,\cl{\rootl}$ close the last
  open node and then its parent.
The tag~$\cl{\rootl}$ closes a node with label~$\rootl$.
In a stack of the form in \cref{eq:chain}, only the root has this label.
So the stack before these two tags is $\rootl,\roleL{\marked}$.
The root list thus starts with~$\slotS$, proceeds along edges
  in~$\sgraph$, as the later children of the root are opened by siblings,
  and ends with~$\roleL{\marked}$; it is $\listW$ or~$\listP$ by
  \cref{obs:paths}.
\end{proof}

\subsection{Regular Separation}\label{app:regular-separation}
The proof of \cref{lem:separation} needs the second claim of
  \cref{lem:root-bodies}.
Indeed, the automaton built from a separator~$\sepK$ accepts $\wrap(u)$ for
  every $u\in\sepK$, even when $u$ is an expansion of neither word.
It never checks that the tags match.
The restriction to encodings of trees supplies the matching.
The second claim shows that this restriction leaves no trees besides those
  of the first claim.

\begin{proof}[Proof of \cref{lem:separation}]
For the first claim, let
  $\sepK\deff\{u\in\blocks^*\colon\wrap(u)\in\langL\}$.
This language is regular: an automaton over~$\blocks$ starts in the state
  that the validator reaches after reading $\rootl\,\slotS$, applies the two
  transitions for the spelling of every block, and accepts in the states from
  which the last two fixed tags $\clroleL{\marked}\,\cl{\rootl}$ lead to
  acceptance.
By the first claim of \cref{lem:root-bodies}, $\wrap$ sends the expansions
  of~$\sibword{\listW}$ to encodings of documents, which lie in~$\langL$,
  and those of~$\sibword{\listP}$ to encodings of trees that violate the rule
  of~$\rootl$.
The latter do not lie in~$\langL$: a tree is determined by its encoding
  ($\xml$ is injective),
  and $\langL\cap\XMLS$ consists of encodings of documents.
This is exactly the condition in \cref{eq:forced}.

For the second claim, let $\sepK$ be a separator.
The language $\{\wrap(u)\colon u\in\sepK\}$ is regular, since spelling
  blocks and adding the fixed tags preserve regularity.
It contains the encoding of every document, by the first claim of
  \cref{lem:root-bodies} and the first half of the
  condition in \cref{eq:forced}.
Now let it contain the encoding $\wrap(u)$ of a tree, where $u\in\sepK$.
The second claim of \cref{lem:root-bodies} gives
  $u\in\Exp(\sibword{\listW})\cup\Exp(\sibword{\listP})$.
The second half of the condition in \cref{eq:forced} excludes
  $\Exp(\sibword{\listP})$.
By the first claim of \cref{lem:root-bodies}, the tree is a document.
So the encodings of trees in this language are exactly those of the
  documents, and it is the language of a validator for~$\dtdI$.
\end{proof}

\section{Certificates and Separators: Omitted Details}\label{app:certsep}

This appendix completes \cref{sec:certsep} (p.~\pageref{sec:certsep}).
It proves \cref{lem:neutral,lem:insertion}.
It follows, on the running example, the validator built from a
  certificate, and it shows the completed inputs of \cref{ex:states}.

\subsection{Neutral Forests}\label{app:neutral-forests}

\begin{proof}[Proof of \cref{lem:neutral}]
Let $h$ be the code of a gadget forest~$F$.
We proceed by induction on the number of gadget nodes of~$F$.
If $F$ is empty, then $h$ is the empty word and $\wt(h)=\gid$.
If $F$ consists of $n\geqslant2$ trees with the codes $h_1,\ldots,h_n$,
  then $h=h_1\cdots h_n$.
Each of these trees has fewer gadget nodes than~$F$, so $\wt(h_i)=\gid$ by
  induction, and
  $\wt(h)=\wt(h_1)\cdots\wt(h_n)=\gid$.
Finally, let $F=d\bigl(z_1(F_1),\ldots,z_m(F_m)\bigr)$ be a single gadget
  tree, and let $h_k$ be the code of~$F_k$, so that $h$ is the block word
  of \cref{eq:forest-code}.
Each forest~$F_k$ is a gadget forest with fewer gadget nodes than~$F$, so
  $\wt(h_k)=\gid$ by induction.
We write out the weight of~$h$ and replace every $\wt(h_k)$ by~$\gid$:
\begin{align*}
  \wt(h)
  &=\wentry{d}{z_1}\cdot\wt(h_1)\cdot\wsib{z_1}{z_2}\cdot\wt(h_2)\cdots
    \wsib{z_{m-1}}{z_m}\cdot\wt(h_m)\cdot\wexit{z_m}{d}\\
  &=\wentry{d}{z_1}\cdot\gid\cdot\wsib{z_1}{z_2}\cdot\gid\cdots\gid\cdot
    \wsib{z_{m-1}}{z_m}\cdot\gid\cdot\wexit{z_m}{d}
  =\wt(\gadgetword{d}{z_1\cdots z_m})=\gid.
\end{align*}
The third equality holds since removing identity factors keeps the order
  of the others.
The fourth is the neutrality equation in \cref{eq:content} for~$d$ and the
  list $z_1\cdots z_m$.
This equation is one that $\wt$ satisfies: the gadget tree is locally
  valid, so $z_1\cdots z_m\in\cont{d}$.
\end{proof}

\subsection{The Validator at Work}\label{app:validator-at-work}
We first describe in more detail the validator of \cref{sec:validator}
  (p.~\pageref{sec:validator}), built from a certificate~$\wt$.
It checks the first two tags $\rootl\,\slotS$.
Then it reads the tags two at a time.
Every pair that spells a block multiplies the running product by the
  weight of this block.
Since $\cl{\rootl}$ occurs in no block, the first pair that ends
  with~$\cl{\rootl}$ is the candidate for the last two fixed tags.
The automaton accepts if this pair is $\clroleL{\marked}\,\cl{\rootl}$, if
  no tag follows, and if the running product is the
  weight~$\pathwt(\listW)$ of the root list~$\listW$.
It rejects on all remaining pairs, and on every input that ends before it
  has read a pair ending with~$\cl{\rootl}$.
Besides the running product, its state holds only the progress of this
  parsing.
In particular, unlike the proof of \cref{lem:root-bodies}
  (\cref{app:blocks-cut}), the automaton never stores the stack of open
  nodes, those whose opening tag has been read and whose closing tag has not.

We follow this validator on the running example (\cref{ex:blocks}).
Recall from \cref{sec:parsing} (p.~\pageref{par:fixed-tags}) that the
  encoding of~$\treeW$ in
  \cref{eq:running-xml} is $\wrap(h_\portA\,\sibword{\listW})$, and that
  $\wrap(h_\portA\,\sibword{\listP})$ encodes~$\treeP$.
The certificate of \cref{ex:weights} gives the blocks of the two encodings
  the weights $\wt(\blk{d\,\portA})=\gid$,
  $\wt(\blk{\cl{\portA}\,\roleL{x}})=\mone$,
  $\wt(\blk{\clroleL{x}\,\cl{d}})=\inv{(\mone)}=\mone$, and
  $\wt(\blk{\cl{\slotS}\,\portA})=\wt(\blk{\cl{\slotS}\,\portB})
  =\wt(\blk{\cl{\portB}\,\roleL{\marked}})=\gid$.
As $\marked=x$, the last sibling $\blk{\cl{\portA}\,\roleL{\marked}}$
  of~$\listW$ is the block~$\blk{\cl{\portA}\,\roleL{x}}$, with the
  weight~$\mone$.
The table follows the validator on the encoding of~$\treeW$.
Its middle column lists the labels of the open nodes, which only the proof
  of \cref{lem:root-bodies} tracks.
Its last column lists the running product, which the validator stores.
\begin{center}
\tablestyle
\begin{tabular}{lll}
\toprule
\tablehead Block just read & Labels of the open nodes & Running product\\
\midrule
(first two tags $\rootl\,\slotS$) & $\rootl,\slotS$ & $\gid$\\
$\blk{d\,\portA}$ & $\rootl,\slotS,d,\portA$ & $\gid$\\
$\blk{\cl{\portA}\,\roleL{x}}$ & $\rootl,\slotS,d,\roleL{x}$ & $\mone$\\
$\blk{\clroleL{x}\,\cl{d}}$ & $\rootl,\slotS$ & $\gid$\\
$\blk{\cl{\slotS}\,\portA}$ & $\rootl,\portA$ & $\gid$\\
$\blk{\cl{\portA}\,\roleL{\marked}}$ & $\rootl,\roleL{\marked}$ & $\mone$\\
\bottomrule
\end{tabular}
\end{center}
On~$\treeP$, the first four rows are the same, and the last two blocks
  $\blk{\cl{\slotS}\,\portB}$ and~$\blk{\cl{\portB}\,\roleL{\marked}}$ have the
  weight~$\gid$.
The validator thus accepts the encoding of~$\treeW$, with the running
  product $\mone=\pathwt(\listW)$, and rejects that of~$\treeP$, with the
  running product~$\gid$.

\subsection{Completed Inputs}\label{app:completed-inputs}
\begin{figure}[h]
\centering
\begin{tikzpicture}[x=0.52cm, y=0.84cm]
  \path[use as bounding box] (-2.45,-3.95) rectangle (23.85,0.8);
  \foreach \y/\Z/\X/\pr/\verdict in {0/\listW/\portA/\mone/accepted,
      -2.35/\listP/\portB/\gid/rejected} {
    \begin{scope}[shift={(0,\y)}]
    \path[xml fixed] (-0.45,-0.24) rectangle (1.45,0.24);
    \path[xml fixed] (21.55,-0.24) rectangle (23.45,0.24);
    \foreach \k in {5.6, 15.2} {
      \path[xml insertion] (\k-0.58,-0.31) rectangle (\k+5.58,0.31);
      \path[xml private] (\k-0.45,-0.24) rectangle (\k+1.45,0.24);
      \path[xml shared]  (\k+1.55,-0.24) rectangle (\k+3.45,0.24);
      \path[xml private] (\k+3.55,-0.24) rectangle (\k+5.45,0.24);
      \foreach \t [count=\j from 0] in {d, \portA, \cl{\portA}, \roleL{x},
          \clroleL{x}, \cl{d}}
        \node[xml tag] at (\k+\j,0) {$\t$};
    }
    \foreach \k in {2.8, 12.4}
      \path[xml shared] (\k-0.45,-0.24) rectangle (\k+1.45,0.24);
    \foreach \x/\t in {0/\rootl, 1/\slotS, 2.8/\cl{\slotS}, 3.8/\X,
        12.4/\cl{\X}, 13.4/\roleL{\marked}, 22/\clroleL{\marked},
        23/\cl{\rootl}}
      \node[xml tag] at (\x,0) {$\t$};
    \node[xml home]  (s0) at (1.9,-0.9)  {};
    \node[bbe world] (q1) at (4.7,-0.9)  {};
    \node[xml home]  (s1) at (11.5,-0.9) {};
    \node[bbe world] (q2) at (14.3,-0.9) {};
    \node[xml home]  (s2) at (21.1,-0.9) {};
    \draw[xml sibling]    (s0) -- (q1);
    \draw[xml completion] (q1) -- (s1);
    \draw[xml sibling]    (s1) -- (q2);
    \draw[xml completion] (q2) -- (s2);
    \foreach \n/\a/\b in {s0/\gid/even, q1/\gid/odd, s1/\gid/even,
        q2/\pr/odd, s2/\pr/even}
      \node[bbe label, anchor=north] at ([yshift=-1pt]\n.south)
        {$(\a,\text{\b})$};
    \node[bbe note, anchor=west] at ([xshift=3pt]s2.east) {\verdict};
    \node[bbe note, anchor=east] at (-0.75,0) {for~$\Z$};
    \node[bbe note, anchor=east] at (-0.75,-0.9) {state};
    \end{scope}
  }
  \node[bbe note, anchor=base] at (0.5,0.47)  {fixed};
  \node[bbe note, anchor=base] at (22.5,0.47) {fixed};
  \foreach \x in {3.3, 12.9}
    \node[xml kind=bbeTeal] at (\x,0.47) {sibling};
  \foreach \x in {8.1, 17.7}
    \node[bbe note, anchor=base] at (\x,0.47) {completion~$h_\portA$};
\end{tikzpicture}
\vspace{-0.6em}
\caption{The completed inputs of \cref{ex:states} for the root lists
  $\listW$ and~$\listP$ ($\marked=x$), between the fixed tags: after each
  sibling, the automaton reads the completion~$h_\portA$ of the odd state
  reached, and returns to a home state (shaded).
The start state is a home state, whose completion is the empty word.
The two runs end in different home states, of which only the first is
  accepting.}
\Description{Two tapes, for the root lists W and P, each with the run of
  the counting automaton below it: after every sibling, the automaton reads
  a completion and returns to a home state; the two runs end in different
  home states, and only the run for W ends in an accepting one.}
\label{fig:completed-inputs}
\end{figure}
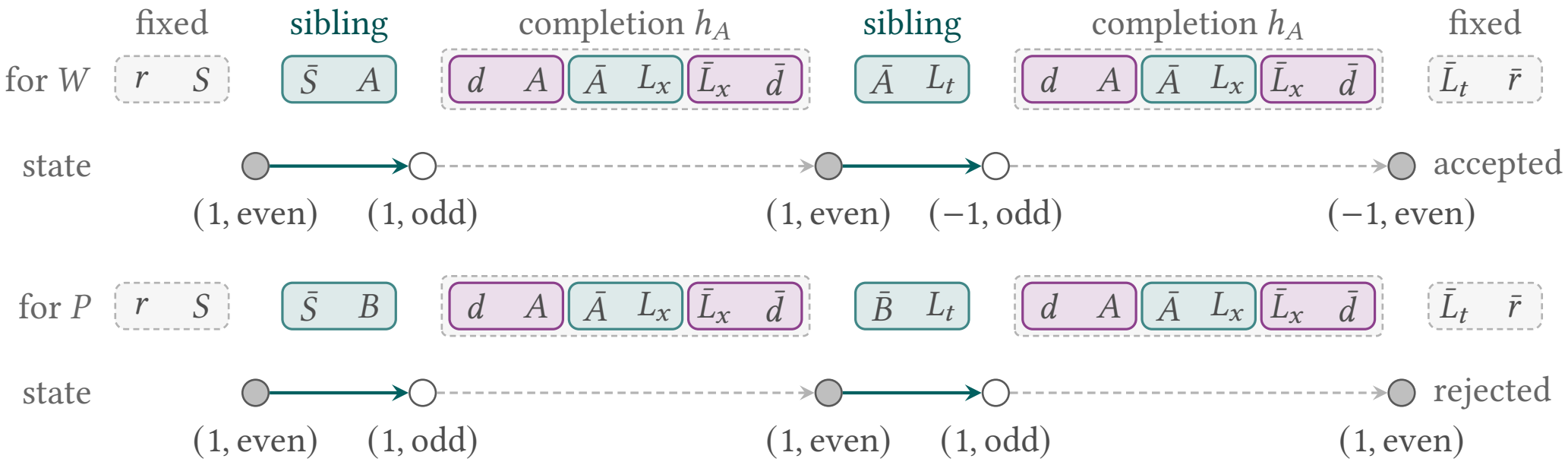

In \cref{sec:extraction} (p.~\pageref{sec:extraction}), we also go the
  other way, from an automaton to a certificate, by completing the inputs
  of the automaton.
\Cref{fig:completed-inputs} shows the completed inputs for the counting
  automaton of \cref{ex:states}.
These are the words $\compl{\qin}\,\complword{u}{\sinit}$ of Step~5 in
  the proof of \cref{lem:completion}, for $u=\sibword{\listW}$ and
  $u=\sibword{\listP}$, spelled between the fixed tags.
They encode the trees obtained from
  $\rootl(\slotS(),\portA(),\roleL{\marked}())$ and
  $\rootl(\slotS(),\portB(),\roleL{\marked}())$ by inserting the gadget tree
  $d(\portA(),\roleL{x}())$ below each of the last two children of the
  root.
Only the first tree is a document, and only for it does the run end in an
  accepting state.

\subsection{Insertion at a Gap, Not Inside a Block}
\label{app:insertion-inside}
The place between the two tags of a block is not a gap, and we may not
  insert there.
For instance, inserting a gadget tree between the two tags of the entry
  $\blk{d\,\portA}$ of~$h_\portA$ would make the root of this tree a child of
  the gadget node of~$h_\portA$, contrary to the rule of~$d$.
Inserting the code
\[
  h_\portB\deff\gadgetword{d}{\portB\,\roleL{x}}
  =\blk{d\,\portB}\,\blk{\cl{\portB}\,\roleL{x}}\,\blk{\clroleL{x}\,\cl{d}}
\]
at the gap after this entry gives the code
  $\blk{d\,\portA}\,h_\portB\,\blk{\cl{\portA}\,\roleL{x}}
  \blk{\clroleL{x}\,\cl{d}}$ of
  $d\bigl(\portA(d(\portB(),\roleL{x}())),\roleL{x}()\bigr)$.

\subsection{Insertion}\label{app:insertion}

\noindent The codes of gadget forests have property~(F2):

\begin{lemma}[Insertion]\label{lem:insertion}
For all $u_1,u_2\in\blocks^*$ and $h\in\codes$, if $u_1u_2\in\codes$, then
  $u_1\,h\,u_2\in\codes$.
\end{lemma}

\noindent Indeed, the spelling of every block ends with the opening tag of a
  slot node or the closing tag of a gadget node, and by the rules
  $v\to\gadgets^*$, the forest coded by~$h$ may follow either
  (\cref{app:insertion-inside} and the proof below).

\begin{proof}[Proof of \cref{lem:insertion}]
Let $F$ and~$H$ be the gadget forests coded by $u_1u_2$ and~$h$.
We insert the trees of~$H$ into~$F$ at the place where the spelling
  of~$u_1$ ends, and show that the result is a gadget forest with the
  code~$u_1\,h\,u_2$.
If $u_1$ is empty, the trees of~$H$ go in front of those of~$F$, and the
  code of the result is~$h\,u_2$.
Otherwise, the spelling of~$u_1$ ends with that of its last block.
By the definition of~$\blocks$, it thus ends with the opening tag of a slot
  node or with the closing tag of a gadget node.
In the first case, the trees of~$H$ become the first children of this slot
  node.
By \cref{eq:forest-code}, the block that opens a slot node is followed by
  the code of the forest inside it.
This code now starts with~$h$.
In the second case, the trees of~$H$ come right after this gadget node:
  among the children of its parent slot node, or among the trees of~$F$ if
  the node is a root.
The code of the tree rooted at this node ends with the last block of~$u_1$,
  an exit, and $h$ now follows it.
In every case, every gadget node keeps its child list, and the child list of
  every slot node stays in~$\gadgets^*$.
So the result is a gadget forest.
By \cref{eq:forest-code}, the code of a gadget tree contains the code of the
  forest in each of its slot nodes as a factor.
So an induction on the depth of the place of insertion shows that the code
  of the result is~$u_1\,h\,u_2$.
\end{proof}

\subsection{Words of~\texorpdfstring{$\codes$}{F} Between Home States}%
\label{app:return}

\noindent We prove \cref{eq:return} from Step~1 of the proof of
  \cref{lem:completion}.
Suppose that $s\cdot h=s'$ for two different home states $s$ and~$s'$.
A state that reaches~$s$ by a word $h_1\in\codes$ reaches~$s'$ by~$h_1h$,
  which is in~$\codes$ by~(F2), as we may insert~$h$ at the end of~$h_1$.
Hence the smaller set $\homes\setminus\{s\}$ still has the defining property.
This contradicts the minimality of~$\homes$.

\section{The Lean Formalisation}\label{app:lean}

We formalised the definitions, the results, and the proofs of this paper in
  Lean~4 with Mathlib.
The formalisation will be archived on Lax, an archive of Lean formalisations
  of papers (\url{https://laxarchive.org}).
This appendix says what the formalisation proves, how to read it, and how it
  was made.

\subsection*{What Is Proved and What Is Assumed}

The development has two parts.
The \emph{statements} part has 111 modules.
They cover the definitions, the results, and the examples of the paper,
  appendices included.
There, our definitions are Lean definitions, not axioms.
The claims of the paper make 204~statements, each declared without a~proof
  by the keyword \texttt{axiom}.
The \emph{proofs} part proves 203 of them as theorems, which
  Lean's kernel checks.
A proof usually cites another statement through its axiom.
The only unproved statement is Slobodsko{\u{\i}}'s
  result~\cite{Slobodskoi81}, in the formulation of Bridson and
  Wilton~\cite[Thm.~2.1]{BridsonWilton15}: for some finite presentation, no
  algorithm decides which words survive in a~finite quotient.
In Lean it reads:
\[
  \begin{array}{@{}l@{}}
  \exists\;\texttt{(n : }\N\texttt{) (}\Gamma
    \texttt{ : Presentation (Fin n))},\\
  \quad\neg\;\texttt{ComputablePred fun w : Word (Fin n) =>
    SurvivesInFiniteQuotient }\Gamma\texttt{ w}.
  \end{array}
\]
Here a \texttt{Word} is a list of generators and their formal inverses.
A word survives if some homomorphism from the presentation to a finite group
  gives it a value other than~$1$.
Bridson and Wilton read this formulation off from Slobodsko{\u{\i}}'s proof
  that the universal theory of finite groups is
  undecidable~\cite[Sec.~2]{BridsonWilton15},~\cite[Thm.~1]{Slobodskoi81}.
In Lean we state only their formulation.
Following the citations back from any statement, we reach only this theorem
  and the three standard axioms of Lean (\texttt{propext},
  \texttt{Quot.sound}, and \texttt{Classical.choice}).
Only \cref{prop:equations-undecidable} and the Main Theorem reach the
  assumed theorem.
The other 201 statements need the standard axioms alone.
No proof uses \texttt{sorry}, Lean's placeholder for a missing proof.
No proof uses \texttt{native\_decide} either, which would let compiled code
  decide a claim in place of the kernel.

\paragraph{The Final Statement.}
The Main Theorem (p.~\pageref{par:main-theorem}) reads as follows in Lean:
\[
  \neg\;\texttt{ComputablePred fun c : DTDCode => XmlStreamableDTD c.toDTD}.
\]
Here \texttt{ComputablePred} is Mathlib's notion of a predicate that some
  computable function decides.
A \texttt{DTDCode} is a finite description of a DTD.
Its labels are numbers, and its root label is~$0$.
Each content model is given by a deterministic finite automaton: its
  transition table and its accepting states.
Such a description nests lists and pairs of numbers.
Its encoding (\texttt{Primcodable}) comes from Mathlib's instances for lists
  and pairs.
Regular expressions, the other input format of \cref{sec:prelims}
  (p.~\pageref{par:streamability}), are not coded.
An algorithm converts either format into the other, but we did not formalise
  this conversion.
The predicate \texttt{XmlStreamableDTD} is the definition of that section,
  promise included.
It asks for a regular language~$\langL$ such that $\langL\cap\XMLS$
  equals $\xml(\Doc(\dtd))$.
Regularity is Mathlib's \texttt{Language.IsRegular}, that is, acceptance by
  a deterministic automaton with finitely many states.
These notions are in the modules \texttt{StreamabilityProblem},
  \texttt{StreamableDTDs}, and \texttt{XmlStreamability}.
\Cref{thm:main} is formalised as two statements.
The first is the equivalence itself, for every system and its DTD.
The second gives a computable function from descriptions of systems
  (\texttt{SystemCode}) to descriptions of DTDs.
It maps the description of every system to a description of its DTD, with
  the labels renamed to numbers.
\Cref{prop:equations-undecidable} is stated like the Main Theorem, with
  \texttt{SystemCode} in place of \texttt{DTDCode}.

\paragraph{What Is Left Out.}
We did not prove the results we cite from the literature.
Of these, we state only Slobodsko{\u{\i}}'s result.
We did not formalise our remark in the introduction that the Main Theorem
  implies the result of Kopczy\'nski~\cite[Sec.~3]{Kopczynski16}.
We also left out text that makes no formal claim: motivation, previews
  of later results, pointers to figures, and the explanatory
  columns of our tables.
We skipped some side remarks of our examples and appendices, such as the
  variant of the construction in \cref{app:closure}.
The answers in \cref{app:faq} are informal comments on the paper, so we
  did not formalise them either.
We record in the notes of a module what it leaves out.

\subsection*{How to Read It}

A reader who wants to know what is proved needs only the statements part.

\paragraph{Statements.}
A module is named after what it formalises.
It opens with the passage of the paper, sometimes abridged, followed by
  notes on how this passage is encoded in Lean.
The Lean definitions and statements come last.
For instance, the Main Equivalence (\cref{thm:main}) reads in Lean as:
\par\smallskip
{\centering
\begin{tikzpicture}[x=1cm, y=1cm]
  \node[xml lean part=bbeInk!12] (k) at (0,0) {axiom};
  \node[xml lean part=bbeNote!20] (n) at ($(k.base east)+(3pt,0)$)
    {xmlStreamable\_iff\_hasSolution};
  \node[xml lean part=bbeTeal!16] (b) at ($(n.base east)+(3pt,0)$)
    {\{Y : Type\}};
  \node[xml lean part=bbeOrange!20] (s) at ($(b.base east)+(3pt,0)$)
    {[Finite Y]};
  \node[xml lean part=bbeViolet!14] (p) at (0.9,-0.66)
    {(I : System Y) ($\tau$ : DTD (Label I)) (h$\tau$ : IsDTDOf I $\tau$)};
  \node[xml lean part=bbeInk!12] (c) at ($(p.base east)+(3pt,0)$) {:};
  \node[xml lean part=bbeRed!10] (t) at (0.9,-1.32)
    {XmlStreamableDTD $\tau$ $\leftrightarrow$ HasSolutionInFiniteGroup I};
  \foreach \part/\num in {k/1, n/2, b/3, s/4, p/5, c/6, t/7}
    \node[xml lean mark, anchor=north] at ($(\part.south)+(0,-1pt)$)
      {\num};
\end{tikzpicture}

\par\smallskip
{\footnotesize
\begin{tabular}{@{}l@{\hspace{2.5em}}l@{}}
  \xmlleanmark{1}\ the kind: a claim, proved in the proofs part &
  \xmlleanmark{4}\ square brackets: an assumption, ``\texttt{Y} is finite''\\
  \xmlleanmark{2}\ the name, which sums up the claim &
  \xmlleanmark{5}\ parentheses: ``for all \texttt{I} and \texttt{$\tau$}
    such that \texttt{h$\tau$}''\\
  \xmlleanmark{3}\ braces: ``for every type \texttt{Y}''; Lean infers it &
  \xmlleanmark{6}\ colon: after it comes \xmlleanmark{7}\ the claim\\
\end{tabular}\par}}
\smallskip

\paragraph{Proofs.}
The proofs of the statements of a module are in the proof module of the same
  name.
Such a proof follows our proof sentence by sentence, with the same case
  distinctions and the same intermediate claims.
Each step comes after the sentence of the paper that it formalises, quoted
  in a~comment.
Here are two steps from the proof of \cref{lem:calibration} in
  \cref{app:calibration} (we omit the auxiliary step \texttt{hye}; \texttt{hR}
  and \texttt{hadm} come from earlier steps):
\par\enlargethispage{\baselineskip}%
\begingroup\footnotesize
\begin{verbatim}
  -- paper: "Lemma 5.2 for the wiring equation ye = y now gives
  --   g^L_y g^R_e = g^O_y,"
  have h1 : valL wt y * valR wt I.unit = valO wt y :=
    CalibrationAndWiring.step2 I wt y I.unit y hye (hadm y I.unit y hye)
  -- paper: "hence g^L_y = g^O_y."
  have h2 : valL wt y = valO wt y := by
    rw [hR, mul_one] at h1
    exact h1
\end{verbatim}
\endgroup
\noindent Many steps are lemmata of their own, such as \texttt{step2} above.
The docstring of such a lemma quotes its sentence.
It also carries the list of the statements that the lemma uses.
A step that the paper does not spell out carries the comment
  \texttt{not in the paper}.
Such steps occur where an example or a remark states a fact without a reason,
  where a sentence does not draw its conclusion explicitly, and where the
  encoding needs a detail that the paper skips.

\paragraph{The Main Modules.}
The following modules hold the main definitions and results:
\begin{center}
\tablestyle
\begin{tabular}{llll}
\toprule
\tablehead Source & Module & Source & Module\\
\midrule
Main Theorem & \texttt{MainTheorem} &
  \cref{lem:algebra} & \texttt{AlgebraicEquivalence}\\
\cref{thm:main} & \texttt{MainEquivalence} &
  \cref{lem:comparison} & \texttt{Comparison}\\
\cref{prop:equations-undecidable} & \texttt{EquationsUndecidable} &
  \cref{def:separator} & \texttt{Separator}\\
\cite[Thm.~2.1]{BridsonWilton15} & \texttt{SurvivalUndecidable} &
  \cref{lem:root-bodies} & \texttt{RootBodies}\\
\cref{lem:adapter} & \texttt{FromWordsToEquations} &
  \cref{lem:separation} & \texttt{RegularSeparation}\\
\cref{lem:equations-to-words} & \texttt{FromEquationsToWords} &
  \cref{lem:certsep} & \texttt{CertSep}\\
\cref{obs:paths} & \texttt{PathClosure} &
  \cref{lem:neutral} & \texttt{NeutralForests}\\
\cref{def:certificate} & \texttt{Certificate} &
  \cref{lem:completion} & \texttt{ForestCompletions}\\
\cref{lem:module} & \texttt{Multiplication} &
  \cref{lem:insertion} & \texttt{Insertion}\\
\cref{lem:calibration} & \texttt{CalibrationAndWiring} &
  \cref{thm:criterion} & \texttt{Criterion}\\
\bottomrule
\end{tabular}
\end{center}

\paragraph{What the Build Checks.}
The command \texttt{lax build -{}-replay} rebuilds the development.
It then replays every declaration in Lean's kernel with
  \texttt{leanchecker}, outside the elaborator.
For every proof, the build checks in the kernel that the type of the theorem
  is definitionally equal to its statement.
The build also lists the statements that the proof uses.
Lax counts a statement as proved once every statement used by its proof is
  proved.
So statements in a cycle do not prove each other.
By this rule, 201 statements are proved outright.
\Cref{prop:equations-undecidable} and the Main Theorem are proved once the
  assumed theorem is granted.
The docstring of a proof may list the statements used.
The build checks that such a list is exact.
The docstrings of 92 proofs carry such a list.
These lists name the results on which our proofs rely, and a few more that
  steps marked \texttt{not in the paper} need.
The other 111 proofs use none.

\subsection*{How It Was Made}

Claude produced the development in three stages under our supervision (see
  the AI Statement).

\paragraph{Stage 1: Statements.}
Claude translated every definition and every statement into Lean.
It kept the quantifiers and the hypotheses of the paper.
It also kept the names of the paper wherever Lean allows.
We record in the notes of a module where its statements depart from the
  paper.
Further instances of Claude then compared each translation with the text.
We checked and approved every statement.
Approved statements were frozen.
From then on, a~script detects every change to a~statement or to the passage
  that it formalises.
Such a change needs a new approval.
The script reports no such change for this version of the paper.

\paragraph{Stage 2: Skeletons.}
For each proof, Claude wrote a skeleton: the steps of our proof in our
  order, with their justifications left open.
Where the paper gives no proof, the steps are Claude's and are marked
  \texttt{not in the paper}.
Two independent reviewers, again instances of Claude, compared every
  skeleton with the paper.
We checked each skeleton against the paper and approved it.
Approved skeletons were then frozen as well.

\paragraph{Stage 3: Filling.}
Claude proved the open steps in a separate copy.
The two reviewers of a skeleton read these proofs as well.
After we had approved the skeleton, Claude moved the proofs into it.
A~step that could not be proved as written had to be reported to us.
Proving the result along another route was not allowed.
A script checks that every finished proof only fills the open steps of its
  approved skeleton and adds helper lemmata.
The same script checks that a lemma for a step uses exactly the statements
  in the list of its docstring.

\paragraph{Versions and Availability.}
The development builds with Lean~4.33.0 and with Mathlib at commit
  \texttt{db584cd}.
The statements take about 5\,800 lines, the quoted text of the paper
  included, and the proofs about 19\,000 lines.
The development will be available on Lax
  (\url{https://laxarchive.org}).

\paragraph{What to Trust.}
Lean's kernel checks every proof.
The Lax build matches the proofs with the statements and follows the
  citations between them.
We trust both for the claim that the Main Theorem in Lean follows from the
  assumed theorem and the standard axioms.
Neither can check that the statements say what the paper says.
For this we rely on the approvals above: ours, as the human author, and those
  of several AI agents.
We display the assumed theorem so that the reader can compare it with its
  source.
The reader can repeat the other comparisons in the development.

\providecommand{\faqA}{\leavevmode\par\nopagebreak\noindent\textbf{A:}\enspace}
{}
{}

\section{Frequently Asked Questions}\label{app:faq}

This appendix collects questions that readers of earlier versions asked
  about the scope of the result, its relation to earlier work, and the
  model.
\Cref{app:lean} (p.~\pageref{app:lean}) should settle any doubts about
  the formalisation.
The answers are informal remarks: unlike the rest of the paper, they are not
  formalised in Lean.
In Q1, Q2, and Q9, we assume that the reader knows the cited papers, so we
  do not introduce all the notation needed there.

\subsection*{Scope of the Result}

\paragraph{Q1. Which of the conjecture and the suspicion of Segoufin and
  Sirangelo~\cite[p.~313]{SegoufinSirangelo07} fails?}\label{faq:q1}%
\faqA We do not know which of the two fails, only that they cannot
  both hold.
For every class of mutually reachable labels of a DTD, Segoufin and
  Sirangelo build a graph whose edges carry regular
  languages~\cite[Sec.~3, pp.~302--305]{SegoufinSirangelo07}.
Condition~$(*)$ asks that their paths spell exactly the content models.
A \emph{separating group} is a finite group~$H$ with a map from their
  edges to~$H$.
Along monochromatic cycles, its values multiply to~$\gid$; along dangerous
  cycles, they do not~\cite[\mbox{pp.~305--306}]{SegoufinSirangelo07}.

Segoufin and Sirangelo recall that every streamable DTD
  satisfies~$(*)$~\cite[Thm.~1]{SegoufinSirangelo07}.
They present this as a rephrasing of the first necessary condition of
  Segoufin and Vianu, which Q2 calls~\textup{(SV1)}.
They prove that a DTD that satisfies~$(*)$ and has a separating group is
  streamable~\cite[Thm.~2]{SegoufinSirangelo07}.
Their conjecture is the converse: every streamable DTD has a separating
  group.
In their words, streamability \enquote{coincides} with the existence of a
  separating group~\cite[Sec.~6, p.~313]{SegoufinSirangelo07}.
From their Section~4 on, they
  assume~$(*)$~\cite[Sec.~4, p.~307]{SegoufinSirangelo07};
  we read their conjecture under this assumption.
Their suspicion is that the existence of a separating group is
  decidable~\cite[Sec.~6, p.~313]{SegoufinSirangelo07}.

We add one observation: condition~$(*)$ compares regular languages, so it
  is decidable.
If the conjecture and the suspicion both held, then a DTD would be
  streamable exactly when it satisfies~$(*)$ and has a separating group.
This would be decidable, contradicting the Main Theorem.
So if the conjecture holds, then the existence of a separating group is
  undecidable.
If the suspicion holds, then some streamable DTD has no separating group.
Our proof does not tell which of the two fails.
Its criterion for XML-streamability (\cref{thm:criterion}) applies only to
  the DTDs~$\dtdI$.
Moreover, it uses our certificates, and we leave open how they relate to
  separating groups (\cref{sec:conclusions}, p.~\pageref{sec:conclusions}).

\paragraph{Q2. What does the Main Theorem say about the conjecture of
  Segoufin and Vianu~\cite[p.~64]{SegoufinVianu02}?}
\faqA If we are not mistaken, it refutes this conjecture.
Segoufin and Vianu call XML-streamable DTDs \enquote{recognizable} and
  give two necessary conditions on mutually recursive
  labels~\cite[Sec.~4, p.~57]{SegoufinVianu02}.
We call the conditions of~\cite[Lemmata~4.2 and~4.4]{SegoufinVianu02}
  \textup{(SV1)} and~\textup{(SV2)}, and we keep their notation.
They also read~\textup{(SV2)} with $x_1=x_2$ and a single occurrence of
  this label in one of the two lists~\cite[Sec.~4, p.~61]{SegoufinVianu02}.
They explain both conditions by the inability of a finite automaton to
  keep track of the depth in the
  tree~\cite[Sec.~4, pp.~58 and~61]{SegoufinVianu02}.
They conjecture that the two conditions together are
  sufficient~\cite[Sec.~6, p.~64]{SegoufinVianu02}.
It looks like the following is a counterexample.

Take a system~$\sysI$ whose marked variable is not the unit.
Then $\dtdI$ satisfies both conditions, whether or not $\sysI$ has a
  solution.
In~$\dtdI$, the slot labels and the gadgets are mutually recursive, but
  the root label~$\rootl$ is not recursive.
The content model of a slot label is~$\gadgets^*$, while those of the
  gadgets and of the root contain only slot labels.
The content models in a condition are linked by the shared labels~$x_i$,
  so either all of them are~$\gadgets^*$ or none is.
In the first case, the conclusions are words over~$\gadgets$, so they
  hold.
In the second case, the labels $z_1,\ldots,z_k$ of~\textup{(SV1)} are
  gadgets.
By \cref{obs:paths}, the words of their content models are paths in the
  sibling graph.
The word in the conclusion of~\textup{(SV1)} is glued from $\alpha\,x_1$,
  the factors $x_{i-1}\,v_i\,x_i$, and $x_k\,\beta'$ at the labels~$x_i$.
So it is a path from~$\First(z_1)$ to~$\Last(z_1)$, and it belongs
  to~$\cont{z_1}$ by \cref{obs:paths} again.
In~\textup{(SV2)}, the label~$z$ is a gadget, and $y$ is a gadget or the
  root label.
Their lists repeat no label, and only~$\slotS$ and a role copy are ever
  non-adjacent in them.
So $v=v'=\varepsilon$, and the conclusions repeat the hypotheses, unless
  $x_1=\slotS$ and $x_2$ is a role copy.
In that case, $z=\dref$, and $y$ is $\dref$ or~$\rootl$, as no other lists
  contain~$\slotS$.
If $y=\dref$, then the conclusions are the two given lists again.
The case $y=\rootl$ cannot arise: then $x_2=\roleL{\marked}$, which occurs
  in no list of~$\dref$, as $\marked$ is not the unit.
The variant of~\textup{(SV2)} needs a list that repeats a label, so it
  falls under the first case.
Now let $\sysI$ have no solution in a finite group, for instance
  $\vars=\{\unit,\marked\}$ with the single equation $\unit\unit=\marked$.
By \cref{thm:main}, $\dtdI$ is not XML-streamable, although it satisfies
  \textup{(SV1)} and~\textup{(SV2)}.

\paragraph{Q3. Where do the DTDs~$\dtdI$ sit relative to the classes for
  which XML-streamability is characterised?}%
\faqA They are neither fully recursive nor path DTDs.
A DTD is \emph{fully recursive} if all labels from which recursive labels
  are reachable are mutually recursive~\cite[Def.~3.1]{SegoufinVianu02}.
In~$\dtdI$, the root label~$\rootl$ reaches recursive labels but is not
  recursive itself, so $\dtdI$ is not fully recursive.
Path DTDs use only rules of the forms $a\to(b_1+\cdots+b_n)^*$ and
  $a\to(b_1+\cdots+b_n)^+$~\cite[Sec.~4.1, p.~122]{BarloyMurlakPaperman21}.
The rules of the gadgets and of the root are not of these forms.
The third class consists of the DTDs with a commutative separating group
  (see Q1), whose existence is decidable~\cite[Cor.~1]{SegoufinSirangelo07}.
We do not know which of the DTDs~$\dtdI$ have such a group, or a
  separating group at all.

\paragraph{Q4. Does undecidability hold over a fixed alphabet?}
\faqA We do not know.
The alphabet of~$\dtdI$ grows with the system: it has
  $3\lvert\vars\rvert+4$ slot labels, at most
  $\lvert\eqs\rvert+2\lvert\vars\rvert$ gadgets, and the root label.
It still grows when the presentation of \cref{app:words-to-equations}
  (p.~\pageref{app:words-to-equations}) is fixed, as in the proof of
  \cref{prop:equations-undecidable}.
Indeed, the system~$\sysI_{\pres,w}$ has a prefix variable for every letter
  of~$w$.
We suspect that the problem is decidable over a one-letter alphabet.

\paragraph{Q5. Does undecidability hold for one-unambiguous content models,
  and if the promise also fixes the root label of the input tree?}
\faqA Yes, in both cases.
Every content model of~$\dtdI$ is given by a one-unambiguous (\ie
  deterministic) regular expression~\cite{BruggemannKleinWood98}.
For a slot label, it is $(d_1+\cdots+d_n)^*$, where $d_1,\ldots,d_n$ are
  the gadgets.
For the gadget of an equation $ab=c$, it is
  $\portA\,(\roleL{a}+\roleO{c})+\portB\,(\roleL{a}+\roleR{b})
  +\portC\,(\roleR{b}+\roleO{c})$.
For the calibration gadget, it is~$\slotS$ followed by this expression for
  $\unit\unit=\unit$.
For the root, it is~$\slotS\,\portA\,\roleL{\marked}$.
In each of these expressions, the next label of the child list determines
  the position that it matches.
So XML-streamability is undecidable already for DTDs with one-unambiguous
  content models.

For the root label, \cref{app:promise} (p.~\pageref{app:promise}) shows
  that the reduction also works under the promise that the input encodes a
  tree with root label~$\rootl$.

\paragraph{Q6. What is the precise complexity of XML-streamability: is it
  recursively enumerable, or co-recursively enumerable?}
\faqA XML-streamability is recursively enumerable.
By the Main Theorem, it is therefore not co-recursively enumerable.
For the upper bound, we write the languages $\XMLS$ and
  $\xml(\Doc(\dtd))$ as visibly pushdown
  automata~\cite[Secs.~2 and~4]{AlurM04}.
We then go through all finite automata over $\Sigma\cup\Sigmabar$, by brute
  force, and test whether the language~$\langL$ of each satisfies
  $\langL\cap\XMLS=\xml(\Doc(\dtd))$.
This test is decidable by the decidability of standard automata operations
  on the class of visibly pushdown languages~\cite[Thms.~1 and~3]{AlurM04}.
Hence XML-streamability is recursively enumerable.
For the lower bound, \cref{thm:main} gives a many-one reduction from the
  problem of \cref{prop:equations-undecidable}.
Hence XML-streamability is complete for the recursively enumerable
  problems as soon as that problem is.
However, the theorem from which we derive
  \cref{prop:equations-undecidable} yields only that this problem is not
  recursive~\cite[Thm.~2.1]{BridsonWilton15}.
We could not find a reference showing that it is complete for the
  recursively enumerable problems, although this is quite probable.

\paragraph{Q7. Can a validator be computed for a DTD that is known to be
  XML-streamable?}
\faqA Yes.
The enumeration of Q6 finds a validator for every XML-streamable DTD.
However, no computable function bounds the size of a smallest validator in
  terms of the DTD.
Otherwise, testing all automata up to this bound would decide
  XML-streamability.
For the DTDs~$\dtdI$, a solution of~$\sysI$ in a finite group gives a
  validator directly (\cref{sec:validator}, p.~\pageref{sec:validator}).

\paragraph{Q8. How large is~$\dtdI$ in terms of the system~$\sysI$?}
\faqA Its size is at most quadratic in that of~$\sysI$.
The alphabet has $3\lvert\vars\rvert+4$ slot labels, at most
  $\lvert\eqs\rvert+2\lvert\vars\rvert$ gadgets, and the root label.
Every equation gadget permits six lists of two labels, the calibration
  gadget six lists of three labels, and the root label one list.
Every slot label has the content model~$\gadgets^*$, accepted by an
  automaton over~$\gadgets$ with one state and one transition per gadget.
Altogether, $\dtdI$ can be computed from~$\sysI$ in polynomial time.

\subsection*{Relation to Earlier Work}

\paragraph{Q9. Why does Kopczy\'nski's reduction not transfer to
  XML-streamability, and which of his results does the Main Theorem imply?}
\faqA XML-streamability asks for a regular language that separates
  the encodings of the documents of a DTD from the encodings of all other
  trees.
So the second language is the complement of the first among the tree
  encodings, and the first comes from a DTD.
Kopczy\'nski reduces regular separability of context-free languages to
  that of visibly pushdown languages~\cite[Sec.~3]{Kopczynski16}.
The languages that this reduction yields need not have the special form
  above.
He remarks himself that it does not immediately work for
  XML-streamability~\cite[Sec.~1]{Kopczynski16}.

Conversely, both languages above are visibly pushdown, and automata for
  them can be computed from the DTD~\cite[Secs.~2 and~4]{AlurM04}.
So the Main Theorem implies his result that regular separability of
  visibly pushdown languages is undecidable~\cite[Sec.~3]{Kopczynski16}.
It also implies that the regular restriction problem is undecidable,
  which Kopczy\'nski derives from his result~\cite[Sec.~1]{Kopczynski16}.
This problem asks, given two visibly pushdown languages, whether the
  second is the intersection of the first with a regular language.
XML-streamability is its case of~$\XMLS$ and~$\xml(\Doc(\dtd))$.
We do not derive his Theorem~3.2, which concerns grammars with a single
  pair of brackets.

\paragraph{Q10. How does this result differ from the decidable case of
  B\'ar\'any, L\"oding, and Serre~\cite[Cor.~1]{BaranyLodingSerre06}?}
\faqA The labels in the closing tags.
With unlabelled closing tags, an automaton that reads a closing tag does
  not learn the label of the node that this tag
  closes~\cite[Sec.~1]{SegoufinSirangelo07}.
Fewer tree languages are then streamable~\cite[Sec.~1]{SegoufinSirangelo07},
  and streamability is decidable~\cite[Cor.~1]{BaranyLodingSerre06}.
Intuitively, the language~$\XMLS$ of all XML encodings is recognised by
  pushdown automata, and the stack is inherently needed.
The term encodings, with unlabelled closing tags, can instead be checked by
  an automaton with a counter, which tracks the difference between the
  numbers of opening and closing tags~\cite[Sec.~1]{BaranyLodingSerre06}.
This is a big simplification, and, as their result shows, it leads to
  decidability.
The slides of L\"oding at
  \url{https://www.mimuw.edu.pl/~wczerwin/SP/loding.pdf} explain all this
  very nicely.
Our construction uses exactly the information that labelled closing tags
  add.
A sibling~$\cl{v}\,v'$ shows the labels of two consecutive children.
Its weight depends on both (\cref{sec:overview},
  p.~\pageref{par:sibweights}).
All values, and hence the solution, are products of such weights.
With unlabelled closing tags, a sibling would show only the label of the
  second child, not that of the first.

\paragraph{Q11. Does the result say anything about JSON\@?}
\faqA No.
In JSON, a closing bracket does not repeat the key of the value that it
  closes.
So JSON is closer to the term encoding, with unlabelled closing tags
  (see~Q10), than to XML.
Barloy, Murlak, and Paperman also name JSON as a use of the term
  encoding~\cite[Sec.~4.2]{BarloyMurlakPaperman21}.
Our reduction does not apply to JSON.
We do not know whether streamability is decidable for JSON Schema.

\paragraph{Q12. Is the Forest Completions Lemma (\cref{lem:completion}) new?}
\faqA We did not find it in the literature, but its idea has a
  precedent.
Segoufin and Sirangelo argue informally that monoids in place of groups
  would not make their automata
  stronger~\cite[Sec.~6, p.~313]{SegoufinSirangelo07}.
Their reason is that a valid subtree should not change the stored element,
  and that a partially read subtree can always be completed to a valid one.
\Cref{lem:completion} proves a statement of this kind for an arbitrary
  finite automaton, even one that changes its state on a gadget forest
  (\cref{ex:states}).
Our proof of it is elementary and self-contained.

\paragraph{Q13. Which undecidable problem does the reduction start from, and
  how does it relate to the word problem for finite groups?}
\faqA It starts from the problem of
  \cref{prop:equations-undecidable}: does a given system of equations
  $ab=c$ have a solution in some finite group?
We derive its undecidability in \cref{app:equations}
  (p.~\pageref{app:equations}) from a theorem of Bridson and
  Wilton~\cite[Thm.~2.1]{BridsonWilton15}, which is contained in
  Slobodsko{\u{\i}}'s work~\cite{Slobodskoi81}.
Their theorem says that, for one fixed finite presentation, no algorithm
  decides whether a given word survives in a finite quotient.
A word survives in a finite quotient if some homomorphism from the
  presented group to a finite group does not send it to the identity.
Our problem is many-one equivalent to the same question with the
  presentation as part of the input (\cref{app:equations-to-words},
  p.~\pageref{app:equations-to-words}).
In the terms of \cref{app:finite-quotients}
  (p.~\pageref{app:finite-quotients}), its complement asks whether a given
  quasi-identity holds in all finite groups.
This is the question of Slobodsko{\u{\i}}'s Corollary on the restricted
  word problem~\cite[Cor.~on p.~155]{Slobodskoi81}.

\subsection*{The Model}

\paragraph{Q14. Where does the promise that the input encodes a tree come
  from in practice?}
\faqA The promise splits validation into two tasks: matching the tags, which
  inherently requires a stack, and checking the rules of the DTD.
In practice, the first task is often done already, or not needed.
A document written by a database export or an XML library is well-formed
  by construction.
A stored document was checked to be well-formed when it was written, and
  checking it later against a DTD need not match its tags again.
Without the promise, the question is settled: a finite-state automaton can
  validate a DTD only if its documents have bounded
  depth~\cite[Thm.~3.1]{SegoufinVianu02}.
Hence streaming validation has been studied under the promise since
  Segoufin and Vianu~\cite[Thm.~4.1]{SegoufinVianu02}.

\paragraph{Q15. Does the result depend on the exact form of the promise?}
\faqA The reduction is robust under changes of the promise.
\Cref{app:promise} (p.~\pageref{app:promise}) shows that it also works
  under the promise of a single tree with root label~$\rootl$, and under
  the forest promise.

\end{document}